\documentclass[usenatbib]{mnras}
\usepackage[T1]{fontenc}
\usepackage{orcidlink}
\usepackage{newtxtext,newtxmath}
\usepackage{graphicx,booktabs,multirow,tabularx,xcolor}
\usepackage{amsmath}
\usepackage{flafter}
\makeatletter\@fleqnfalse\makeatother
\usepackage{tikz}
\usetikzlibrary{arrows.meta,positioning,calc}
\usepackage{url}
\usepackage{hyperref}
\usepackage{lastpage}
\newcommand{\ourmodel}{{\sc LensFusion}}

\defcitealias{Etherington_2022_Automatedlens}{E+22}

\title[LensFusion]{LensFusion: Joint Pixelated Reconstruction of Strong Lens Mass, Light and Sources with Diffusion Priors}
\author[B. C. K. Wan et al.]{Brian C. K. Wan \orcidlink{0009-0002-2456-3652}$^{1}$, Tsang Keung Chan \orcidlink{0000-0003-2544-054X}$^{1}$, Samuel C. Lange \orcidlink{0009-0007-0679-818X}$^{1}$ and Otto A. Hannuksela$^{1}$\\
$^{1}$Department of Physics, The Chinese University of Hong Kong, Shatin, Hong Kong, China}
\date{Draft: \today}
\pubyear{2026}
\begin{document}
\label{firstpage}
\pagerange{\pageref{firstpage}--\pageref{LastPage}}
\maketitle

\begin{abstract}
Joint reconstruction of source brightness, lens convergence and lens light from strong-lensing images at the per-pixel level is an ill-posed inverse problem due to non-linearity and degeneracies among the inferred fields. We present \ourmodel, a guided diffusion framework for joint non-parametric reconstruction of all three fields. A source prior learned from Hubble Space Telescope COSMOS images and a coupled mass--light prior learned from IllustrisTNG galaxy simulation data are combined with a differentiable lensing model using Decoupled Annealing Posterior Sampling and Plug-and-Play Diffusion Models. We test the framework on 5000 mock systems with 10 independent reconstructions per system. Across these systems, the Einstein radius is recovered within 10 per cent for 95.9 per cent of systems, while for 70.0 per cent we obtain a reconstruction that recovers both the Einstein radius and source half-light radius within 10 per cent of the ground truth without introducing excess source fragmentation. Application of this method to 37 real SLACS lenses produces joint reconstructions for all but one system, with a median absolute paired Einstein-radius difference of $0.021$ arcsec from Etherington et al. (2022) estimates and generally consistent effective position angles. A batch of 100 SLACS reconstructions takes approximately 2.5 hours on a single NVIDIA RTX 4090 GPU. These results establish joint non-parametric reconstruction on real lensing data, enabling exploration of mass structure beyond prescribed parametric profiles, including radial variations in orientation and density slope, at a computational cost compatible with future samples of thousands of lenses.
\end{abstract}

\section{Introduction}\label{sec:introduction}
Strong gravitational lensing produces multiple distorted and magnified images of a background galaxy through the gravitational potential of a foreground lens. The positions, shapes and surface brightnesses of these images constrain both the projected mass distribution of the lens and the unlensed source. Strong lenses can therefore probe dark matter substructure \citep{Dalal_2002, VegettiKoopmans2009}, the stellar initial mass function \citep{Sonnenfeld_2019_stronglensIMF}, the Hubble constant \citep{Refsdal_1964_H0stringlensing, tdcosmo2025cosmology} and the dark energy equation of state \citep{Collett_2012_stronglensDarkenergy}. For example, the Sloan Lens ACS Survey (SLACS) identified more than 70 `grade-A' galaxy-scale strong lenses using spectroscopic selection from the Sloan Digital Sky Survey followed by Hubble Space Telescope (HST) imaging \citep{bolton2008slacs5}. More recently, Euclid has identified over 6\,000 high-confidence grade A galaxy-scale strong-lens candidates in its first data release \citep{euclidcollaboration2026eucliddatarelease1}, with more than $10^5$ expected from the full survey \citep{Coll15Forcast}. Large samples are also expected from the Vera C. Rubin Observatory's Legacy Survey of Space and Time (LSST), the Nancy Grace Roman Space Telescope and the China Space Station Telescope (CSST) \citep{Coll15Forcast,RomanView2025,Cao2024CSSTStrongLensing}. These growing samples motivate reconstruction methods that are both flexible and computationally efficient.

Recovering the underlying mass and light fields can be posed as a non-linear inverse problem. Different combinations of lens mass and source brightness can produce similar observed images \citep{Saha_2000_lensingdegeneracy,Schneider_2014_SPT}. For example, the mass-sheet degeneracy preserves the lensed image under a transformation of the convergence accompanied by a rescaling of the source \citep{Falco_1985_MSD}. Foreground lens light introduces a further ambiguity when it overlaps the lensed-source emission, particularly if no colour information is available \citep{he2024mge}. Finite angular resolution, uncertainties in the point-spread function \citep{shajib2022tdcosmo9} and perturbations from line-of-sight structure \citep{He_2022_lineofsignt_halos} can also induce biases or degeneracies within the reconstructions.

Common modelling frameworks, including \texttt{PyAutoLens} \citep{pyautolens, autolens1} and \texttt{lenstronomy} \citep{lenstronomy2, lenstronomy}, combine parametric lens-mass models with either parametric sources \citep[e.g.][]{Tessore_2016_LENSED} or pixelated source reconstructions \citep[e.g.][]{Galan_2021_SLITRONOMY,Nightingale2015inversion}. Parametric models provide a compact model description and can artificially overcome degeneracies, but an inadequate complexity in the mass or source profile can introduce systematic errors \citep[e.g.][]{Enzi_2020_errstronglensing,He_2023_subhalodetectionstronglensing,oriordan2024multipoles}. To allow departures from the assumed mass profile, hybrid approaches introduce pixelated corrections to a parametric lens potential \citep{Suyu2009PotentialReconstruction,VegettiKoopmans2009,cao2026corrections}. Pixelated representations admit more complex structure, while requiring regularization to control noise fitting and unphysical configurations \citep{Warren_2003_regulation_stronglensing,Maresca_2021_undermagnify}. The choice of regularization can also affect the inferred significance of dark matter substructure \citep{Ballard24regularizationdetection}. Joint non-parametric reconstruction of the source light and lens convergence (mass) has been developed using Gaussian-process priors, for example in \texttt{LensCharm} \citep{Rustig2024LensCharm}. Computational cost also matters when extending detailed lens modelling to extremely large samples \citep[e.g.][]{Etherington_2022_Automatedlens}, despite GPU implementations which can accelerate parametric inference \citep[e.g.][]{Gu22GIGALens,Cao2025TinyLensGPU}.

Machine-learning approaches also enable inference to be learned from simulated lensing observations. \citet{Adam_2023} used recurrent inference machines \citep{Putzky_2017_RecurrentInferenceMachines} to reconstruct pixelated source brightness and convergence jointly. Their supervised approach learns the inference procedure from simulated lensed observations paired with the corresponding source and convergence fields. More recently, \citet{Payeur2026} combined recurrent inference machines with diffusion models to learn observation-conditioned posterior scores for joint pixelated source and convergence reconstruction. Both approaches involve supervised training on simulated lensed observations, making the learned inference dependent on the forward models and observational conditions represented in the training data.

An alternative is to learn diffusion priors for source and lens-galaxy structures directly from examples of these fields, without requiring paired lensed observations and reconstruction targets. During reconstruction, the learned priors are combined with the physical lensing model and the observed data. The learned priors can therefore be used with different observational forward models without retraining the priors themselves. Diffusion-prior methods have previously been applied to source-only reconstruction with a known lens mass model \citep{Karchev_2022_lenssource_DDRM,adam2022posteriorsamplessourcegalaxies}. More recently, \citet{Legin25SLACSlensmodel} applied learned priors to pixelated source brightness and lens light in observed SLACS systems, while retaining a parametric lens-mass model.

We present \ourmodel, which, to our knowledge, is the first framework to {\it jointly} reconstruct source brightness, lens convergence, {\it and} lens light as non-parametric {\it pixelated} fields in {\it observed} galaxy-scale strong-lensing systems. \ourmodel\ follows the flexible diffusion prior approach, with the source prior trained on Hubble Space Telescope COSMOS galaxy images \citep{mandelbaum_2012_3242143} and the coupled mass--light prior trained on paired convergence and lens-light maps from galaxies in the IllustrisTNG hydrodynamical simulation \citep{Pillepich18IllustrisTNG}. The coupled diffusion model learns spatial correlations between convergence and lens light without imposing a fixed mass-to-light ratio. We combine these priors with guided diffusion reconstructions, using Decoupled Annealing Posterior Sampling (DAPS; \citealt{Zhang_2025}) for initial exploration and Plug-and-Play Diffusion Models (PnP-DM; \citealt{wu2024principledprobabilisticimagingusing}) for refinement. Reconstructing lens light alongside source brightness and convergence makes their overlapping emission part of the joint inference. Additional regularization helps distinguish lens light from lensed-source emission and constrains the lens mapping during inference. %The implementation of \ourmodel\ is publicly available on GitHub%
%\footnote{\url{https://github.com/spilopelia/LensFusion}}.

Section~\ref{sec:method} describes the reconstruction framework, followed by the datasets and evaluation procedures in Section~\ref{sec:data_eval}. Section~\ref{sec:results} presents the mock experiments, which assess physical recovery against known underlying fields, before examining the reconstructions of observed SLACS lenses. We discuss the comparisons with the literature, implications, and limitations of these results in Section~\ref{sec:discussion}. 

The implementation of \ourmodel\ is publicly available in the \ourmodel\ GitHub repository\footnote{\url{https://github.com/spilopelia/LensFusion}}. Throughout this work, $\log$ denotes the natural logarithm unless otherwise specified.
\section{Method}\label{sec:method}

\begin{figure*}
\centering
\includegraphics[width=\textwidth]{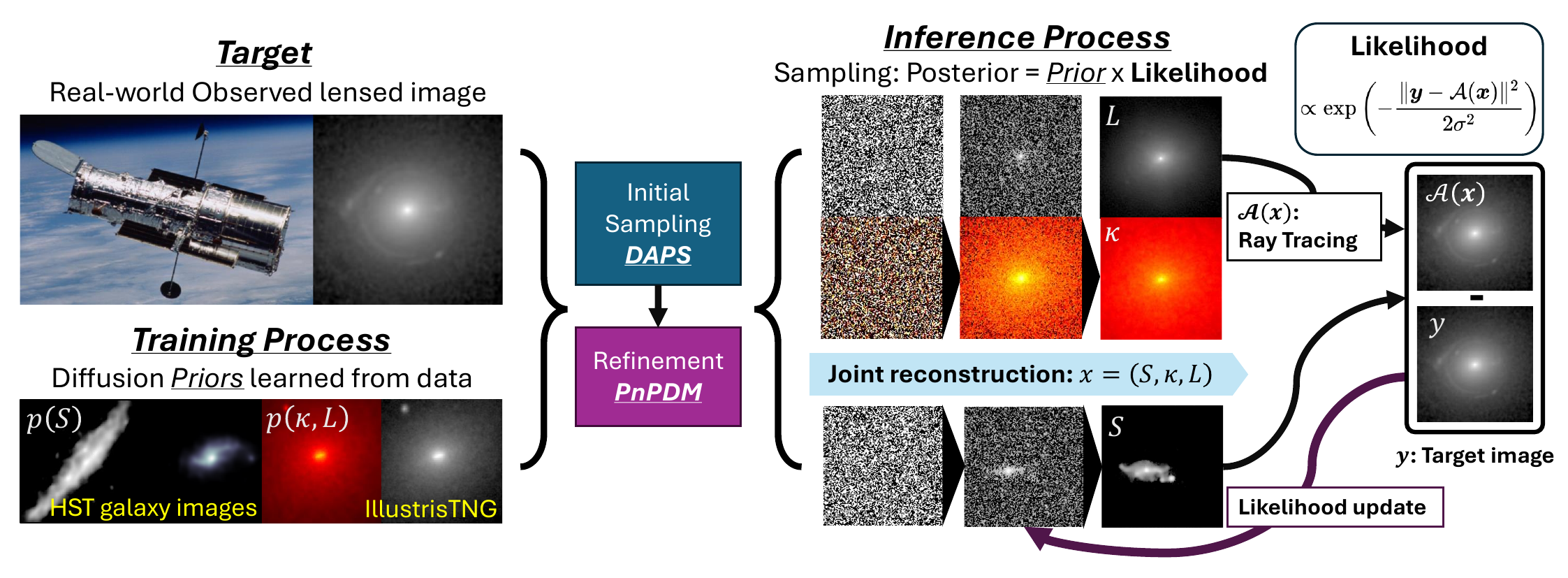}
\caption{Overview of the diffusion priors and guided sampling procedure in \ourmodel. A source diffusion prior learned from HST COSMOS images and a coupled mass--light prior learned from IllustrisTNG guide the joint pixelated reconstruction of source brightness $S$, lens convergence $\kappa$, and lens light $L$. Decoupled Annealing Posterior Sampling (DAPS) \protect\citep{Zhang_2025} provides initial reconstructions, followed by refinement using Plug-and-Play Diffusion Models (PnP-DM) \protect\citep{wu2024principledprobabilisticimagingusing}. The forward model $\mathcal A(\boldsymbol x)$ predicts the observed image $\boldsymbol y$ from the reconstructed fields, with likelihood guidance enforcing image-plane consistency during both stages. The displayed likelihood is schematic, with the pixelwise noise-weighted expression given in Section~\ref{sec:inverse_problem}.}\label{fig:schematic}
\end{figure*}

We reconstruct the unlensed source brightness $S$, lens convergence $\kappa$ and light from the foreground lens galaxy $L$ as pixelated maps from strong-lensing observations. Our approach combines a physical forward model of gravitational lensing (Section~\ref{sec:inverse_problem}) with learned diffusion priors (Section~\ref{sec:diffusion}) for the source and foreground galaxy. These components are brought together through guided diffusion sampling (Section~\ref{sec:guided_inference}) with additional regularization to address ambiguities arising from their joint reconstruction (Section~\ref{sec:regularization}). Figure~\ref{fig:schematic} illustrates the overall framework, while the following sections describe the forward model, learned priors and reconstruction procedure in detail.

\subsection{Strong-lensing forward model and inverse problem}\label{sec:inverse_problem}
In the thin-lens approximation, an image-plane angular position $\boldsymbol\theta$ is mapped to a source-plane position $\boldsymbol\beta$ according to
\begin{equation}\label{eq:lens}
\boldsymbol\beta=\boldsymbol\theta-\boldsymbol\alpha(\boldsymbol\theta),
\end{equation}
where the deflection angle is related to the convergence field by
\begin{equation}\label{eq:deflection}
\boldsymbol\alpha(\boldsymbol\theta)=\frac{1}{\pi}\int\!\mathrm d^2\boldsymbol\theta'\,\kappa(\boldsymbol\theta')\frac{\boldsymbol\theta-\boldsymbol\theta'}{|\boldsymbol\theta-\boldsymbol\theta'|^2}.
\end{equation}
The dimensionless convergence is $\kappa=\Sigma/\Sigma_{\rm crit}$, where $\Sigma$ is the 2D projected mass density and
\begin{equation}\label{eq:sigmacrit}
\Sigma_{\rm crit}=\frac{c^2}{4\pi G}\frac{D_{\rm s}}{D_{\rm l}D_{\rm ls}}
\end{equation}
is the critical surface mass density, where $D_{\rm l}$, $D_{\rm s}$ and $D_{\rm ls}$ denote the angular-diameter distances to the lens, to the source and from lens to source, respectively. We follow the GPU-compatible ray-tracing implementation of \citet{Adam_2023}, calculating the deflection on a grid and interpolating the source surface brightness at the back-projected coordinates.

Here $\boldsymbol\beta(\boldsymbol\theta,\kappa)$ denotes the source-plane position obtained from the lens equation for the convergence field $\kappa$. Let $S(\boldsymbol\beta)$ denote the unlensed source surface brightness and $L(\boldsymbol\theta)$ the surface brightness of the lens light. The predicted observation combines the ray-traced source image and lens light, followed by convolution with the instrumental point-spread function (PSF):
\begin{equation}\label{eq:forward}
\mathcal A(\boldsymbol x)
 =P*\bigl[S(\boldsymbol\beta(\boldsymbol\theta,\kappa))+L(\boldsymbol\theta)\bigr],
\end{equation}
where $\boldsymbol x=(S,\kappa,L)$ collects the three reconstructed fields, $P$ denotes the PSF, and $*$ denotes convolution. 

The observed image $\boldsymbol y$ is then described by the additive noise model
\begin{equation}\label{eq:observation_model}
 \boldsymbol y=\mathcal A(\boldsymbol x)+\boldsymbol n,
 \qquad \boldsymbol n\sim\mathcal N(\boldsymbol0,\mathbf C_N),
\end{equation}
where $\boldsymbol n$ represents measurement noise. We approximate the noise as independent Gaussian fluctuations between pixels, with a fixed diagonal covariance $\mathbf C_N=\operatorname{diag}(\sigma_1^2,\ldots,\sigma_N^2)$ that allows for spatially varying uncertainties.  The per-pixel variances are obtained from the mock-generation process or the observational noise products (see Section~\ref{sec:data_eval}).

Under this noise model, the likelihood takes the form
\begin{equation}\label{eq:likelihood}
p(\boldsymbol y\mid\boldsymbol x)\propto\exp[-\mathcal L_{\rm data}(\boldsymbol x)],
\end{equation}
where the negative log-likelihood, up to an additive constant, is the noise-weighted sum of squared residuals,
\begin{equation}\label{eq:data_loss}
\mathcal L_{\rm data}(\boldsymbol x)=\frac12\sum_{i\in\Omega}\frac{[y_i-\mathcal A_i(\boldsymbol x)]^2}{\sigma_i^2}.
\end{equation}

Here $\Omega$ denotes the pixels included in the fit, excluding regions masked due to emission from unrelated galaxies or stars. The variance map determines how strongly each retained pixel constrains the forward model. Section~\ref{sec:guided_inference} shows how its gradient is combined with the learned diffusion prior.

Different source, convergence and lens-light distributions can reproduce very similar lensed images, so the likelihood alone does not determine a unique reconstruction. We therefore seek the posterior distribution
\begin{equation}\label{eq:bayes}
 p(\boldsymbol x\mid\boldsymbol y)
 \propto p(\boldsymbol y\mid\boldsymbol x)\,p(\boldsymbol x),
\end{equation}
where the prior $p(\boldsymbol x)$ describes plausible configurations of the underlying galaxies. The following section explains how we represent this prior with learned diffusion models.

\subsection{Score-based diffusion priors}\label{sec:diffusion}
We represent the prior $p(\boldsymbol x)$ in equation~\eqref{eq:bayes} using diffusion models trained on pixelated galaxy maps. The background source prior is trained on HST/ACS F814W images of COSMOS galaxies \citep[][see Section~\ref{sec:data_sources}]{mandelbaum_2012_3242143}. For the foreground galaxy, convergence and lens-light maps from IllustrisTNG \citep[][see Section~\ref{sec:data_lenses}]{Pillepich18IllustrisTNG} are paired at the same centre and viewing direction and used to train a joint two-channel model. 
We therefore use the factorization
\begin{equation}\label{eq:factorized_prior}
p(S,\kappa,L)\simeq p(S)\,p(\kappa,L),
\end{equation}
which models the background galaxy independently while preserving spatial correlations between lens convergence and lens light. The convergence and lens-light channels are normalized separately, allowing the coupled prior to capture their morphological correlations without imposing a fixed absolute mass-to-light ratio. Both diffusion models are trained using the \texttt{guided-diffusion} framework \citep{dhariwal2021diffusionmodelsbeatgans} and use a U-Net with residual blocks and attention layers. The network architectures and training configurations are specified in Appendix~\ref{app:prior_training} and Table~\ref{tab:prior_architecture}.

The diffusion models learn the distribution of galaxy images by adding Gaussian noise to the training data at different noise levels \citep{Song2020ScoreBasedDiffusionModel}. In the Denoising Diffusion Probabilistic Model (DDPM) formulation of \citet{ho2020denoisingdiffusionprobabilisticmodels}, a clean image $\boldsymbol x_0$ in diffusion-model space is corrupted according to
\begin{equation}\label{eq:ddpm_noise}
 \boldsymbol x_t=\sqrt{\bar\alpha_t}\,\boldsymbol x_0
 +\sqrt{1-\bar\alpha_t}\,\boldsymbol\epsilon,
 \quad \boldsymbol\epsilon\sim\mathcal N(0,\mathbf I).
\end{equation}

Here $t$ denotes the diffusion time step and $\bar\alpha_t$ is the cumulative signal-retention factor. The subscripted states $\boldsymbol x_t$ are defined in diffusion-model space, whereas $\boldsymbol x$ denotes the physical fields used for ray tracing. At each noise level, the network learns the score $\nabla_{\boldsymbol x_t}\log p_t(\boldsymbol x_t)$, the gradient of the logarithm of the probability density of the noise-perturbed training images. This gradient points towards more probable configurations in the space of galaxy images, and therefore encodes information about the distribution of galaxies represented in the training data. For Gaussian perturbations, the conditional score can be calculated analytically as
\begin{equation}\label{eq:conditional_score}
 \nabla_{\boldsymbol x_t}\log p(\boldsymbol x_t\mid\boldsymbol x_0)
 =-\frac{\boldsymbol x_t-\sqrt{\bar\alpha_t}\,\boldsymbol x_0}
 {1-\bar\alpha_t}.
\end{equation}
In the score-matching formulation, the network $s_{\boldsymbol{w}}(\boldsymbol{x}_t,t)$ is trained to estimate the score using the objective
\begin{equation}\label{eq:score_matching}
\begin{split}
\mathcal L_{\rm score}(\boldsymbol w)=\mathbb E_{t,\boldsymbol x_0,\boldsymbol x_t}\big[&\lambda(t)\|s_{\boldsymbol w}(\boldsymbol x_t,t)\\
&-\nabla_{\boldsymbol x_t}\log p(\boldsymbol x_t\mid\boldsymbol x_0)\|_2^2\big],
\end{split}
\end{equation}
where $\boldsymbol{w}$ denotes the network parameters and $\lambda(t)$ weights the training noise levels. Although the target is the conditional score of each noisy training example, minimizing this objective teaches the network to estimate the score of the overall noise-perturbed training distribution. The learned score provides the prior information used in reconstruction.

The source and lens-light maps are transformed from the model interval $[-1,1]$ to normalized brightness values in $[0,1]$ and multiplied by their respective brightness amplitudes. Each amplitude is a scalar that sets the overall brightness scale of the corresponding map. The convergence map uses an inverse-hyperbolic-sine compression to accommodate its larger dynamic range. These linking functions enter the forward model whenever the sampler evaluates a physical image. Their explicit forms are given in Appendix~\ref{app:mappings}. 

\subsection{Guided diffusion reconstruction}\label{sec:guided_inference}
The learned priors favour source and lens-galaxy configurations consistent with the galaxy populations represented in the training data, while the data likelihood constrains their combined lensed image to match the observation. Posterior sampling therefore requires combining the prior information with the observed data. At an intermediate diffusion level $t$, Bayes' rule gives the posterior-score decomposition
\begin{equation}\label{eq:posterior_score}
\begin{aligned}
 \nabla_{\boldsymbol x_t}\log p_t(\boldsymbol x_t\mid\boldsymbol y)
 &=\nabla_{\boldsymbol x_t}\log p_t(\boldsymbol x_t)\\
 &\quad+\nabla_{\boldsymbol x_t}
 \log p_t(\boldsymbol y\mid\boldsymbol x_t).
\end{aligned}
\end{equation}
The first term is estimated by the score network described in Section~\ref{sec:diffusion}. At the level of the clean physical fields, the Gaussian data likelihood supplies the gradient
\begin{equation}\label{eq:likelihood_gradient}
 \nabla_{\boldsymbol x}\log p(\boldsymbol y\mid\boldsymbol x)
 =-\nabla_{\boldsymbol x}\mathcal L_{\rm data}(\boldsymbol x).
\end{equation}
Equation~\eqref{eq:posterior_score} expresses the role of the two terms: the score network supplies the learned prior information, and the measurement likelihood favours models that reproduce the observed distribution of lens light and lensed-source emission. The clean-state likelihood gradient in equation~\eqref{eq:likelihood_gradient} follows directly from equations~\eqref{eq:likelihood}--\eqref{eq:data_loss}. At intermediate \textit{noisy} states, however, the likelihood score is not generally available in closed form. The guided diffusion methods therefore use alternating prior-informed and likelihood-driven updates evaluated with the differentiable forward model.

We use two complementary samplers in succession to combine exploration of the degenerate solution space with refinement of the reconstructed fields. For initial exploration, we use Decoupled Annealing Posterior Sampling \citep[DAPS;][]{Zhang_2025}. At successive and decreasing noise levels, DAPS perturbs the current solution with Gaussian noise, applies diffusion-prior de-noising, and then refines the result through likelihood-driven Langevin updates. The repeated noise injection allows the sampler to explore alternative solutions and reduces the risk of becoming trapped in a single local solution. For refinement from the DAPS solutions, we use Plug-and-Play Diffusion Models \citep[PnP-DM;][]{wu2024principledprobabilisticimagingusing}. Based on a split Gibbs sampler, PnP-DM alternates between updates constrained by the observed data and corrections guided by the learned prior, progressively refining the DAPS solutions under both constraints. The two-stage update sequence and numerical schedules are summarized in Appendix~\ref{app:reconstruction_algorithm} and Table~\ref{tab:inference_settings}.

The brightness amplitudes of $S$ and $L$ are determined separately from their pixelated morphologies. Before inference, we estimate the lens-light amplitude using a multi-Gaussian expansion (MGE; \citealt{Cappellari2002MGE}) fitted to the central region of the observed image, excluding visually identified source arcs. This amplitude is held fixed during both sampling stages, while $L$ is reconstructed as a pixelated map. A separate MGE fit supplies the reference for lens-light regularization (Appendix~\ref{app:mge}). The source amplitude is initialized at its minimum allowed value and held fixed during the first half of DAPS. Once the source morphology has developed under likelihood guidance, its amplitude is fitted by bounded, noise-weighted least squares within the lensed-source arc region, with this fitting continued during PnP-DM. During the likelihood-driven Langevin updates, we scale the source and lens-light step sizes inversely with their brightness amplitudes to moderate the amplitude dependence of the gradients (Appendix~\ref{app:reconstruction_algorithm}).

In the PnP-DM stage, the lens-light map is retained from the end of DAPS outside a central aperture of radius four image pixels. Within this aperture, only likelihood-driven updates to the lens light are allowed, while the source and convergence remain free to evolve under the sampler. This restricts changes in the extended lens light during PnP-DM while allowing refinement of its bright central region.

\subsection{Regularization}\label{sec:regularization}
Joint reconstruction must account for mass modelling degeneracies, as well as ambiguity between lensed-source emission and lens light. In particular, the overlap between the lensed source and lens light can lead to incorrect flux assignment, while the flexibility of the pixelated source and convergence maps allows multiple lens configurations to reproduce similar arcs. Although the learned diffusion priors favour plausible component morphologies, they do not fully constrain their consistency with the observed lensing geometry. We therefore introduce additional regularization during guided sampling to constrain the lens-light distribution, source-plane support and lens mapping. The coefficients and schedules are given in Appendix~\ref{app:reg_settings}.

\subsubsection{Lens-light constraints}\label{sec:foreground_regularization}
\noindent\textit{Multi-Gaussian regularization.} To guide the separation of lens light and lensed-source emission while retaining the flexibility of pixelated reconstruction, we use a smooth reference derived from an auxiliary multi-Gaussian expansion (MGE) fit \citep[e.g.][]{he2024mge}. We fit two families of 15 elliptical Gaussians within a circular aperture on the uncropped observed image, masking out regions containing identified lensed-source arcs. The two families share a common centre but have independently fitted axis ratios and position angles. Within each family, the major-axis dispersions are logarithmically spaced between one image pixel and the fitting radius. The intrinsic brightness profile $L_{\rm MGE}(\boldsymbol\theta)$ of the fitted MGE provides a fixed pixelwise reference for lens-light regularization. Details of the fitting procedure are given in Appendix~\ref{app:mge}.

We use two one-sided penalties in regions where the source and lens light may be confused. The \emph{clump} penalty suppresses excess lens-light brightness at the observed arcs, while the \emph{hole} penalty suppresses lens-light deficits over a wider annulus spanning the arcs. Writing $L_i$ for the reconstructed lens-light brightness and $B_i=L_{\rm MGE}(\boldsymbol\theta_i)$ for the reference, with fractional tolerance $\epsilon=0.05$, the residuals are
\begin{equation}\label{eq:foreground_residuals}
\begin{split}
 r_i^{\rm cl}&=[L_i-(1+\epsilon)B_i]_+,\\
 r_i^{\rm hole}&=[(1-\epsilon)B_i-L_i]_+,
\end{split}
\end{equation}
where $[u]_+=\max(u,0)$. The corresponding squared penalties are
\begin{equation}\label{eq:foreground_losses}
 \mathcal R_{\rm cl}=\sum_{i\in M_{\rm arc}}(r_i^{\rm cl})^2,
 \quad \mathcal R_{\rm hole}=\sum_{i\in M_{\rm ring}}(r_i^{\rm hole})^2.
\end{equation}
Both penalties are applied during DAPS and gradually taper to zero towards the end of that stage, meaning that the final lens-light reconstruction is not directly informed or restricted by the reference parametric MGE profile used for regularization. During PnP-DM, the lens-light map is held fixed outside the central region, allowing further refinement of the bright lens core (Section~\ref{sec:guided_inference} and Appendix~\ref{app:reconstruction_algorithm}).

\vspace{\baselineskip}
\noindent\textit{Lens-light gradient masking.} Early in inference, the source morphology and lens mapping may not yet account for the observed arcs. Since the lens light is also reconstructed as a pixelated field, the remaining arc emission can instead drive likelihood updates to the lens-light map. We down-weight these updates in the identified arc regions, allowing the source and convergence to develop a consistent explanation of the arcs before restoring the full lens-light likelihood gradient.

Writing $W_L(\boldsymbol\theta,t)$ for the spatially and temporally varying weight, we modify the lens-light likelihood gradient as
\begin{equation}\label{eq:lens_light_gradient_mask}
 \widetilde{\nabla_L\mathcal L_{\rm data}}(\boldsymbol\theta,t)
 =W_L(\boldsymbol\theta,t)\,\nabla_L\mathcal L_{\rm data}(\boldsymbol\theta,t).
\end{equation}
The weight is $w_L(t)$ within the arc mask and unity elsewhere. During DAPS, $w_L(t)$ is initially small and gradually increases to unity, so the lens light can subsequently respond to residual emission in the arc regions. This operation modifies the data-likelihood gradient independently of the clump and hole penalties. The masks, coefficients and schedules are specified in Appendix~\ref{app:reg_settings}.

\subsubsection{Source-plane constraints and central gradient masking}\label{sec:source_mass_regularization}
\noindent\textit{Source-plane support.} The source prior favours galaxy-like morphologies, but it does not identify which regions of the source plane are supported by the observed lensed images. Without this information, part of the lens-light emission may be attributed to an extended or misplaced source. We therefore ray-trace the points within the observed arc mask through the current lens mapping and rasterize their positions onto the source-plane grid. After padding this supported region by three source pixels, we obtain the source-plane mask $M_{\rm bp}(\boldsymbol\beta,\kappa)$. We penalize positive source brightness outside the supported region with an unnormalized $L_1$ term,
\begin{equation}\label{eq:source_support_loss}
 \mathcal R_{\rm supp}=
 \sum_{\boldsymbol\beta}
 [1-M_{\rm bp}(\boldsymbol\beta,\kappa)]
 [S(\boldsymbol\beta)]_+.
\end{equation}
The mask is recomputed from the current deflection field but detached when evaluating this penalty, so its gradient acts on the source rather than directly on the convergence.

\vspace{\baselineskip}
\noindent\textit{Contaminant-masked flux.} For application to the real observations, we additionally penalize lensed-source emission in regions masked due to contamination from unrelated galaxies or stars, where the data likelihood provides no direct constraint. Unlike the back-projected source-plane support constraint, this penalty acts on the image grid before PSF convolution. Denoting the contaminant mask by $M_{\rm cont}$, the unnormalized $L_1$ loss is
\begin{equation}\label{eq:invalid_source_loss}
 \mathcal R_{\rm cont}=
 \sum_i M_{\rm cont}(i)
 [I_{\rm src}^{\rm pre}(i)]_+,
\end{equation}
where $I_{\rm src}^{\rm pre}$ includes the current source amplitude.

\vspace{\baselineskip}
\noindent\textit{Central gradient masking.} The central image region is particularly difficult to fit due to the dominant lens light. To avoid biases arising from imperfect modelling of the central lens light \citep[e.g.][]{Shajib2021SLACS}, we mask the contribution of central image pixels to the source likelihood gradient, except for pixels within identified lensed-source arcs. For real observations, we also apply this mask to the convergence likelihood gradient, whereas the mock reconstructions retain the convergence gradient. The reconstructed fields remain guided by the learned diffusion priors and the likelihood constraints from the unmasked image pixels. The mask radii and dataset-specific settings are given in Appendix~\ref{app:reg_settings}.

\subsubsection{Lens-mass constraints}\label{sec:compactness_regularization}
\noindent\textit{Arc-position compactness.} The convergence field determines where the multiple lensed images back-project onto the source plane. During the initial stage of inference, the flexibility of the pixelated source and convergence maps can allow weakly magnifying lens configurations that reproduce the observed arcs with an unphysical, under-magnified extended source. To discourage such solutions, we use the observed arc positions to impose a soft geometric constraint on the lens mapping. Let $\boldsymbol\beta_i(\kappa)=\boldsymbol\beta(\boldsymbol\theta_i,\kappa)$ be the back-projected position of an arc pixel at $\boldsymbol\theta_i$, and let $w_i$ be its mask weight. The weighted source-plane centroid and RMS spread are
\begin{equation}\label{eq:arc_bp_rms}
\begin{aligned}
 \bar{\boldsymbol\beta}&=
 \frac{\sum_i w_i\boldsymbol\beta_i}{\sum_i w_i},\\
 d_{\rm bp}&=\left[
 \frac{\sum_i w_i\lvert\boldsymbol\beta_i-
 \bar{\boldsymbol\beta}\rvert^2}{\sum_i w_i}
 \right]^{1/2}.
\end{aligned}
\end{equation}
We penalize only mappings for which this spread exceeds the adopted tolerance,
\begin{equation}\label{eq:arc_bp_compactness_loss}
 \mathcal R_{\kappa}=\bigl[d_{\rm bp}-d_{\max}\bigr]_+^2,
 \qquad d_{\max}=0.3\,\mathrm{arcsec}.
\end{equation}
This constraint acts on the relative positions of back-projected arc pixels without prescribing a convergence profile.

\vspace{\baselineskip}
\noindent\textit{Central-image suppression.} In cosmological simulations, gravitational softening produces artificially cored central mass profiles, shallower than those of real lens galaxies \citep{Enzi_2020_errstronglensing, ding2021tdlmc, He_2023_subhalodetectionstronglensing,Du2023BrokenPowerLaw}. These cores make the central (odd) image bright enough to appear in mock images, whereas in observed lenses it is highly demagnified and rarely detected \citep{RusinMa2001,Keeton2003LensCenters}. Since our coupled mass--light prior is trained on simulated galaxies whose central mass profiles may differ from those of the observed lenses, we introduce an additional regularization when the method is applied to real observations to prevent the reconstruction from favouring solutions with excessive central lensed-source emission in order to offset any central lens-light residuals (see Section~\ref{sec:discussion_priors}).

We penalize the amplitude-scaled, pre-PSF lensed-source brightness within a circular aperture about the foreground centre, excluding pixels in the observed arc mask. Writing $M_{\rm cen}$ for this region and $I_{\rm arc,pk}$ for the peak reference arc brightness, the $L_1$ loss is
\begin{equation}\label{eq:central_image_loss}
\mathcal R_{\rm cen}=\sum_i M_{\rm cen}(i)\bigl[\lvert I_{\rm src}^{\rm pre}(i)\rvert-\eta I_{\rm arc,pk}\bigr]_+,\quad \eta=10^{-3}.
\end{equation}
This penalty acts through the convergence update, with its aperture and schedule given in Appendix~\ref{app:reg_settings}. It is a soft constraint, so central emission can remain in the reconstructed solutions. We omit both this penalty and the central convergence-gradient mask for the mocks, allowing the reconstructions to retain central images produced by the cored simulation mass maps.
\section{Data and evaluation}\label{sec:data_eval}
\subsection{Training data}\label{sec:training_data}

\subsubsection{Background sources}\label{sec:data_sources} 
We train the source diffusion prior using the processed COSMOS dataset of \citet{Adam_2023}\footnote{\url{https://doi.org/10.5281/zenodo.6555463}}. This dataset consists of magnitude-limited ($m_{\rm F814W}<23.5$) HST/ACS galaxy postage stamps from the GREAT3 sample \citep{mandelbaum_2012_3242143}, spanning a range of observed galaxy morphologies and with a broad redshift distribution peaking at $z\sim0.5$ \citep{Kannawadi2015CosmicVariance}. The image processing includes bootstrapped background subtraction, random translations and rotations by multiples of $90^\circ$, cropping to $128\times128$ pixels, and intensity normalization to $[0,1]$ (see \citealt{Adam_2023} for full details). The augmented dataset contains 47\,955 images, with 42\,955 used for training and 5\,000 reserved for testing and the mock experiments described below. The source prior is trained independently of the foreground lens galaxies.

%\vspace{\baselineskip}
\subsubsection{Lens convergence and lens light}\label{sec:data_lenses} 
We construct paired lens convergence and light maps from galaxy halos in the IllustrisTNG TNG100-1 simulation \citep{Pillepich18IllustrisTNG,Nelson2019TNGDataRelease} at snapshot 91 ($z=0.1$). The simulation  adopts the Planck 2015 cosmology \citep{Planck2016} and has a comoving box of side length $110.7\,\mathrm{Mpc}$, with the data available through the IllustrisTNG public data release\footnote{\url{https://www.tng-project.org/data/}}. Following \citet{Adam_2023}, we select haloes with dark matter masses of at least $9\times10^{11}\,\mathrm{M}_{\odot}$. The lens-light maps are taken from the idealized Subaru Hyper Suprime-Cam $i$-band images of \citet{Bottrell2024}, generated using the SKIRT radiative transfer code with dust attenuation but without instrumental PSF convolution or observational noise. For each galaxy, we project and rasterize the mass distribution of its host friends-of-friends (FoF) halo following the approach of \citet{Adam_2023}. We adopt a physical field of view of approximately $48\,\mathrm{kpc}$, corresponding to a pixel scale of $0.06''$ on a $128\times128$ grid at the reference lens redshift $z_{\rm l}=0.5$. The mass projection centre, camera orientation and line of sight are matched to those of the corresponding stellar-light image. The projected mass maps are converted to dimensionless convergence using the critical surface density for reference redshifts $z_{\rm l}=0.5$ and $z_{\rm s}=1.5$. These redshifts are used only to construct the training maps, as \textit{the subsequent lensing calculation operates directly on dimensionless convergence}. Following the augmentation approach of \citet{Adam_2023}, we rescale the convergence maps to obtain Einstein radii uniformly distributed between $0.5''$ and $2.5''$, and apply random $90^\circ$ rotations to each convergence and lens-light pair. The stellar-light images are then resampled onto the convergence grid, producing spatially aligned maps with the same field of view and resolution.

We randomly split the haloes into training and test sets, keeping all projections of each halo within the same set. The resulting dataset contains 22\,768 augmented training pairs from 1\,425 distinct haloes and 1\,488 test pairs from 93 distinct haloes, with the test set also used for the mock experiments described below. The lens-light maps are normalized independently of the convergence maps, allowing the joint diffusion model to learn their spatial correlations without imposing a fixed mass-to-light ratio.

Both trained diffusion priors and their corresponding
training and test datasets are publicly available on
Zenodo\footnote{\url{https://doi.org/10.5281/zenodo.24577053}}.

\subsection{Mock lens test set}\label{sec:mock_data}
To test recovery against known underlying fields, we generate 5000 mock observations using COSMOS background sources and paired IllustrisTNG convergence and lens-light maps. The image-plane and source-plane fields of view are $7.68''$ and $2.5''$, respectively, both sampled on $128\times128$ pixel grids. We draw the Einstein radius uniformly between $0.5''$ and $2.0''$, and the post-PSF peak source-to-lens-light contrast over $-2\leq\log_{10}C\leq0.1$, where $C$ is the ratio of the peak lensed-source brightness to the peak lens-light brightness after PSF convolution. The source amplitude is drawn independently from the interval $[0.3,2.0]$, and the lens-light amplitude is determined to reproduce the sampled contrast. The generating parameters are sampled using a Latin-hypercube design, while the intrinsic source morphologies and sizes follow the COSMOS test sample as rendered over a field of view of $2.5''$.

To construct a mock sample with identifiable strong-lensing features, we select systems using their noiseless lensed-source images. Significant connected components are identified by smoothing the images with a Gaussian kernel of standard deviation one pixel, selecting pixels above 5 per cent of the smoothed peak intensity and grouping eight-connected pixels. A system is retained if at least two significant components are identified, or if its dominant component forms an extended arc or ring with an angular coverage of at least $180^\circ$, contains at least 80 per cent of the total flux in the detected components, has at least 80 per cent of its own flux within $0.5\theta_{\rm E}\leq r\leq1.5\theta_{\rm E}$, and has a flux-weighted radial standard deviation of no more than 35 per cent of its flux-weighted mean radius. To avoid using sources that are substantially truncated by the original COSMOS cutouts, we reject source cutouts when the outermost pixel border contains more than 1 per cent of the total positive source flux, or when at least three consecutive pixels along an edge exceed 5 per cent of the source peak. Systems failing these criteria are regenerated with new source--lens pairings to maintain 5000 images.

We convolve each mock image with a circular Gaussian PSF of $\mathrm{FWHM}\simeq0.09''$, evaluated on a normalized $19\times19$ pixel kernel. The mock-noise parameters are chosen through an empirical comparison with the reduced images of the SLACS observations described in Section~\ref{sec:slacs_data}, to approximate their spatially varying noise levels. For each mock, we draw a background noise level $\sigma_{\rm bg}$ and a signal-dependent variance coefficient $a_N$, and construct the pixel variance from the noiseless, PSF-convolved measurement $m_i$:
\begin{equation}\label{eq:mocknoise}
\sigma_i^2=\sigma_{\rm bg}^2+a_N\max(m_i,0).
\end{equation}
We sample independent Gaussian noise $n_i\sim\mathcal N(0,\sigma_i^2)$, with
\begin{equation}\label{eq:mocknoise_parameters}
\begin{split}
\sigma_{\rm bg}&\sim U(0.007,0.010),\\
a_N&\sim U(3.5,5.5)\times10^{-4}.
\end{split}
\end{equation}
The resulting variance map is held fixed during inference and supplied to the Gaussian likelihood in equation~\eqref{eq:likelihood}. 

For the mock experiments, we provide the known lens-light centre to the MGE fitting procedure to separate errors in the fit from those arising from automatic centre estimation. The mock arc masks are derived from the simulated lensed-source images, whereas the masks for real observations are drawn manually. Apart from these inputs, the reconstructions are performed without knowledge of the true convergence or source maps.

\subsection{Real observation data}\label{sec:slacs_data}

We apply the method to 37\footnote{We do not include J1432+6317 due to a data reduction issue with the original image cutout. The reconstruction attempts using this cutout are available in the \ourmodel\ results repository.} of the 38 SLACS systems classified as `Gold' by \citet[][hereafter \citetalias{Etherington_2022_Automatedlens}]{Etherington_2022_Automatedlens} and obtain usable reconstructions for 36 systems. We use HST F814W science images, noise products and PSFs produced via an early version of the \texttt{lensfoundry}\footnote{\url{https://github.com/lensfoundry/lensfoundry-hst}} pipeline (Lange, in prep.). While the latest data products are available through the \texttt{lensfoundry} repository, the versions used in this work are included in the \ourmodel\ GitHub repository. The supplied noise arrays are interpreted as per-pixel standard deviations, and have `bad columns' (where the HST ACS camera systematically fails its readout) interpolated over to form a smoothed noise map. These noise maps are then converted to variance maps for the diagonal Gaussian likelihood. We hand-draw the source-arc masks to identify regions containing source light, which guide the spatial regularization and are excluded from the MGE fit used to construct the lens-light reference.

For each system, we crop the observation to a field of view determined by the extent of the lensed-source arcs, with additional padding. The cropped observations retain a pixel scale of $0.05\,\mathrm{arcsec/pix}$ and range from $97\times97$ to $239\times239$ pixels. The source and convergence maps use fixed $128\times128$ grids. Rather than conditioning the reconstruction on individual lens and source redshifts, we vary the angular fields of view to account for differences in the apparent sizes of galaxies at different distances. The lens-plane field of view is set to match the cropped image plane, while the source-plane field of view and its centre are chosen individually based on the observed lens configuration. For most systems, a source-plane field of view between $1.5''$ and $3.5''$ allows the source to be adequately sampled on the grid.

As in the mock experiments, the lens-light amplitude is estimated using an auxiliary MGE fit before inference. The source-amplitude bounds are selected through preliminary reconstructions to provide a sufficiently broad interval for the fitted amplitude. The resolved image/lens-plane fields of view, source-plane fields of view, centre offsets and source-amplitude settings for the 36 reported systems are listed in Table~\ref{tab:slacs_source_configuration}. Arc masks and additional configuration details are available
in the \ourmodel\ GitHub repository. Further details of the MGE fitting and regularization settings are given in Appendices~\ref{app:mge} and~\ref{app:reg_settings}.

\subsection{Derived quantities}\label{sec:derived_quantities}
\subsubsection{Lens quantities}
We define the circular angular Einstein radius $\theta_{\rm E}$, measured in arcseconds, through the enclosed mean-convergence condition
\begin{equation}\label{eq:einstein_condition}
 \bar\kappa(<\theta_{\rm E})
 =\frac{2}{\theta_{\rm E}^2}\int_0^{\theta_{\rm E}}\!\kappa_{\rm circ}(\theta)\theta\,\mathrm d\theta=1,
\end{equation}
where $\kappa_{\rm circ}$ is the azimuthally averaged convergence about the central convergence peak of each map. We use this definition for mock recovery and for the comparison with published SLACS Einstein radii. The same radius sets the reconstruction groups, effective EPL fitting apertures and radial normalization for both datasets.

To compare mass shape and slope with parametric models, we fit an effective elliptical power law (EPL; \citealt{Tessore2015EPL}) to each convergence map after inference. In coordinates rotated into the fitted major-axis frame,
\begin{equation}\label{eq:effective_epl_summary}
\begin{aligned}
 \kappa_{\rm EPL}(\xi)&=\kappa_0(\xi/\theta_{\rm E})^{-t},\\
 \xi^2&=qx'^2+y'^2/q,\qquad \gamma'=1+t.
\end{aligned}
\end{equation}
Here $q$ is the minor-to-major axis ratio, and $\xi$ is an area-preserving elliptical radius. The position angle $\phi$ defines the orientation of the major axis relative to the image-plane $x$-axis, with the rotated coordinates given by
\begin{equation}
\begin{aligned}
 x' &= x\cos\phi+y\sin\phi,\\
 y' &= -x\sin\phi+y\cos\phi,
\end{aligned}
\end{equation}
where $(x,y)$ are coordinates relative to the fitting centre, with $x$ increasing to the right and $y$ downwards. To characterize the shape, orientation and radial slope of the mass distribution around the Einstein radius, we jointly fit $\kappa_0$, $q$, $\phi$ and $t$ by robust least squares in $\ln(\kappa)$ over a circular annulus $0.5\theta_{\rm E}\leq R\leq1.5\theta_{\rm E}$. We express the density slope as $\gamma'=1+t$, following the conventional three-dimensional power-law notation used in the strong-lensing literature, and convert the fitted position angles to degrees east of north for comparison with published SLACS measurements. The same fitting procedure is applied to the true and reconstructed mock convergence maps to assess the recovery of these mass parameters. Further details of the fitting procedure and the measurement of their radial variations are given in Appendix~\ref{app:mass_measurements}.

\subsubsection{Source quantities}
The source half-light radius $r_{50}$ is the radius containing half of the total source flux,
\begin{equation}\label{eq:hlr_definition}
 F(<r_{50})=\tfrac12F_{\rm total}.
\end{equation}
We use circular apertures centred on the positive-flux centroid of the full source map, with the same definition applied to reconstructed and ground-truth images. The total flux is the positive flux within the finite source field of view. We measure the lens-light half-light radius in the same way for the supplementary mock assessment. 

Since the flexibility of the joint reconstruction can produce fragmented source structures while preserving the overall source size and image fit, we assess fragmentation separately. To quantify spurious breakup of the source, we use the fraction of significant flux outside its largest connected component,
\begin{equation}\label{eq:frag_definition}
 f_{\rm frag}=1-\frac{F_{\rm largest,sig}}{F_{\rm sig,total}}.
\end{equation}
To identify the major components, we smooth each source map with a Gaussian kernel of standard deviation one pixel and select pixels above 5 per cent of the smoothed peak. Adjacent selected pixels (including diagonal neighbours) are grouped into connected components. We calculate $F_{\rm largest,sig}$ and $F_{\rm sig,total}$ by summing the flux within the largest component and all components, respectively, using the unsmoothed source map. We evaluate $f_{\rm frag}$ in the same way for the true source.

\subsection{Evaluation and reconstruction selection}\label{sec:evaluation}
The subscripts $\mathrm{rec}$ and $\mathrm{GT}$ denote reconstructed and true quantities, respectively. A mock reconstruction meets our joint-recovery definition if all three conditions hold:
\begin{equation}\label{eq:success}
\begin{aligned}
 \left|\theta_{\rm E,rec}/\theta_{\rm E,GT}-1\right|&\leq0.10,\\
 \left|r_{50,\rm rec}/r_{50,\rm GT}-1\right|&\leq0.10,\\
 f_{\rm frag,rec}-f_{\rm frag,GT}&<0.10.
\end{aligned}
\end{equation}
The fragmentation condition allows for structure present in the true source while penalizing additional fragmentation. Image fits are summarized by $\chi^2/N_{\rm valid}$, where $N_{\rm valid}=|\Omega|$ is the number of fitted pixels.

For each mock observation, we perform 10 independent reconstruction runs with different random initializations. Because distinct source, convergence and lens-light configurations can produce comparably low image residuals, selecting solely by minimum $\chi^2/N_{\rm valid}$ does not reliably recover the underlying fields (Appendices~\ref{app:mock_repeatability} and~\ref{app:mock_psnr}). For the smaller SLACS sample, degenerate or unphysical configurations can be excluded by grouping and inspecting the ensembles, whereas manual inspection is impractical across 5000 mock systems. We therefore use the recovery criteria on the known mock fields as an automated screen and select the lowest-$\chi^2/N_{\rm valid}$ run among those satisfying all three criteria. If none satisfies all three criteria, we prioritize Einstein-radius recovery, followed by source half-light radius and fragmentation, again selecting by minimum $\chi^2/N_{\rm valid}$ within the highest available category. Using $\chi^2/N_{\rm valid}$ to select within that set avoids optimizing directly on scalar error magnitudes and tests whether a physically successful solution is attained among the ten runs.

For each SLACS system, we perform 100 independent reconstruction runs starting from different realizations of Gaussian noise. We group the reconstructions according to their inferred Einstein radii, inspect the individual solutions and exclude clearly non-physical configurations. For each reported system, we select a primary reconstruction mode from which we derive the scalar summaries and pixelwise median maps. The scalar summaries give the median and empirical 16th--84th percentiles within this primary group, with the retained group size $N$ listed alongside the measurements. These intervals describe the spread among reconstructions rather than calibrated Bayesian credible intervals. We present both representative individual reconstructions selected through manual inspection of the retained primary group and pixelwise median maps of the retained reconstructions. The reported reconstructions and supporting diagnostics are presented in Section~\ref{sec:slacs_results} and Appendix~\ref{app:slacs_diagnostics}.
\section{Results}\label{sec:results}

\subsection{Mock reconstructions}\label{sec:mock_results}

We first evaluate the recovery of the Einstein radius, source size and morphology in the mock lens test set of 5000 systems, for which the underlying fields are known. As stated in Section~\ref{sec:evaluation}, we perform ten independent reconstructions per system and select the lowest-$\chi^2/N_{\mathrm{valid}}$ run among the physically successful solutions, or among partial-recovery runs otherwise. Of the 5000 selected reconstructions, 4797 ($95.9$ per cent) recover the Einstein radius to within $10$ per cent, compared with 3709 ($74.2$ per cent) for the source half-light radius. All three criteria, including the fragmentation criterion, are satisfied by 3500 reconstructions ($70.0$ per cent). Source-size mismatches therefore account for most of the reduction in joint recovery, with Einstein radius being the easiest quantity to recover (Appendix~\ref{app:mock_repeatability}).

\begin{figure*}
\centering
\includegraphics[width=\textwidth]{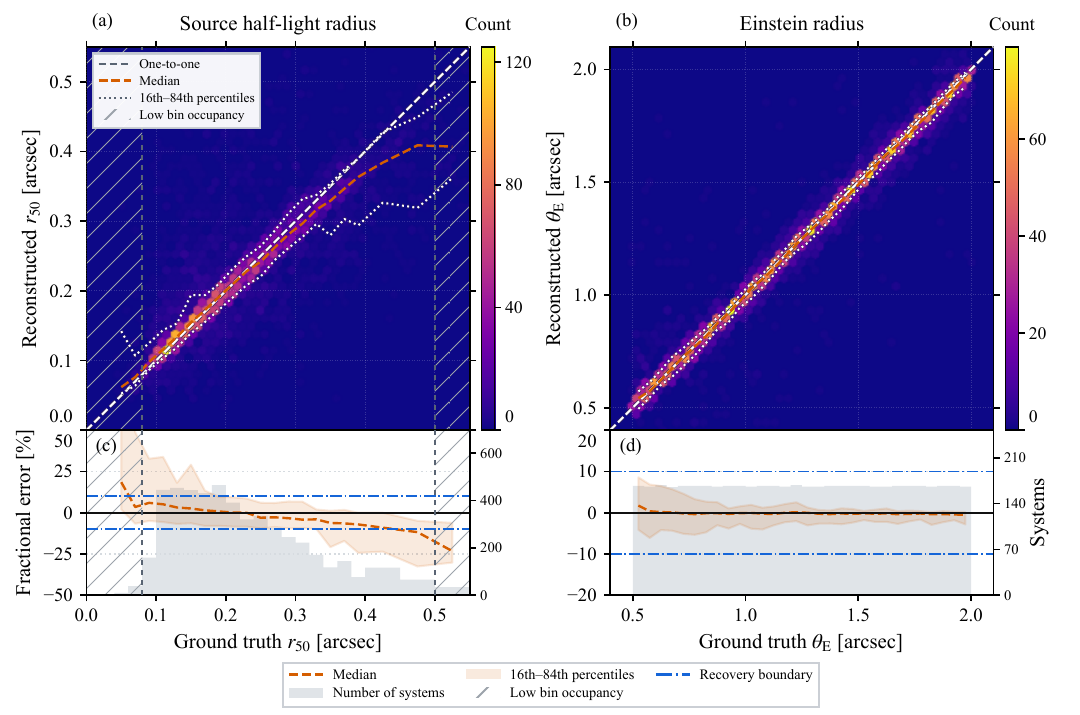}
\caption{Recovery of source half-light radius and Einstein radius in the 5000 mocks, using one selected reconstruction per system under the criteria in Section~\ref{sec:evaluation}. Upper panels show reconstructed versus true values, with binned medians and 16th--84th percentiles. Lower panels show fractional errors relative to truth. Dashed horizontal lines mark the $10$ per cent recovery boundaries. Grey histograms show the number of systems in each bin, and hatched regions mark bins containing fewer than 1 per cent of the total systems.}\label{fig:mock_recovery_overview}
\end{figure*}

For the 5000 mock systems, the median absolute fractional errors are $1.2$ and $6.8$ per cent for the Einstein radius and source half-light radius, respectively, and $2.5$ per cent for the lens-light half-light radius. The signed Einstein-radius and source-size errors have medians of $-0.2$ and $-0.5$ per cent, with corresponding 16th--84th percentile intervals of $[-3.1,+1.8]$ and $[-9.1,+9.2]$ per cent. In Figure~\ref{fig:mock_recovery_overview}, we show the reconstructed versus ground-truth Einstein radius and source half-light radius for the mock systems, along with how the fractional error varies with ground-truth values for those quantities. The binned median Einstein-radius errors remain close to zero, with a narrow percentile band across most of the sampled range, although the band shows a slight asymmetry towards underestimation and becomes wider (reconstructions have more scatter away from the ground truth) at smaller Einstein radii. The reconstructed source sizes also broadly follow the ground-truth values, although there is a trend towards overestimating the size of small sources and underestimating the size of large sources (however, the percentile band shows much greater scatter at the large end).

\begin{figure*}
\centering
\rotatebox{90}{%
\begin{minipage}{0.94\textheight}
\centering
\includegraphics[width=\linewidth]{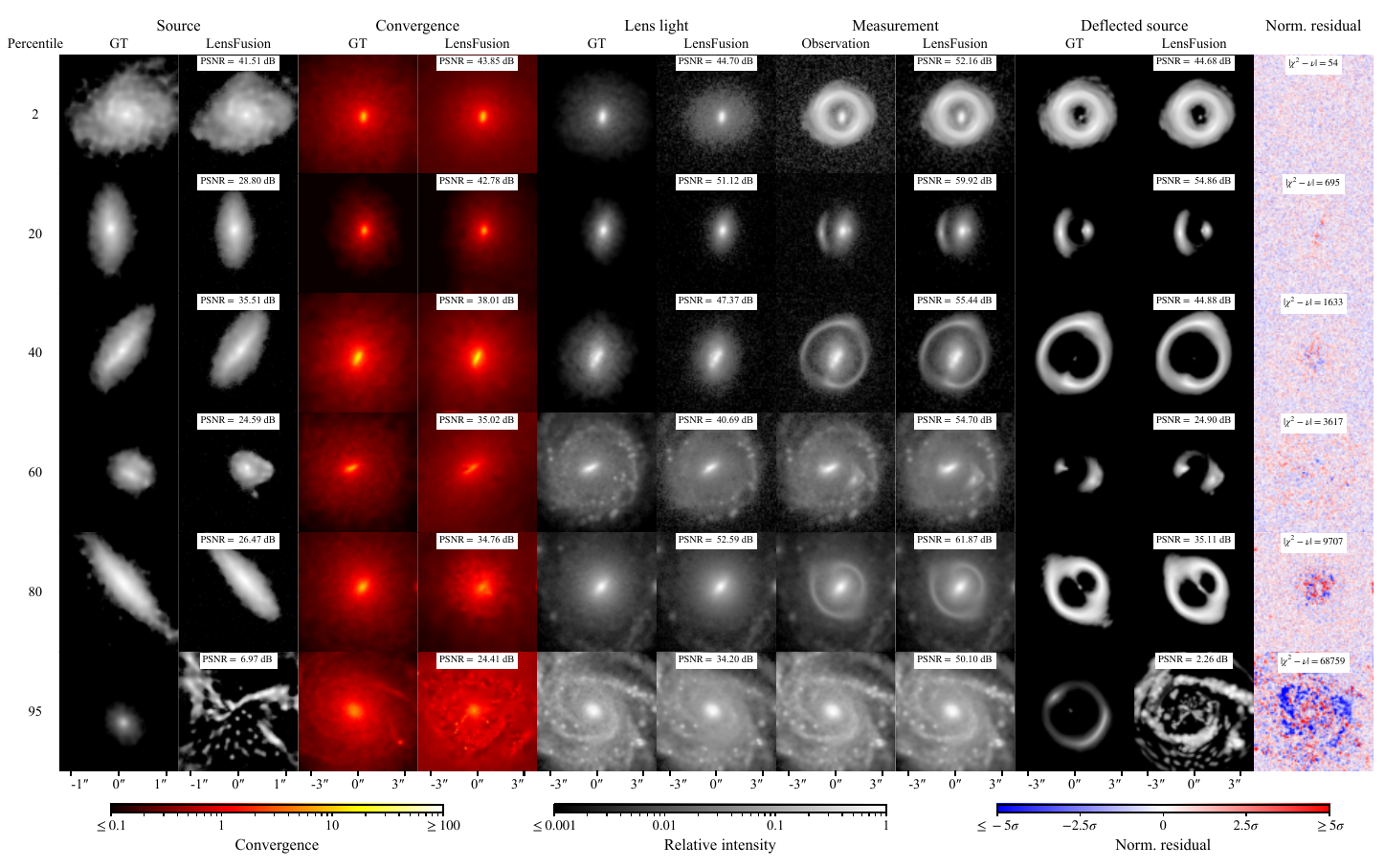}
\caption{Mock reconstructions spanning the image-fit residual ranking across all 5000 mock systems, rather than only the successful-recovery category. Each row shows a run selected using the recovery criteria in Section~\ref{sec:evaluation}. Paired columns compare the true and reconstructed source brightness, lens convergence and lens light. The remaining columns show the mock observation and predicted image, the true and reconstructed lensed-source emission, and the normalized image residual. The left labels give approximate percentiles of $|\chi^2-\nu|$, where $\nu=N_{\rm valid}$ counts the fitted pixels rather than formal degrees of freedom. Residuals are $(y-\mathcal A)/\sigma$, displayed over $[-5,5]$. Brightness maps use logarithmic relative-intensity scales. PSNR values are given in dB, following the definition in Appendix~\ref{app:mock_psnr}.}\label{fig:mock_ranked_gallery}
\end{minipage}%
}
\end{figure*}

We examine the reconstructed source, convergence and lens-light distributions through comparisons with the ground-truth mock fields, with examples shown in Figure~\ref{fig:mock_ranked_gallery}. The peak signal-to-noise ratio (PSNR) values annotated in the figure quantify pixel-level agreement with the corresponding ground-truth fields, as defined in Appendix~\ref{app:mock_psnr}. The examples show that the framework can reconstruct complex source morphologies and mass structures, with the first four rows reproducing the lensed arcs with relatively small image residuals. However, rows 1, 2 and 5 also show that seemingly correct reconstructions can be produced by over-compact sources accompanied by changes in convergence. These examples illustrate how the Einstein radius can remain well constrained even when the reconstructed source extent and detailed mass profile differ from the ground truth, with this source--lens-mass degeneracy discussed further in Section~\ref{sec:discussion_degeneracies}. The lower rows in Figure~\ref{fig:mock_ranked_gallery} represent higher percentiles of the image-fit residual distribution and illustrate larger discrepancies in the reconstructed fields, including difficulties in separating lensed-source emission from lens light where the two components strongly overlap. Additional successful reconstructions and examples from different recovery categories are presented in Appendix~\ref{app:mock_categories}.

\begin{figure*}
\centering
\includegraphics[width=0.95\textwidth]{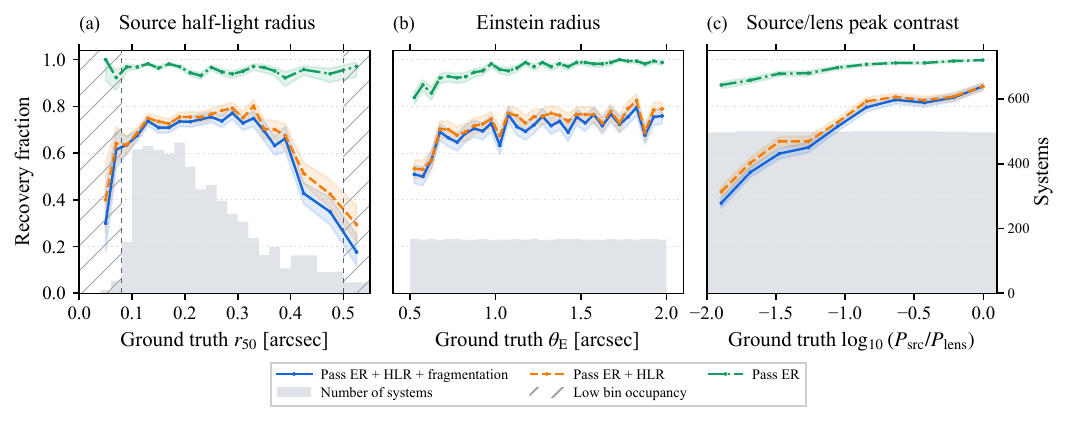}
\caption{Recovery fractions across the 5000 mock systems with ten jointly assessable runs as a function of true source half-light radius (HLR), Einstein radius (ER) and post-PSF peak source-to-lens-light contrast. Each fraction records whether at least one of ten independent reconstructions satisfies the criteria defined in Section~\ref{sec:evaluation}. Curves distinguish Einstein-radius recovery, joint ER and source-size (HLR) recovery, and full recovery including the source fragmentation criterion. Narrow bands indicate uncertainty in the binned fractions. Grey histograms show the number of systems in each bin, and hatched regions mark bins containing fewer than 1 per cent of the total systems.}
\label{fig:mock_robustness}
\end{figure*}

In Figure~\ref{fig:mock_robustness}, we examine the fraction of mock systems with at least one successful reconstruction among ten independent runs, binned by ground-truth source half-light radius, Einstein radius and post-PSF peak source-to-lens-light contrast. Einstein-radius recovery remains high across most configurations, whereas joint recovery decreases for larger sources, smaller Einstein radii and lower source contrast. The decline for larger sources is consistent with their increasing half-light-radius underestimation in Figure~\ref{fig:mock_recovery_overview}. The joint-scalar and full recovery fractions remain close across most configurations, with excess fragmentation accounting for an additional reduction in recovery beyond the two scalar criteria. At smaller Einstein radii, the lensed features may be less well resolved, while lower source contrast makes the lensed emission harder to distinguish from lens light. These effects may contribute to the observed variation in recovery. %The comparatively small difference between joint-scalar and full recovery indicates that excess fragmentation contributes less to the overall reduction in recovery. 

\begin{figure*}
\centering
\includegraphics[width=0.99\textwidth]{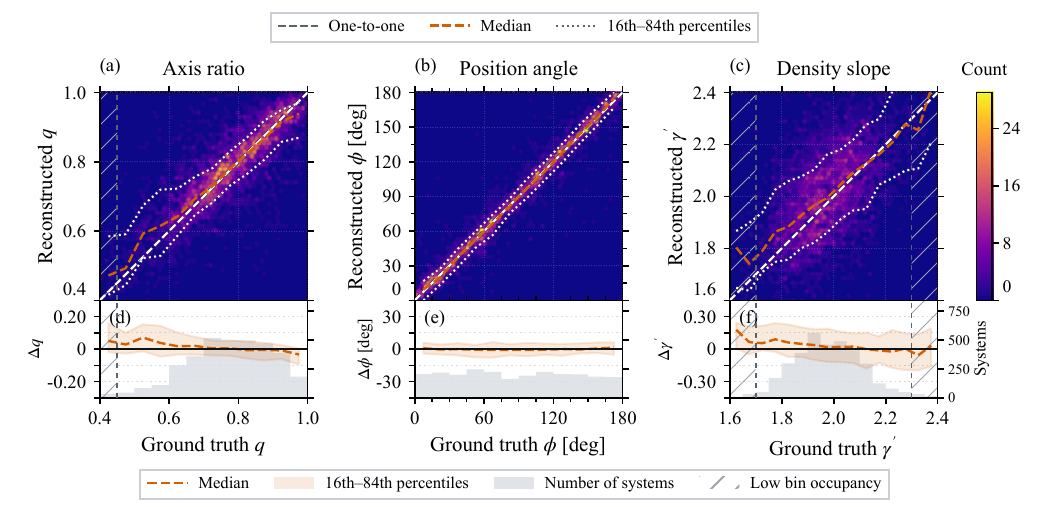}
\caption{
Recovery of effective mass parameters for the 3500 selected mock reconstructions satisfying all three joint recovery criteria, measured by elliptical power-law (EPL) fits to the ground-truth and reconstructed convergence maps over the nominal $0.5$--$1.5\theta_{\rm E}$ annulus. Upper panels compare reconstructed and true values, showing the one-to-one line, conditional medians and 16th--84th percentiles. Lower panels show the signed differences, $x_{\rm rec}-x_{\rm GT}$ (note the maximum position angle difference is $90^\circ$ due to rotational symmetry). Grey histograms show the number of systems in each ground-truth parameter bin. All parameters require converged EPL fits for both the true and reconstructed maps, and position angles additionally require $q<0.85$. Hatched regions mark bins containing fewer than 1 per cent of the systems.}\label{fig:mock_epl_calibration}
\end{figure*}

Among the 3500 selected mock reconstructions satisfying all three joint recovery criteria, we also assess the projected mass shape and density profile. We fit the same effective elliptical power-law (EPL) model over $0.5\theta_{\rm E}\leq R\leq1.5\theta_{\rm E}$ to the ground-truth and reconstructed convergence maps after inference, with the fitting procedure detailed in Section~\ref{sec:derived_quantities} and Appendix~\ref{app:mass_scalars}, and show the ground-truth to reconstruction comparisons in Figure~\ref{fig:mock_epl_calibration}. The reconstructed position angles closely follow the true orientations for the eligible non-circular systems, with little scatter. The axis ratios $q$ are also broadly consistent with the ground-truth values across the sampled range, although the axis ratio tends to be slightly overestimated at low $q$ (however, this could be related to low bin occupancy). For the effective density slope $\gamma'$, the reconstructed values agree more closely with truth at the peak of the true distribution (roughly isothermal), while shallower and steeper profiles tend to be overestimated and underestimated, respectively. This bias towards more common values is consistent with an influence from the learned mass prior, since the high and low $\gamma'$ profiles are less represented in the mock population.

We additionally compare the \textit{radial} mass structure with the ground-truth mock convergence maps using isodensity-contour fits and circularly averaged local density slopes (Appendix~\ref{app:mock_radial}; Figure~\ref{fig:mock_radial_comparison}). The ground-truth and reconstructed population median axis ratios and position angles broadly agree across the measured radial range, with little variation in angle with radius, and axis ratios tending to be constant outside the Einstein radius, and decreasing inside. The reconstructions also capture the radial variation in the median local density slope, which steepens towards the lens centre and varies less around the Einstein radius, but with a large scatter. Around the Einstein radius, the median slope is close to $\gamma'_{\rm loc}\simeq2$ (isothermal), with the 16th--84th percentile intervals spanning approximately $1.8$--$2.1$ for the ground truth and $1.8$--$2.3$ for the reconstructions. The reconstructed population broadly reproduces the radial trends and spread of the ground-truth density slopes.

\subsection{SLACS reconstructions}\label{sec:slacs_results}
\subsubsection{Joint reconstruction}
We next apply \ourmodel\ to 37 SLACS systems to examine joint reconstruction of source brightness, lens convergence and lens light in real strong-lensing observations. We obtain usable reconstructions for 36 systems, with the exception of J0841+3824 (Section~\ref{sec:discussion_degeneracies}). The reconstructions of J0956+5100 consistently exhibit a localized convergence enhancement indicative of possible substructure, although this feature is considered potentially spurious given the null detections in the literature (Appendix~\ref{app:slacs_galleries}). The inferred scalar measurements (e.g. effective power-law fits) for the 36 reported systems are listed in Appendix Table~\ref{tab:slacs_scalars}. Figure~\ref{fig:slacs_maps} shows the representative reconstructions from three example systems broken down into their reconstructed components and the residual to the observed image. The systems are: J0157-0056, a system with a complex extended, clumpy lensed-source morphology; J0252+0039, characterised by clean, extended, asymmetric arcs; and J1032+5322, a highly elongated lens galaxy which is known \citep{treu2011swells1} to be an edge-on spiral rather than the classic massive elliptical lens expected at low redshifts. Together, these examples show a range of source and lens-light morphologies that could be difficult to reproduce with simple parametric models. The complete collection of representative and pixelwise median maps is presented in Appendix~\ref{app:slacs_diagnostics}. The full reconstruction ensembles, diagnostic plots and derived measurements for the SLACS systems are available in a separate LensFusion results repository\footnote{\url{https://github.com/spilopelia/LensFusion-SLACS-results}}.

Across all reconstructed systems, the predicted images agree well with the observations and have low normalized residuals. The residuals lie mainly around the bright lens-galaxy centres \citep[as also found in traditional parametric modelling, e.g. ][]{Tan2024ProjectDinosI}, while a few systems also show mild residual structure near the arcs. However, low image residuals alone do not ensure physical accuracy, as seen in our mock tests where `correct' image reconstructions were achieved using degenerate source--lens configurations that did not necessarily match the inputs (Appendices~\ref{app:mock_repeatability} and~\ref{app:mock_psnr}; see Section \ref{sec:discussion_residuals} for a discussion).

\begin{figure*}
\centering
\includegraphics[width=\textwidth]{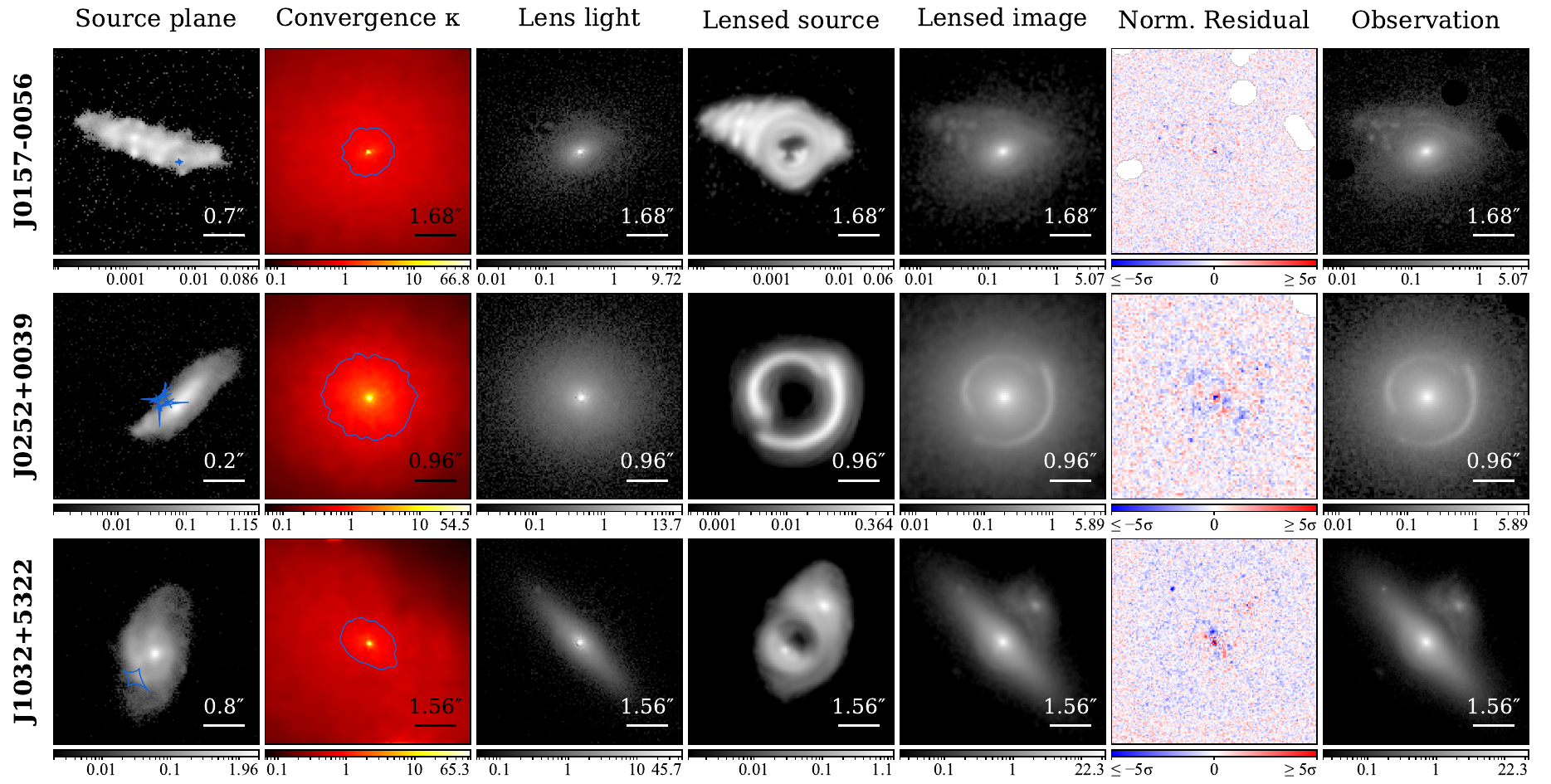}
\caption{
Representative reconstructions for three different SLACS systems: J0157-0056, J0252+0039 and J1032+5322. Columns (left to right) show the reconstructed source brightness, lens convergence, lens light, PSF-convolved lensed-source emission, predicted observation, normalized residual (between predicted and real observation) and real observation. Residuals are $(\mathcal A-y)/\sigma$, with the displayed range limited to $[-5,5]$. White regions in the residual maps and their corresponding black regions in the observation indicate pixels excluded from the likelihood via the contaminant mask. Other maps use individual logarithmic scales. Blue curves show the tangential critical curve (convergence column) and its source-plane caustic (source column). The source and lens-plane fields of view are selected separately for each system. The full collection of representative reconstructions and pixelwise median maps is presented in Appendix~\ref{app:slacs_diagnostics}.}\label{fig:slacs_maps}
\end{figure*}

\subsubsection{Comparison with published mass parameters}\label{sec:results_comparison}
To assess the mass properties inferred from the SLACS reconstructions, we compare the Einstein radii ($\theta_{\rm E}$), minor-to-major axis ratio ($q$), position angle ($\phi$) and power-law density slope ($\gamma'$), measured as described in Section~\ref{sec:derived_quantities}, with inferred values from \citetalias{Etherington_2022_Automatedlens}, \citet{Tan2024ProjectDinosI}, \citet{Shajib2021SLACS} and \citet{Legin25SLACSlensmodel} in Figure~\ref{fig:slacs_mass_comparison} (with median offsets and scatter given in Appendix Table~\ref{tab:slacs_literature_deviations}). Although these studies use parametric lens-mass models, they differ in their adopted profiles, modelling procedures and treatment of source and lens light. The overlapping samples contain 36, 20, 14 and 20 systems, respectively. We use the \citetalias{Etherington_2022_Automatedlens} comparison for the numerical summaries below because it covers all 36 reported systems. 

Our Einstein radii ($\theta_{\rm E}$) show close agreement with \citetalias{Etherington_2022_Automatedlens}, with a median absolute paired difference of $0.021\,\mathrm{arcsec}$ across 36 systems. The effective position angles also agree well for most systems, with a median absolute axial difference of $10.8^\circ$. The axis ratios ($q$) broadly follow the literature, with a median absolute paired difference of $0.10$ and scatter on either side of the reference values. In our pixelated reconstruction, axis ratios can vary with radius (see below), so a single effective $q$ does not fully capture the reconstructed mass morphology and may contribute to differences with the reference values.

A more systematic difference in our reconstructions appears in the effective density slopes ($\gamma'$). For the 36-system \citetalias{Etherington_2022_Automatedlens} comparison, the median reconstructed slope is $\gamma'=1.72$, with a median paired difference of $\Delta\gamma'=-0.39$ relative to the literature. Our slopes are also shallower on average than those reported by \citet{Tan2024ProjectDinosI}, \citet{Shajib2021SLACS} and \citet{Legin25SLACSlensmodel}, although the offsets vary across the respective overlapping samples, with this visible in Figure~\ref{fig:slacs_mass_comparison} and  Appendix Table~\ref{tab:slacs_literature_deviations}. Unlike the published values obtained using parametric mass models during inference which fit their model over the whole convergence map and are primarily constrained at the Einstein radius, our effective EPL slopes are fitted over the nominal $0.5$--$1.5\theta_{\rm E}$ annulus of pixelated convergence maps reconstructed under a learned mass prior. Differences in how the mass profiles are reconstructed and characterized may contribute to this systematic offset, as discussed in Section~\ref{sec:discussion_priors}.

\begin{figure*}
\centering
\includegraphics[width=1.0\textwidth]{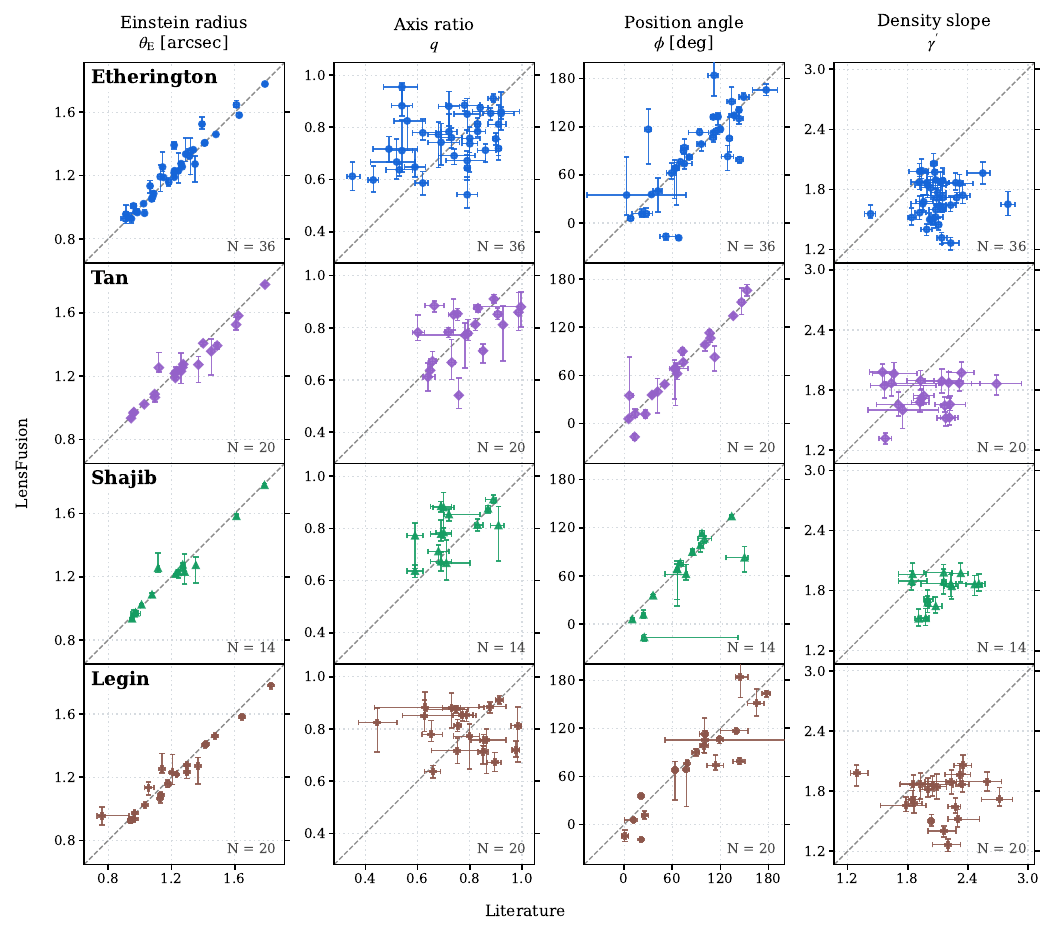}
\caption{Einstein radii ($\theta_{\rm E}$), effective axis ratios ($q$), position angles ($\phi$) and density slopes ($\gamma'$) compared with published values for the SLACS lens sample. Columns show the four mass parameters, and rows compare with \citet{Etherington_2022_Automatedlens}, \citet{Tan2024ProjectDinosI}, \citet{Shajib2021SLACS} and \citet{Legin25SLACSlensmodel}, respectively. Literature values are on the horizontal axes and \ourmodel\ values on the vertical axes; the number at the lower right of each panel indicates the number of overlapping systems modelled by both \ourmodel\ and the specific study. Our axis ratios, position angles and slopes are derived from effective EPL fits to reconstructed convergence over $0.5$--$1.5\theta_{\rm E}$. Error bars show literature uncertainties where provided and the empirical 16th--84th percentile intervals of our retained reconstruction groups. Note that position angles have $180^\circ$ rotational symmetry, and dashed lines indicate equality.}\label{fig:slacs_mass_comparison}
\end{figure*}

\subsubsection{Radial mass structure}

The systematically shallower effective EPL slopes reported above summarize the reconstructed convergence within the fitted annulus but do not describe its full radial structure. We therefore examine the radial variations in mass shape and density slope directly from the pixelated maps, as shown in Figure~\ref{fig:slacs_radial_population}, following the measurements described in Appendix~\ref{app:radial_mass_structure}. Across the SLACS population, the median axis ratio and position-angle twist vary relatively little with radius. The median local density slope, however, is shallower at intermediate radii and steepens towards the centre and beyond $\theta_{\rm E}$. This inner steepening is consistent with both the ground-truth and reconstructed mock profiles (Appendix~\ref{app:mock_radial}). Individual systems exhibit more substantial radial variations in mass orientation and local density slope than the population medians suggest. For example, J0157-0056 (Figure~\ref{fig:slacs_radial_example}) shows a position-angle change of roughly $90^\circ$ and a local density slope that decreases from approximately $2.1$ at the centre to $1.3$ at the Einstein radius before very slightly rising again outside $\theta_E$. These radial variations show that the shallower effective EPL slopes do not imply uniformly shallow inner mass profiles and that a single effective EPL model cannot fully characterize the reconstructed mass distributions.

\begin{figure*}
\centering
\includegraphics[width=\textwidth]{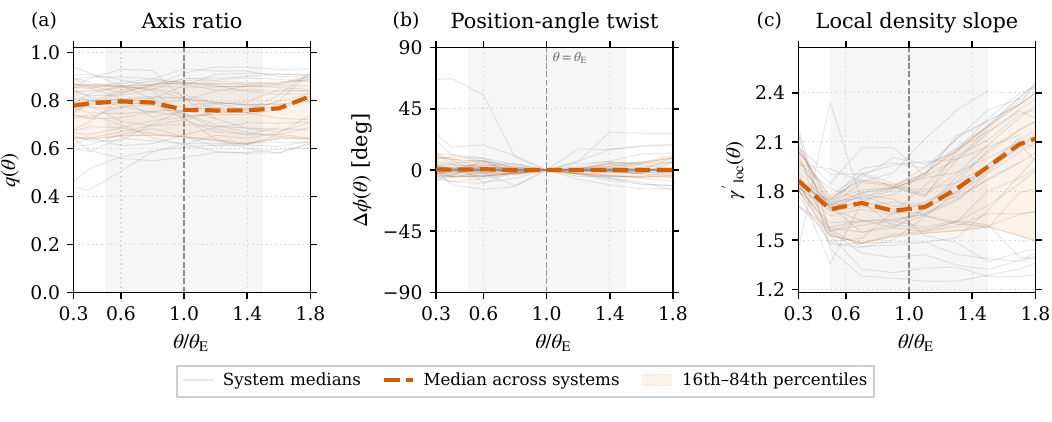}
\caption{Radial mass structure of the reported SLACS systems. Grey curves show system medians (i.e. the median value of all the accepted runs on that individual system), while orange dashed curves and bands show the median and 16th--84th percentiles \textit{across} systems. Isodensity-contour fits provide the axis ratio and position-angle twist, while local density slopes are measured from circularly averaged convergence profiles. Radii are normalized by each reconstruction's circular $\theta_{\rm E}$, and position-angle twist is measured relative to the contour orientation at the Einstein radius. The grey region marks the $0.5$--$1.5\theta_{\rm E}$ effective EPL fitting annulus, and the vertical dashed line marks $\theta_{\rm E}$. }
\label{fig:slacs_radial_population}
\end{figure*}
\section{Discussion}\label{sec:discussion}

\subsection{Reconstruction performance and computational cost}\label{sec:discussion_capabilities}

\ourmodel\ combines learned diffusion priors with a physical lensing model to jointly reconstruct source brightness, lens convergence and lens light as pixelated fields. In Section~\ref{sec:mock_results}, mock experiments demonstrate accurate recovery of the Einstein radius alongside the ability to reconstruct complex structures in the three fields, although the detailed physical recovery varies across systems. The reconstructions of 36 SLACS systems in Section~\ref{sec:slacs_results} demonstrate the feasibility of joint pixelated reconstruction on real systems with different source morphologies and lens-light distributions, with inferred Einstein radii closely agreeing with published parametric estimates.

The pixelated representation also allows the reconstructed fields to depart from prescribed parametric profiles, which is valuable since the lack of non-parametric variations such as radial variation in density slope \citep[e.g.][]{cao2022epl} or in ellipticity and position angle variance with radius \citep[e.g.][]{etherington2024shear} is considered to be the likely cause of observed biases in resulting models. Figures~\ref{fig:slacs_radial_population}, \ref{fig:mock_radial_comparison} and~\ref{fig:slacs_radial_example} show that \ourmodel\ can capture these radial variations, with the SLACS reconstructions exhibiting changes in mass orientation and local density slope with radius. The lens light is also seen to depart from its parametric MGE reference to include non-parametric structure and low-level deviations, while the source prior accommodates complex and extended emission.

The computational performance is another practical advantage of the framework. Training each diffusion prior requires approximately two days on four NVIDIA RTX A6000 GPUs, representing a one-time computational cost. Once trained, generating 100 reconstructions requires a mean inference time of $2.42$ hours for the mocks and $2.49$ hours for SLACS, both on a single NVIDIA RTX 4090 GPU. These timings exclude full-image lens-light MGE preparation, which is performed once per system and reused across reconstructions (Table~\ref{tab:runtime_breakdown}). The one-time training cost can therefore be shared across systems, allowing ensembles of joint reconstructions to be generated within a few hours on a single GPU.

\subsection{Comparison with previous diffusion-based methods}

Earlier diffusion-based approaches to strong-lensing reconstruction used priors learned from galaxy images to recover pixelated source brightness distributions while assuming a known lens mass distribution \citep{Karchev_2022_lenssource_DDRM,adam2022posteriorsamplessourcegalaxies}. More recent methods have extended diffusion-based inference to the lens mass distribution. \citet{Payeur2026} combined diffusion models with recurrent inference machines to generate joint posterior samples of pixelated source brightness and convergence from simulated lens observations, achieving noise-level image fits and approximately calibrated posterior samples without reconstructing lens light. Their method learns observation-conditioned posterior scores, whereas \ourmodel\ learns diffusion priors for the underlying fields and incorporates the observation likelihood during reconstruction. This separation allows the learned priors to be used with different noise and PSF models by modifying the likelihood rather than retraining.

Diffusion models have also been applied to the joint reconstruction of source and lens light while retaining a parametric lens mass model. \citet{Legin25SLACSlensmodel} applied separate diffusion priors for pixelated source brightness and lens light to 30 SLACS systems, modelling individual dithered HST exposures while accounting for uncertainties in the PSF and exposure alignment. Trained on $256\times256$ galaxy images from the PROBES dataset with upsampled $512\times512$ source reconstructions, their models recover finer source structures and generally show less prominent residuals near the bright lens centres than our reconstructions, which use reduced HST images with fixed PSFs and $128\times128$ grids. 

However, \citet{Legin25SLACSlensmodel} also found that their lens-light prior, trained on sums of $N$ S\'ersic profiles, was too restrictive for some lens galaxies and suggested training on observed galaxies or hydrodynamical simulations. In \ourmodel, we instead learn a coupled prior for lens convergence and lens light from paired maps of the same simulated galaxies, allowing their structural correlations to inform reconstruction without imposing a fixed analytic mass or light profile. Across the 20 SLACS systems common to both studies, the inferred Einstein radii agree closely despite the different mass representations, with a median absolute difference of $0.029$\, arcsec, whereas our effective density slopes are systematically shallower ($\Delta\gamma'=-0.32$; Table~\ref{tab:slacs_literature_deviations}). Together with the radial variations in mass shape and orientation captured by the pixelated convergence maps, these slope differences are discussed in Section~\ref{sec:discussion_priors}.

\subsection{Degeneracies in joint reconstruction}\label{sec:discussion_degeneracies}

Strong-lensing reconstruction is subject to a well-known degeneracy between the source brightness distribution and lens convergence. Jointly reconstructing the source, convergence and lens light adds further freedom, allowing distinct combinations of the three fields to reproduce similar lensed observations. 

The source--convergence degeneracy is reflected in the mock results, where the Einstein radius is recovered more consistently than the source extent and detailed mass structure. This distinction is physically possible because transformations such as the mass-sheet transformation \citep{Falco_1985_MSD} and its generalisation the source-position transformation \citep{Schneider_2014_SPT} can rescale the source and modify the convergence profile while preserving the tangential critical curve and hence the Einstein radius. In rows 1, 2 and 5 of the ranked reconstruction gallery in Figure~\ref{fig:mock_ranked_gallery}, more compact reconstructed sources reproduce similar lensed arcs when accompanied by compensating changes in convergence. Although these examples do not establish an exact source-position transformation, they illustrate how different source and mass distributions can reproduce similar observations.
These degeneracies help explain why recovery of the Einstein radius and source size alone does not ensure accurate reconstruction of the underlying fields, as shown in Section~\ref{sec:mock_results}. %Recovering the Einstein radius and source size alone therefore does not ensure accurate reconstruction of the underlying fields.

Beyond the source--convergence degeneracy, joint reconstruction must also separate lensed-source emission from overlapping lens light. Because likelihood updates are driven by image flux residuals, they constrain the combined predicted brightness without uniquely determining how overlapping flux should be divided between the two components. Different assignments of source and lens light can therefore produce comparable image fits, particularly given the flexibility of a pixelated lens-light map. This ambiguity is reflected in the lower mock joint-recovery fractions when the source-to-lens-light contrast is low (Figure~\ref{fig:mock_robustness}) and in the flux-assignment mismatches shown in Figure~\ref{fig:mock_qc_joint_mismatch}. Similar difficulties can persist in observed SLACS systems, where the lens-light map may absorb emission belonging to the lensed source.

To mitigate the source--lens-light degeneracy, we apply the regularization described in Section~\ref{sec:foreground_regularization}, which manages this decomposition without imposing a rigid parametric light profile. Its main strength is that it requires only a broad mask enclosing the arcs rather than an accurate prior separation of the two components. Because deviations from the auxiliary MGE reference are permitted within a tolerance and the penalty tapers off late in DAPS, the pixelated lens light remains flexible enough to capture asymmetric or strongly elongated structures across most SLACS systems, such as J1032+5322 (Figure~\ref{fig:slacs_maps}).

Its main weakness arises when the MGE reference itself is poorly constrained, either because the arcs obscure much of the fitted annulus or because diffuse lensed emission extends into the unmasked region. For J0841+3824, the faint counter-image overlaps the lens light and could not be separated reliably even with this regularization, preventing a usable reconstruction.\footnote{The reconstruction attempts for J0841+3824 are available in the LensFusion results repository.} Even among retained systems, localized excess lens light can remain difficult to disentangle near the arcs, as seen alongside a prominent convergence feature in J0956+5100 (Appendix~\ref{app:slacs_galleries}) and in the low-contrast mock examples (Figure~\ref{fig:mock_qc_joint_mismatch}).

\subsection{Reconstruction reliability}\label{sec:discussion_residuals}

A direct consequence of these degeneracies is that image-plane residuals alone cannot establish whether a reconstruction is physically accurate. When a flexible pixelated model can trade off source structure, convergence and lens light to fit the observed fluxes, competing solutions can achieve nearly indistinguishable data agreement. In Appendix~\ref{app:mock_repeatability}, we use mock ensembles to quantify the limitations of selection based only on image residuals: choosing the run with the lowest $\chi^2/N_{\rm valid}$ from ten stochastic initializations achieves joint physical recovery for only $40.0$ per cent of mock systems, compared with the $70.0$ per cent recovery rate attained across the same runs when physical criteria are used. Yet the median fit quality of the two selections is virtually identical ($\chi^2/N_{\rm valid}=1.13$ versus $1.14$), showing that minimum-$\chi^2$ selection frequently picks degenerate solutions with inaccurate source sizes or morphologies.

To test whether this limitation reflects measurement noise rather than genuine degeneracy, we also evaluate pixelwise agreement against the noiseless mock references using the PSNR (Appendix~\ref{app:mock_psnr}, Table~\ref{tab:mock_psnr}). Even when compared against the noiseless image, reconstructions that fail at least one physical criterion exhibit a similar median predicted-image PSNR ($55.67$ dB) to fully recovered systems ($56.31$ dB), despite scoring substantially lower in source PSNR ($24.86$ versus $31.29$ dB) and convergence PSNR ($34.71$ versus $40.98$ dB). Similar agreement in the image plane therefore does not imply similar accuracy in the recovery of the physical fields, because compensating changes among the three components can cancel in the projected image.

For observed lenses such as SLACS, where ground truth is unavailable, image residuals remain useful for rejecting poor fits but are insufficient on their own to select physically reliable solutions from multi-modal ensembles, which is why in Section~\ref{sec:evaluation} we grouped and visually inspected the SLACS reconstructions to examine differences in the inferred source, convergence and lens light beyond their image residuals.

\subsection{Prior influence and reconstructed mass profiles}\label{sec:discussion_priors}

Lensing observations alone do not uniquely determine the underlying fields, so the learned priors play an important role in guiding the reconstructions towards galaxy structures represented in their training data. For the background source, the processed COSMOS training images are typically centred, smooth and centrally concentrated, which motivates adjusting the source-plane centre for off-axis SLACS systems (Table~\ref{tab:slacs_source_configuration}). While this prior is well suited to regular galaxies, it may favour an additional bright, compact central component in sources with diffuse and irregular morphologies, as seen in J0008-0004 and J0822+2652 (Figure~\ref{fig:slacs_representative_01}). The predicted images still match the observations well because the flexible lens-light model can compensate for the additional lensed-source emission. These examples show that a good image fit does not preclude the presence of a compact central source component favoured by the prior but not necessarily required by the observations.

The learned mass prior similarly influences the reconstructed mass profiles. Because the prior is trained on IllustrisTNG galaxies from a single snapshot at $z\simeq0.1$, the resulting mass profiles are informed by the training distribution, just as parametric modelling depends on assumptions about the mass distribution. In the mock comparisons (Section~\ref{sec:mock_results} and Figure~\ref{fig:mock_epl_calibration}), effective position angles and axis ratios broadly follow the ground-truth values. The reconstructed effective density slopes agree more closely with the ground truth in the more populated regions of the distribution, while unusually shallow and steep profiles tend to be overestimated and underestimated, respectively, indicating some influence from the learned mass prior. Nevertheless, the radial comparisons show that the reconstructions recover both the radial trends and the population spread of the ground-truth density slopes, including their steepening towards the lens centre (Figure~\ref{fig:mock_radial_comparison}).

For the SLACS sample, the inferred density slopes also depend on how the mass distribution is modelled and characterized. Our effective EPL slopes are systematically shallower than published parametric estimates (Section~\ref{sec:slacs_results} and Figure~\ref{fig:slacs_mass_comparison}). Our slopes are fitted to the reconstructed convergence over a finite annulus after inference, whereas the published analyses adopt parametric mass profiles over the full lens plane during inference. A further difference is the inclusion of a separate external shear component in the published models, which is not explicitly modelled in \ourmodel. Unlike a single EPL profile, the pixelated mass representation allows the local density slope to vary with radius, as seen in Figure~\ref{fig:slacs_radial_population}, where the reconstructed SLACS profiles steepen towards the centre and beyond the Einstein radius. Radial variations in density slope are also present in the ground-truth mock profiles and recovered in our reconstructions (Appendix~\ref{app:mock_radial}). Departures from single power-law density profiles have also been suggested by previous studies of early-type lens galaxies \citep{Etherington2023BulgeHalo}.

Given the source--convergence degeneracies discussed in Section~\ref{sec:discussion_degeneracies}, the learned mass prior may influence which radial profiles are favoured among solutions that reproduce similar lensed images. In particular, the absence of explicit conditioning on redshift, physical scale or resolution in the prior may limit how well the learned mass distribution represents the observed SLACS galaxies. The systematically shallower effective slopes compared with published parametric estimates (Figure~\ref{fig:slacs_mass_comparison}) therefore need to be interpreted in the context of the radial freedom of the pixelated mass model, lensing degeneracies and assumptions encoded in the learned prior.

The inner mass profiles are also relevant to the interpretation of central lensed-source emission. As discussed in Section~\ref{sec:compactness_regularization}, the artificially softened central mass profiles of the simulated galaxies motivate the use of central-image regularization for the SLACS reconstructions. Under this soft regularization, most representative SLACS reconstructions avoid prominent central images, although central emission still appears in a few systems such as J0959+0410, J2238-0754 and J2300+0022 (Figures~\ref{fig:slacs_representative_02} and~\ref{fig:slacs_representative_04}). Inspection of the retained reconstruction ensembles suggests that central emission occurs more frequently in systems where the lensed arcs extend closer to the lens centre. This empirical trend is illustrated by three examples, J0029-0055, J2341+0000 and J1630+4520 (Appendix~\ref{app:slacs_central} and Figure~\ref{fig:slacs_central_structure}). Comparisons between the central-bright and central-faint subsets reveal differences in the innermost convergence profiles that vary across systems, with more similar profiles at larger radii. The central emission in these reconstructions is a model-predicted feature influenced by the learned prior and regularization, rather than an observational detection of a central image. The pixelated lensing calculation can also introduce a small amount of central lensed-source emission, as shown by the controlled comparison against analytical EPL deflections in Appendix~\ref{app:central_discretization} (Figure~\ref{fig:central_discretization}).

\subsection{Future directions}\label{sec:discussion_future}

Future work could build on these results by broadening the training data and conditioning of the learned priors. In particular, for the source prior, including more irregular and disturbed galaxies from deep surveys such as CANDELS \citep{Kartaltepe2015CANDELS}, and using higher-resolution or PSF-deconvolved images better matched to the source-plane resolution, could reduce the preference for smooth, centrally concentrated source reconstructions noted in Section~\ref{sec:discussion_priors}. Likewise, training the coupled mass--light prior across multiple simulation snapshots, with explicit conditioning on redshift, physical scale and angular resolution, would extend it to a wider range of lens structures and observing conditions, and is seen as an essential follow-up to this paper given the expectation of galaxy evolution and the comparatively high-redshift lens galaxies being discovered by JWST and Euclid \citep{nightingale2025cowls1, nersesian2026euclid}.

Beyond expanding the training data, controlled comparisons within the same framework could quantify the sensitivity of the inferred mass profiles to the choice of learned prior. Because \ourmodel\ separates prior learning from the lensing likelihood, alternative assumptions can be evaluated while keeping the remaining inference procedure fixed. For example, the mass--light prior could be trained on independent simulations such as EAGLE \citep{Schaye2015EAGLE} or COLIBRE \citep{schaye2026colibre} or replaced with uncoupled priors. Comparing the resulting density slopes and radial profiles would test whether departures from single power-law profiles persist across different modelling assumptions.

Improved priors alone, however, cannot fully distinguish source, convergence and lens-light distributions that produce nearly identical lensed images. Additional observations of the same lens system could help constrain these degeneracies. For example, a multi-band forward model could share the same convergence map while allowing source brightness, lens light, PSF and noise to vary between bands. Such joint modelling has been shown to tighten constraints on lens parameters \citep{Qu2026Multiband}. The resulting colour information could help separate overlapping lensed-source emission and lens light, directly addressing the flux-assignment difficulties encountered in our SLACS reconstructions. Stellar velocity-dispersion measurements, available for many SLACS lenses, could also provide complementary dynamical constraints on the mass distribution \citep{Koopmans2006SLACSDynamics,Coles2014GLASS}. Incorporating these measurements into the inference could help reduce the source--convergence degeneracy by constraining mass profiles that otherwise reproduce similar lensed images, with additional dynamical modelling needed to connect the reconstructed convergence to the observed stellar motions.

Radio-wavelength observations offer another route since there is often weak or no flux from galaxies at the redshifts of common lenses, allowing the lensed source to be observed with less or no contaminating lens light. Existing interferometric lens-modelling methods have already demonstrated the reconstruction of lensed sources and lens-mass distributions directly from measured visibilities \citep[e.g.][]{Powell2021Visibility}. Extending \ourmodel\ to radio data would therefore require a visibility-space forward model, appropriate noise treatment and suitable source priors. Because separating source and lens light is one of the primary optical degeneracies (see Section~\ref{sec:discussion_degeneracies}), combining optical and radio observations within the same framework would anchor both the source and convergence where optical flux assignment remains ambiguous.

Beyond improving observational constraints, applying joint pixelated reconstruction to observed lenses also requires ways to assess the inferred fields without known ground truth. As mentioned in Section~\ref{sec:discussion_residuals} (and Appendices~\ref{app:mock_repeatability} and~\ref{app:mock_psnr}), the discrepancy between image agreement and physical recovery in our mock tests motivates independent physical checks on the reconstructed source and convergence. One possibility is to compare the reconstructed source and lens-galaxy properties with independent galaxy populations using out-of-distribution methods \citep[e.g.,][]{Zhou2025GalaxyOOD}, flagging unusual structures despite good image agreement. Because an unusual galaxy is not necessarily unphysical, these diagnostics would first need to be tested on mocks with known ground truth before complementing selection criteria that do not rely on known underlying fields.

Finally, extending the framework to large observational samples requires reducing both the manual workload and the computational cost per system. Currently, image preparation, source-arc masking, selection of source-amplitude bounds, auxiliary lens-light fitting and visual screening of reconstruction ensembles require system-by-system effort (Sections~\ref{sec:slacs_data} and~\ref{sec:evaluation}). Automated strong-lens image decomposition and segmentation methods \citep{Zhong2025GGSLUNet,Euclid2026AstroVinkTREX} could provide initial estimates of lens light and lensed-source emission, as well as masks for arcs and contaminants, reducing the manual preparation required for each system. Additionally, automated quality checks could flag reconstructions needing manual review. Meanwhile, faster diffusion sampling, distillation or latent diffusion models \citep{Rombach2022LDM} could further reduce ensemble generation costs below the runtime reported in Section~\ref{sec:discussion_capabilities}, provided reconstruction accuracy and posterior diversity are preserved. Together, these developments would help translate the computational efficiency demonstrated here into more reliable joint reconstructions for the growing strong-lens samples from ongoing and forthcoming wide-field surveys, including Euclid, LSST, Roman and CSST \citep{euclidcollaboration2026eucliddatarelease1,Coll15Forcast,RomanView2025,Cao2024CSSTStrongLensing}.

\section{Conclusions}\label{sec:conclusions}

We have presented \ourmodel, a framework for jointly reconstructing source brightness, lens convergence and lens light as pixelated maps from observed and synthetic strong-lensing images. Learned diffusion priors encode information about source galaxy morphology (from real HST images) and the relation between lens-galaxy mass and light (from hydrodynamical simulations), while a differentiable lensing model constrains their combined prediction (Sections~\ref{sec:method} and~\ref{sec:data_eval}). Unlike approaches that prescribe global analytic profiles for the reconstructed fields, our framework infers their spatial distributions without restricting the lens mass to a particular parametric form. This flexibility allows us to examine complex mass distributions, including localized substructures and variations in mass orientation, alongside non-parametric source and lens-light maps. Because the diffusion priors are learned separately from the observation model, different noise and PSF models can be incorporated through the likelihood without retraining the priors. The framework also achieves a mean inference time of $2.5$ hours for 100 SLACS reconstructions on a single NVIDIA RTX 4090 GPU (excluding one-time MGE preparation), making it feasible to generate reconstruction ensembles for large observed lens samples.

In Section~\ref{sec:mock_results}, we evaluated \ourmodel\ on 5000 mock systems, performing ten independent reconstructions per system to examine whether physically accurate solutions could be obtained. Among the selected reconstructions, the Einstein radius is recovered to within $10$ per cent for $95.9$ per cent of systems, with a median absolute error of $1.2$ per cent (Figure~\ref{fig:mock_recovery_overview}). The joint Einstein-radius, source-size and non-fragmentation criteria are satisfied for $70.0$ per cent of systems. These results demonstrate that the framework can attain physically successful reconstructions with just ten independent initializations (compared to the hundreds of live points used in nested-sampling approaches to lens modelling), while the reconstruction examples reveal the degeneracies that limit recovery of the source properties. Different source, convergence and lens-light distributions can reproduce similar lensed images, so accurate Einstein-radius recovery and good image agreement alone do not guarantee recovery of the source size or morphology.

In Section~\ref{sec:slacs_results}, we obtained joint reconstructions for 36 SLACS strong-lensing systems with \ourmodel. To compare their mass properties with published parametric estimates, we fitted effective elliptical power-law profiles to the reconstructed convergence maps over a nominal $0.5$--$1.5\theta_{\rm E}$ annulus. In Figure~\ref{fig:slacs_mass_comparison} we showed the comparison with \citet{Etherington_2022_Automatedlens}, where the reconstructed Einstein radii have a median absolute paired difference of $0.021\,\mathrm{arcsec}$, with good agreement in effective position angle for most systems. The effective axis ratios show broader differences, while the density slopes fitted over this annulus are systematically shallower than the published estimates, with a median paired difference of $\Delta\gamma'=-0.39$. Compared with other literature results  \citep{Tan2024ProjectDinosI,Shajib2021SLACS,Legin25SLACSlensmodel}, our results show broadly consistent Einstein radii and position angles across the smaller overlapping sets of systems, together with a similar tendency towards shallower effective density slopes.

The pixelated convergence maps reconstructed with \ourmodel\ also allow us to examine variations in mass shape and density profile with radius (also see Appendix~\ref{app:radial_mass_structure}). In Figure~\ref{fig:slacs_radial_population} and Section~\ref{sec:slacs_results}, individual SLACS reconstructions exhibit changes in mass position angle and local density slope with radius, while the reconstructed population median density slope steepens towards the centre and beyond the Einstein radius, with shallower slopes at intermediate radii. These radial variations illustrate how pixelated reconstruction allows the mass profile to vary with radius without imposing a fixed power-law form, providing an important distinction from the parametric models used in the literature comparisons.

Although pixelated reconstruction allows more general mass distributions, the interpretation of their detailed structures remains subject to lensing degeneracies and the assumptions encoded in the learned priors. In Section~\ref{sec:mock_results}, the mock results show that the Einstein radius and effective position angle are recovered more consistently than the reconstructed effective density slopes, which tend towards more common values in the mock population. The reconstructions also recover the radial trends and population spread of the ground-truth density slopes, including their steepening towards the lens centre (Appendix~\ref{app:mock_radial}). For the SLACS reconstructions, the systematically shallower effective slopes need to be interpreted in the context of the radial freedom of the pixelated mass model, the subsequent EPL fitting, lensing degeneracies and the learned mass prior. In particular, the coupled mass--light prior is trained on a single IllustrisTNG snapshot without explicit conditioning on redshift, physical scale or resolution, which may limit how well it represents the observed lens galaxies. Nevertheless, \ourmodel\ is not tied to this particular prior, allowing alternative galaxy populations and mass--light assumptions to be examined within the same reconstruction framework.

As discussed in Section~\ref{sec:discussion_future}, future work could broaden the training populations and conditioning of the learned priors, examine how modelling assumptions influence the inferred mass profiles, and incorporate multi-band observations to constrain degeneracies among source brightness, convergence and lens light, or radio-wavelength observations to remove lens light altogether. Selection criteria that do not require known ground truth, together with increasingly available automated image preparation and faster inference, would also support applications to larger observational samples. 
These developments would build on the computational efficiency demonstrated here and enable more reliable joint pixelated reconstructions for the growing strong-lens samples from ongoing and forthcoming surveys.
\section*{Acknowledgements}
We thank Alexandre Adam for providing access to the original data product from his work. We also thank Connor Bottrell for his assistance in processing the SKIRT data product, and Jeremy Lim for helpful discussions.

TKC is supported by the `Improvement on Competitiveness in Hiring New Faculties' Funding Scheme (4937210-4937211-4937212), the Direct Grant projects (4053662,4443786,4053719) from the Chinese University of Hong Kong, and the Research Grants Council (RGC) Early Career Scheme (24301524). SL and TKC are also supported by Research Committee: Strategic Seed Funding for Collaborative Research Scheme at the Chinese University of Hong Kong 2024.

The calculations were performed on the Chinese University of Hong Kong (CUHK) Physics Department and Central High-Performance Computing Cluster. We thank Jason Chan, Edward So, Helen Chan, and Nicky Leung for their assistance.

\section*{Data availability}
The trained source and coupled mass--light diffusion priors,
together with the training and test datasets used in this work,
are publicly available on Zenodo at
\url{https://doi.org/10.5281/zenodo.24577053}.
The SLACS reconstruction products, scalar measurements and analysis configurations are available in the LensFusion results repository at \url{https://github.com/spilopelia/LensFusion-SLACS-results}.

\section*{Code availability}
The \ourmodel\ implementation, including the reconstruction
framework, mock experiments and evaluation procedures,
is publicly available at
\url{https://github.com/spilopelia/LensFusion}.

\bibliographystyle{mnras}
\bibliography{references}
\clearpage
\appendix
\section{Diffusion models and numerical implementation}\label{app:numerics}

\subsection{Model-space representations}\label{app:mappings}
As described in Section~\ref{sec:diffusion}, the diffusion models operate on rescaled source and lens-light maps and compressed convergence maps, each sampled on a $128\times128$ grid. We convert the clean diffusion-space source and lens-light maps $x_{0,S}$ and $x_{0,L}$ to normalized surface brightness through
\begin{equation}\label{eq:light_linking}
 S_{\rm norm}=\operatorname{clip}_{[0,1]}\!\left(\frac{x_{0,S}+1}{2}\right),\quad
 L_{\rm norm}=\operatorname{clip}_{[0,1]}\!\left(\frac{x_{0,L}+1}{2}\right).
\end{equation}
The physical brightness maps are then given by
\begin{equation}
 S=a_S S_{\rm norm},\qquad L=a_L L_{\rm norm},
\end{equation}
where $a_S$ and $a_L$ are the source and lens-light brightness amplitudes, respectively.
For the convergence channel, we recover the physical convergence from $x_{0,\kappa}$ through
\begin{equation}\label{eq:kappa_linking}
 \kappa=\operatorname{clip}_{[0,200]}\!\left[a_\kappa\sinh(x_{0,\kappa})\right],\qquad a_\kappa=1,
\end{equation}
corresponding to the forward compression $x_{0,\kappa}=\operatorname{asinh}(\kappa/a_\kappa)$. We use the resulting $S$, $\kappa$ and $L$ maps to calculate the predicted lensed image.

\subsection{Network architecture and training time}\label{app:prior_training}
The source and coupled mass--light priors are trained separately on the COSMOS and IllustrisTNG datasets described in Section~\ref{sec:training_data}. As described in Section~\ref{sec:diffusion}, both models use a DDPM U-Net with residual blocks, scale-shift normalization and self-attention at the $16\times16$ resolution of the feature maps. The source network takes a single channel containing source brightness, while the coupled network takes aligned convergence and lens-light channels. The coupled U-Net includes a one-dimensional input reserved for lens-redshift conditioning. The model used here is trained on a single simulation snapshot without redshift conditioning.

Table~\ref{tab:prior_architecture} gives the architectures and training settings of the models used for the reported reconstructions. Both models were trained independently with the AdamW optimiser \citep{loshchilov2019decoupled} for 200\,000 updates, with an exponential moving average of the weights used during inference. Each training run took approximately two days using four NVIDIA RTX A6000 GPUs.

\begin{table*}
\centering
\small
\setlength{\tabcolsep}{6pt}
\renewcommand{\arraystretch}{1.15}
\caption{\textbf{Diffusion-prior architecture and training configuration.}
Network architecture, diffusion process, and optimization settings for the source and coupled mass--light denoisers. The same configuration is used for both priors unless otherwise stated. The 1000-step linear DDPM schedule is used in the reported reconstructions.}
\label{tab:prior_architecture}
\begin{tabularx}{\textwidth}{@{}p{0.34\textwidth}X@{}}
\toprule
\textbf{Item} & \textbf{Value} \\
\midrule
Implementation & OpenAI \texttt{guided-diffusion} U-Net implementation \\
\midrule
\multicolumn{2}{@{}l}{\textit{Model (denoiser network)}}\\
Backbone & U-Net denoiser \\
Input / resolution & $1\times128\times128$ (source); $2\times128\times128$ (coupled mass--light) \\
Base channels & 128 \\
channel multipliers & (1, 1, 2, 3, 4) \\
Residual blocks & 2 per level \\
Self-attention & At $16\times16$ feature resolution \\
Attention heads & 4 (head channels: 64) \\
ResBlock up/downsampling & Enabled \\
Normalization & Scale-shift normalization enabled \\
Variance prediction & Learned noise scale enabled (\texttt{learn\_sigma}) \\
\midrule
\multicolumn{2}{@{}l}{\textit{Diffusion process}}\\
Timesteps & 1000 \\
Noise schedule & Linear \\
\midrule
\multicolumn{2}{@{}l}{\textit{Optimization and training}}\\
Optimizer & AdamW \\
Learning rate & $10^{-4}$, linearly annealed to one third of its initial value \\
EMA decay & 0.9999 \\
Training length & 200{,}000 iterations \\
Batch size & 16 per GPU; 4 GPUs (data parallel); effective global batch size 64 \\
Training wall time & Approximately 2 days per prior on 4 NVIDIA RTX A6000 GPUs \\
\midrule
\bottomrule
\end{tabularx}
\end{table*}

\subsection{Reconstruction procedure and numerical settings}\label{app:reconstruction_algorithm}
Table~\ref{tab:reconstruction_algorithm} gives the pseudocode for the two-stage DAPS--PnP-DM sampling procedure described in Section~\ref{sec:guided_inference}. The source prior acts on $S$, while the coupled prior acts jointly on $(\kappa,L)$. The likelihood updates use all three fields.

\begin{table*}[t]
\centering
\small
\renewcommand{\arraystretch}{1.08}
\setlength{\tabcolsep}{4pt}
\caption{\textbf{Two-stage hybrid sampler (DAPS--PnP-DM) for source, convergence and lens light.}
Pseudocode for the \ourmodel\ scheme used to reconstruct source surface brightness $S$, convergence $\kappa$, and lens light $L$ from an observed lensed image $\boldsymbol y$ using the forward operator $\mathcal A(\cdot)$ and pixelwise noise uncertainties $\{\sigma_i\}$. Stage~I (DAPS) alternates prior denoising and likelihood updates across the noise schedule $\{\sigma_t\}$ to produce an initial joint reconstruction. Stage~II (PnP-DM) refines this result through alternating likelihood and prior updates with coupling schedule $\{\rho_k\}$. Further details of the sampling procedure are given in the accompanying text, with the principal numerical settings listed in Table~\ref{tab:inference_settings}.}
\label{tab:reconstruction_algorithm}
\begin{tabular}{@{}r p{0.78\textwidth} r@{}}
\toprule
\multicolumn{3}{@{}l}{\textbf{Algorithm:} Hybrid DAPS and PnP-DM scheme}\\
\midrule
\multicolumn{3}{@{}l}{\parbox[t]{0.96\textwidth}{%
\textbf{DAPS input:} $\boldsymbol y$, $\mathcal A(\cdot)$, $\{\sigma_i\}$; source and coupled mass--light priors
$s_{\boldsymbol w_S}(\cdot;\sigma)$ and $s_{\boldsymbol w_{\kappa,L}}(\cdot;\sigma)$; schedule $\{\sigma_t\}_{t=T}^{0}$; hyperparameters $(N_{\rm pf},J_{\rm D},\gamma_{\rm D},\tau_{\rm D})$; initial state $x_T\sim\mathcal N(0,I)$ for $x=(S,\kappa,L)$.}}\\
\multicolumn{3}{@{}l}{\parbox[t]{0.96\textwidth}{%
\textbf{PnP-DM input:} $\boldsymbol y$, $\mathcal A(\cdot)$, $\{\sigma_i\}$; the same priors; schedule $\{\rho_k\}_{k=0}^{K-1}$; hyperparameters $(K,J_{\rm P},\gamma_{\rm P},\tau_{\rm P})$; initialization $x^{(0)}$ set to the DAPS output.}}\\
\multicolumn{3}{@{}l}{\parbox[t]{0.96\textwidth}{%
\textbf{Output:} refined reconstruction $\hat x=(\hat S,\hat\kappa,\hat L)$ with fitted brightness amplitudes.}}\\
\midrule
1: & \textbf{Stage I (DAPS):} sample $x_T\sim\mathcal N(0,I)$. & $\triangleright$ Sec.~\ref{sec:guided_inference}\\
2: & \textbf{for} $t=T,T-1,\ldots,1$ \textbf{do} & \\
3: & \quad $\hat x_0\leftarrow\mathrm{PriorStep}(x_t,\sigma_t;\,s_{\boldsymbol w_S},s_{\boldsymbol w_{\kappa,L}},N_{\rm pf})$ & \\
4: & \quad $x_{0|y}\leftarrow\mathrm{LikelihoodStep}(\hat x_0,\boldsymbol y,\mathcal A;\,\{\sigma_i\},\sigma_t,\tau_{\rm D},\gamma_{\rm D},J_{\rm D})$ & \\
5: & \quad sample $\xi\sim\mathcal N(0,I)$ and set $x_{t-1}\leftarrow x_{0|y}+\sigma_{t-1}\xi$ & \\
6: & \textbf{end for} & \\
7: & \textbf{Initialize PnP-DM:} $x^{(0)}\leftarrow x_{0|y}$\quad\textit{(DAPS output)} & \\[0.25em]
8: & \textbf{Stage II (PnP-DM):} set $z^{(0)}\leftarrow x^{(0)}$. & $\triangleright$ Sec.~\ref{sec:guided_inference}\\
9: & \textbf{for} $k=0,1,\ldots,K-1$ \textbf{do} & \\
10: & \quad $z^{(k)}\leftarrow\mathrm{LikelihoodStep}(z^{(k)},x^{(k)},\boldsymbol y,\mathcal A;\,\{\sigma_i\},\rho_k,\tau_{\rm P},\gamma_{\rm P},J_{\rm P})$ & \\
11: & \quad $x^{(k+1)}\leftarrow\mathrm{PriorStep}(z^{(k)};\,\rho_k,s_{\boldsymbol w_S},s_{\boldsymbol w_{\kappa,L}})$ & \\
12: & \textbf{end for} & \\
13: & \textbf{return} $x^{(K)}$ & \\
\bottomrule
\end{tabular}
\end{table*}

Table~\ref{tab:inference_settings} summarizes the principal numerical settings of the reported two-stage inference.
\begin{table*}
\centering
\small
\caption{Principal inference settings for the reported DAPS--PnP-DM reconstruction. The step sizes refer to the likelihood-driven Langevin updates.}\label{tab:inference_settings}
\begin{tabularx}{\textwidth}{@{}lXX@{}}
\toprule
Quantity & DAPS & PnP-DM\\
\midrule
Outer steps & 250 & 100\\
Inner Langevin steps per outer step & 400 & 400\\
Initial Langevin step & $10^{-5}$ & $10^{-6}$\\
Prior steps & 8 (plus 2-step light polish) & Up to 40\\
Annealing/coupling scale & $\sigma:10\rightarrow0.015$ & $\rho:0.3\rightarrow0.015$\\
Amplitude step-size scaling & Source and lens light & Source and lens light\\
Source amplitude & Fit in second half & Fit\\
Lens-light amplitude & Fixed & Fixed\\
Lens-light morphology & Updated & Centre only\\
\bottomrule
\end{tabularx}
\end{table*}
DAPS uses 250 outer iterations with an EDM annealing schedule from $\sigma_{\max}=10$ to $\sigma_{\min}=0.015$, following a polynomial schedule with exponent 7. At each iteration, we add Gaussian noise to the current state and denoise it in eight prior steps, followed by 400 likelihood-driven Langevin steps initialized from the prior estimate. Since the standard prior denoising terminates at a small but non-zero noise level, we apply an additional two-step PF-ODE denoising pass to the source and lens-light estimates before the likelihood-driven Langevin updates. This refinement starts at a noise scale of $0.03$ and aims to reduce residual noise in the reconstructed brightness distributions. The refined estimates replace the original prior estimates, while the convergence estimate is left unchanged.

PnP-DM uses 100 outer iterations, with a coupling scale $\rho$ that starts at $0.3$ and decreases exponentially by a factor of $0.9$ towards $\rho_{\min}=0.015$. At each iteration, we denoise the state obtained from the likelihood update using an EDM schedule with up to 40 steps, starting at the noise level set by the current coupling scale $\rho$. As $\rho$ decreases, the number of denoising steps also decreases. The denoised estimate then initializes the next likelihood update, which uses 400 Langevin steps.

For both mock and SLACS reconstructions, the likelihood-driven Langevin updates use amplitude-dependent step sizes for the source and lens light, as described in Section~\ref{sec:guided_inference}. The likelihood gradients with respect to the normalized brightness maps depend on their amplitudes, so we modify the scheduled Langevin step size for each brightness field as
\begin{equation}\label{eq:amplitude_langevin_step}
\eta_v^{\rm eff}=\eta_v^{\rm sched}\,\operatorname{clip}_{[10^{-4},1]}\!\left(\frac{a_{\rm ref}}{|a_v|}\right),
\qquad v\in\{S,L\},\quad a_{\rm ref}=1,
\end{equation}
where $a_v$ is the corresponding fitted or fixed brightness amplitude. This scaling limits the step size for large brightness amplitudes and applies to both the deterministic and stochastic parts of the Langevin update. The convergence step size is independent of the brightness amplitudes. The likelihood and regularization terms remain unchanged.

As per Section~\ref{sec:guided_inference}, the source amplitude is initialized at its minimum allowed value and held fixed during the first half of DAPS. It is subsequently fitted in the lensed-arc region. For the mock experiments, the allowed source-amplitude interval is $[0.2,4.0]$, wider than the generating range $[0.3,2.0]$. For the SLACS observations, the bounds are selected individually through preliminary reconstructions, to encompass stable fitted amplitudes.

For a unit-amplitude PSF-convolved source template $S_i^{\rm PSF}$ and the PSF-convolved lens-light prediction $L_i^{\rm PSF}$, the source-amplitude update is the bounded, noise-weighted least-squares estimate
\begin{equation}\label{eq:source_amp_fit}
\hat a_S=\Pi_{[a_{S,\min},a_{S,\max}]}
\frac{\sum_{i\in M_{\rm arc}}w_iS_i^{\rm PSF}(y_i-L_i^{\rm PSF})}
{\sum_{i\in M_{\rm arc}}w_i(S_i^{\rm PSF})^2+\lambda},
\end{equation}
where $w_i=\sigma_i^{-2}$, $\lambda=10^{-6}$ is a small ridge term, and $\Pi$ denotes projection onto the amplitude bounds. We fit the source amplitude during the second half of DAPS and throughout PnP-DM.

In contrast, the lens-light amplitude is estimated before inference and held fixed throughout both sampling stages. Details of the auxiliary MGE fits used for amplitude estimation and lens-light regularization are given in Appendix~\ref{app:mge}. Table~\ref{tab:runtime_breakdown} reports the MGE preparation and SLACS inference times.

\begin{table}
\centering
\small
\caption{Mean computational cost of lens-light preparation and guided-diffusion inference for SLACS systems. CPU timings are per completed MGE fit. GPU timings are averaged over 37 recorded batches of 100 reconstructions per system on one NVIDIA RTX 4090. Total inference time is the measured wall time of the inference command, including execution overhead and excluding the separate CPU MGE fits.}
\label{tab:runtime_breakdown}
\begin{tabular}{@{}ll@{}}
\toprule
Stage & Mean wall time \\
\midrule
Full-image MGE reference (per fit) & $404\,\mathrm{s}$ \\
Amplitude-initialization MGE (per fit) & $66.8\,\mathrm{s}$ \\
DAPS (100 reconstructions) & $1.96\,\mathrm{h}$ \\
PnP-DM (100 reconstructions) & $0.46\,\mathrm{h}$ \\
Total inference (100 reconstructions) & $2.49\,\mathrm{h}$ \\
\bottomrule
\end{tabular}
\end{table}

\subsection{Auxiliary MGE estimates}\label{app:mge}
As per Section~\ref{sec:guided_inference}, we estimate the lens-light amplitude from an eight-Gaussian Multi-Gaussian Expansion (MGE) fitted within an initial circular aperture of radius four image pixels around the initial centre of the lens light. We exclude pixels within the identified source-arc regions from the fit. The eight major-axis dispersions are logarithmically spaced between one pixel and the aperture radius, and the centre can vary by up to half a pixel along each coordinate. For the mock data, where irregular lens-light morphologies can make compact MGE fitting difficult, we check the consistency of the intrinsic peak brightness and the ratio of the intrinsic to PSF-convolved peaks across optimization restarts. If the relative tolerance of $10^{-3}$ cannot be satisfied, we repeat the fit with a larger aperture of radius 12 pixels. In the mock experiments, the compact MGE fit tends to underestimate the peak lens-light brightness. We therefore adjust the intrinsic MGE peak using the ratio of the measured peak brightness to the peak of the PSF-convolved MGE prediction, with the upward correction capped at a factor of 1.5. We use the corrected peak to set the lens-light amplitude.

As discussed in Section~\ref{sec:foreground_regularization}, for lens-light regularization, we fit a separate MGE consisting of two families of 15 Gaussians within a circular aperture on the uncropped observed image, excluding identified lensed-source arcs. The arc regions are manually defined for SLACS and derived from the simulated lensed-source emission for the mock data. The two families share a common centre that is optimized during fitting and have independent axis ratios and position angles. The major-axis dispersions in each family are logarithmically spaced from one image pixel to the distance from the initial lens centre to the nearest image boundary minus two pixels. For this MGE fit, the centre can vary by up to $0.1$ arcsec along each coordinate, and the axis ratios are bounded between 0.2 and 1. The geometric parameters are optimized using \texttt{SciPy} differential evolution \citep{Virtanen2020SciPy} with a maximum of 35 iterations and a convergence tolerance of $10^{-5}$. The individual Gaussian amplitudes are determined by non-negative, noise-weighted least squares using the PSF-convolved model. We sample the intrinsic MGE profile on the cropped reconstruction grid and use this map as the fixed reference for lens-light regularization. This reference is fitted once per system and reused for all independent reconstructions.

MGE fitting was performed on an AMD Ryzen Threadripper PRO 5975WX CPU, with eight parallel single-threaded workers for SLACS and 16 for the mock sample. The fitting times are reported in Table~\ref{tab:runtime_breakdown}.

\subsection{Regularization settings and gradient masks}\label{app:reg_settings}
The clump and hole penalties defined in Equations~(\ref{eq:foreground_residuals}) and~(\ref{eq:foreground_losses}) use a fractional tolerance of $0.05B_i$ without an additive floor. As described in Section~\ref{sec:mock_data}, the mock source-arc masks are derived from the simulated lensed-source images by selecting pixels above 3 per cent of the noiseless peak brightness and dilating the mask by one pixel. For SLACS, the outer radius of the hole-penalty annulus is selected individually for each system and recorded in the analysis configuration. Since the MGE fit often leaves larger residuals near the bright lens core, both penalty masks exclude a central region of radius eight image pixels for the mocks and $0.4$ arcsec for SLACS to avoid penalizing corrections to the central lens-light profile.

For SLACS, the likelihood gradients with respect to $S$ and $\kappa$ are masked within $0.2$ arcsec of the observed lens centre, as described in Section~\ref{sec:source_mass_regularization}, while retaining the pixels identified as arcs by the arc mask. For the mocks, central likelihood-gradient masking applies to the source but not to the convergence. The $0.2$-arcsec aperture is also used for the central-image penalty in SLACS. For the lens light, the arc-region likelihood-gradient weight $w_L$ is held at $0.005$ during the first 30 per cent of DAPS and then increases to unity following a cosine schedule over the remaining steps. Outside the arc mask, the weight is unity.

Table~\ref{tab:regularizer_settings} gives the coefficients and schedules of the penalties described in Section~\ref{sec:regularization} for the mock and SLACS runs. Here $f\in[0,1]$ denotes the fraction of completed DAPS outer steps. The relative contributions of the penalties depend on their numerical coefficients and on how the individual penalty terms are summed or averaged.

\begin{table}
\centering
\caption{Regularizer coefficients and activation in the reported runs. Rows labelled SLACS apply only to the observed systems. The final 10\% cosine taper decreases the lens-light clump/hole coefficients to zero.}\label{tab:regularizer_settings}
\setlength{\tabcolsep}{2pt}
\renewcommand{\arraystretch}{1.3}
\small
\begin{tabular}{@{}p{0.28\columnwidth}p{0.12\columnwidth}p{0.30\columnwidth}p{0.14\columnwidth}@{}}
\toprule
Penalty & Weight & DAPS schedule & PnP-DM\\
\midrule
Lens-light clump & $10^4$ & Full to $f=0.9$; \newline cosine taper & Off\\
Lens-light hole & $10^4$ & Full to $f=0.9$; \newline cosine taper & Off\\
Source support & $10$ & Off to $f=0.5$; \newline then full & Full\\
Arc-position\newline compactness & $100$ & Full to $f=0.5$; \newline then off & Off\\
Source flux in\newline masked regions (SLACS) & $10$ & Full throughout & Full\\
Central image \newline (SLACS) & $1000$ & Full throughout & Off\\
\bottomrule
\end{tabular}
\end{table}

The source-support mask is dilated by three source-plane pixels and held fixed when differentiating the source-support penalty. The arc-position constraint weights pixels using the arc mask rather than the source flux and acts only on $\kappa$. 

\subsection{SLACS reconstruction configurations}\label{app:slacs_configuration}
Table~\ref{tab:slacs_source_configuration} lists the image-plane and lens-plane fields of view, source-plane fields of view, source-grid centres and source-amplitude bounds for the 36 reported SLACS systems.

\begin{table*}
\centering
\small
\caption{System-specific configurations for the 36 reported SLACS systems. The convergence grid spans the same field of view as the cropped observation. The source-plane field of view is set separately. Fields of view and source-grid centre coordinates are given in arcseconds. The source-amplitude initialization $a_{S,0}$ equals its lower bound $a_{S,\min}$. A dash indicates an unspecified centre coordinate, distinct from an explicit zero.}
\label{tab:slacs_source_configuration}
\begin{tabular}{lrrrrrr}
\toprule
System & Image/lens FOV & Source FOV & Centre $x$ & Centre $y$ & $a_{S,0}=a_{S,\min}$ & $a_{S,\max}$ \\
 & $[\mathrm{arcsec}]$ & $[\mathrm{arcsec}]$ & $[\mathrm{arcsec}]$ & $[\mathrm{arcsec}]$ & & \\
\midrule
J0008-0004 & 8.1 & 3.0 & \textemdash & \textemdash & 0.08 & 0.48 \\
J0029-0055 & 4.8 & 3.0 & \textemdash & \textemdash & 0.6 & 1.2 \\
J0157-0056 & 8.4 & 3.5 & -0.4 & -0.2 & 0.05 & 0.50 \\
J0216-0813 & 7.0 & 2.5 & 0.33 & -0.25 & 0.35 & 0.7 \\
J0252+0039 & 4.8 & 1.0 & \textemdash & \textemdash & 0.3 & 1.5 \\
J0330-0020 & 5.3 & 3.0 & -0.10 & 0.35 & 1.5 & 4 \\
J0728+3835 & 5.3 & 3.0 & \textemdash & \textemdash & 0.25 & 0.6 \\
J0737+3216 & 4.8 & 1.5 & \textemdash & \textemdash & 0.8 & 1.5 \\
J0822+2652 & 5.2 & 2.0 & \textemdash & \textemdash & 0.2 & 0.5 \\
J0903+4116 & 5.7 & 2.0 & -0.25 & 0.05 & 0.25 & 0.5 \\
J0912+0029 & 11.9 & 5.0 & \textemdash & \textemdash & 0.1 & 0.5 \\
J0936+0913 & 4.8 & 3.0 & \textemdash & \textemdash & 0.1 & 0.25 \\
J0946+1006 & 4.8 & 1.5 & \textemdash & \textemdash & 0.9 & 1.5 \\
J0956+5100 & 8.4 & 4.5 & -0.35 & -0.10 & 0.5 & 2.0 \\
J0959+0410 & 6.3 & 3.5 & \textemdash & \textemdash & 3.5 & 7.0 \\
J1020+1122 & 6.0 & 3.0 & 0.20 & 0.40 & 0.2 & 0.6 \\
J1023+4230 & 6.6 & 2.0 & \textemdash & \textemdash & 0.2 & 0.8 \\
J1029+0420 & 6.0 & 4.0 & 0 & 0 & 0.4 & 1.0 \\
J1032+5322 & 7.8 & 4.0 & 0.40 & -0.45 & 1.3 & 2.6 \\
J1142+1001 & 5.0 & 3.0 & -0.30 & -0.55 & 0.5 & 1.5 \\
J1143-0144 & 9.5 & 4.0 & -0.40 & -0.50 & 1.5 & 4.5 \\
J1205+4910 & 4.8 & 1.5 & \textemdash & \textemdash & 0.8 & 2.4 \\
J1213+6708 & 5.7 & 2.0 & -0.35 & 0.25 & 0.3 & 1 \\
J1218+0830 & 5.5 & 3.5 & -0.40 & -0.50 & 0.4 & 0.8 \\
J1250+0523 & 6.3 & 3.0 & 0.20 & -0.20 & 0.2 & 1.0 \\
J1402+6321 & 5.2 & 3.0 & \textemdash & \textemdash & 0.05 & 0.4 \\
J1420+6019 & 4.8 & 2.0 & \textemdash & \textemdash & 2 & 5 \\
J1430+4105 & 7.4 & 2.5 & \textemdash & \textemdash & 0.8 & 2.4 \\
J1451-0239 & 5.3 & 1.5 & 0.1 & -0.1 & 1.5 & 3.0 \\
J1525+3327 & 6.2 & 3.0 & \textemdash & \textemdash & 0.2 & 0.5 \\
J1627-0053 & 5.1 & 2.0 & \textemdash & \textemdash & 0.3 & 0.6 \\
J1630+4520 & 7.0 & 3.0 & \textemdash & \textemdash & 0.2 & 1.0 \\
J2238-0754 & 4.8 & 2.0 & \textemdash & \textemdash & 0.9 & 1.5 \\
J2300+0022 & 4.8 & 3.0 & \textemdash & \textemdash & 0.07 & 0.3 \\
J2303+1422 & 6.2 & 2.0 & -0.35 & -0.30 & 0.4 & 1 \\
J2341+0000 & 5.7 & 2.0 & \textemdash & \textemdash & 0.5 & 1.1 \\
\bottomrule
\hfill
\end{tabular}
\end{table*}

\subsection{Finite-grid central-emission test}\label{app:central_discretization}
As discussed in Section~\ref{sec:discussion_priors} and illustrated in Appendix~\ref{app:slacs_central}, central lensed-source emission remains visible in some SLACS reconstructions. To examine whether finite-grid discretization can contribute to this emission, we compare lensed images calculated using analytical EPL deflections from \texttt{lenstronomy} \citep{lenstronomy} and deflections calculated from a pixelated EPL convergence map. We fix the EPL slope to $\gamma'=2$, axis ratio to $q=0.75$, position angle to $30^\circ$ in image coordinates, and normalization scale to $1.2''$. The analytical profile is singular at the lens centre. For the pixelated calculation, we average the convergence within each cell and use the same deflection solver as in inference. Both calculations use the same bilinear interpolation of the source at identical image-pixel centres. We hold the lens and source parameters fixed between the two calculations and perform both without PSF convolution, lens light or noise.

The source and image grids have $128\times128$ pixels, with spans between the outermost pixel centres of $2.5''$ and $7.68''$, respectively. The lens centre lies between four cells of the $128\times128$ convergence grid. We pair this fixed lens and source-plane placement with all 5000 processed COSMOS test sources, clipping negative source pixels and normalizing each source by its positive peak. Within a circular aperture of radius four native image pixels, $r_{\rm cen}=4(7.68''/127)\simeq0.242''$, we measure
\begin{equation}\label{eq:discretization_central_excess}
 \epsilon_{\rm cen}=\frac{F_{\rm pix,cen}-F_{\rm ana,cen}}{F_{\rm ana,tot}}.
\end{equation}
Fluxes are approximated by surface-brightness sums times image-pixel area. Here $F_{\rm pix,cen}$ and $F_{\rm ana,cen}$ are the central aperture fluxes from the pixelated and analytical calculations, respectively, and $F_{\rm ana,tot}$ is the total analytical lensed flux within the image-plane field of view.

\begin{figure*}
\centering
\includegraphics[width=\textwidth]{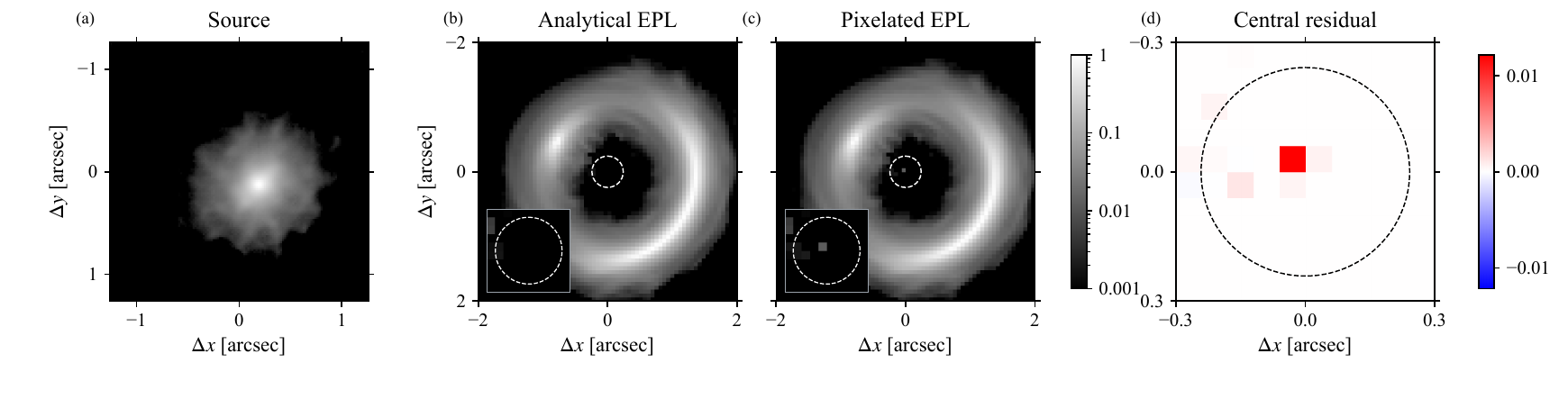}
\caption{Analytical and pixelated EPL lensing for an example COSMOS source. Panels show the source, analytical lensed image, image calculated from the $128\times128$ convergence map and their central surface-brightness difference (pixelated minus analytical). The first three panels share a logarithmic brightness scale normalized to the source peak; the difference uses a symmetric linear scale. Insets and the residual panel show the central $\pm0.3''$ region, with dashed circles marking the central aperture of radius four image pixels. Images are shown before PSF convolution, without lens light or added noise.}\label{fig:central_discretization}
\end{figure*}

Across the 5000 sources, the median $\epsilon_{\rm cen}$ is approximately $1.7\times10^{-4}$, with 16th--84th percentiles of $1.2\times10^{-5}$--$4.8\times10^{-4}$. Figure~\ref{fig:central_discretization} illustrates the comparison for an example COSMOS source. The pixelated lensing calculation can therefore introduce additional central emission even for a singular underlying mass profile, although the excess is small relative to the total lensed-source flux for the tested lens configuration. The measured excess includes the numerical effects of discretization, deflection calculation and interpolation.

\clearpage
\section{Definition of Lens-mass summaries and radial structure}\label{app:mass_measurements}

\subsection{Determination of Einstein radii and effective EPL parameters}\label{app:mass_scalars}
We measure the circular Einstein radius about the convergence peak, identified as the pixel with the highest convergence within ten pixels of the grid centre along each axis. Following the definition in Section~\ref{sec:derived_quantities}, we set negative convergence values to zero and group pixels at equal radii before interpolating the first downward crossing of the enclosed mean convergence through unity. We restrict the calculation to circular apertures that lie entirely within the convergence map, excluding radii for which the aperture extends beyond any map boundary. The LensFusion results repository also reports the area-equivalent radius of the tangential critical curve where available, excluding curves that extend beyond the convergence map.

For the effective EPL fit, we fix the centre to the lens-light centre used to generate the mock for ground-truth maps and to the centre of the MGE fit to the lens light for reconstructed mocks and SLACS systems. We jointly fit the `scalar quantities' $\kappa_0$, $q$, $\phi$ and $t$ from Equation~\ref{eq:effective_epl_summary} over a circular annulus $0.5\theta_{\rm E}\leq R\leq1.5\theta_{\rm E}$, using the Einstein radius measured from each map. We reduce the outer radius where necessary (at large Einstein radii) so that the entire fitting annulus lies within the lens-plane field of view. We use robust least squares in logarithmic convergence using pixels with positive, finite convergence values. For the radial measurements, we determine the mass centre from a separate EPL fit in which the centre can vary within prescribed bounds.

We retain effective mass parameters from converged fits. Since position angles become poorly defined for nearly circular mass distributions, the mock position-angle comparison requires $q<0.85$ in both the ground-truth and reconstructed fits. For SLACS, we retain position angles from converged fits without an additional axis-ratio cut, in order to compare with the literature which still quotes these values. We measure the scalar quantities separately for each reconstruction before taking the median and 16th--84th percentiles within the primary reconstruction group selected as described in Section~\ref{sec:evaluation}. Before calculating the position-angle statistics, we place the angles on a continuous branch modulo $180^\circ$ due to rotational symmetry of an ellipse.

\subsection{Determination of radial mass structure}\label{app:radial_mass_structure}
We characterize radial variations in mass shape and orientation by fitting ellipses to closed isodensity contours enclosing the fitted mass centre. For each contour, we allow the ellipse centre to vary while fixing its area to the enclosed area $A$. For each successful fit, we assign the fitted axis ratio $q(R)$ and position angle $\phi(R)$ to the area-equivalent radius $R=\sqrt{A/\pi}=\sqrt{ab}$, where $a$ and $b$ are the semi-major and semi-minor axes of the fitted ellipse, respectively. We retain nested contours enclosing progressively larger areas at lower convergence levels, excluding contours with area-equivalent radii below three convergence pixels. We construct radial profiles by interpolation between consecutive valid contour measurements, without extrapolation.

For the mock orientation profiles, similarly to the fitted EPL profile, both the ground-truth and reconstructed contour fits must also have $q<0.85$ at each radius included in the comparison. Again, for SLACS, we use position angles from successful contour fits without an additional axis-ratio cut. For maps with a valid reference orientation at $\theta_{\rm E}$, we measure the radial twist relative to that orientation,
\begin{equation}
\Delta{\phi}(R)=\operatorname{wrap}_{[-90^\circ,90^\circ)}
\left[{\phi}(R)-{\phi}(\theta_{\rm E})\right].
\end{equation}

We measure the local density slope from the mean convergence in circular annuli centred on the fitted mass centre. At each radius $R$, we fit the profile within a window of width $0.4\theta_{\rm E}$ centred on $R$,
\begin{equation}
\ln\kappa_{\rm circ}(R')=a-t_{\rm loc}\ln(R'/\theta_{\rm E}),
\qquad \gamma'_{\rm loc}(R)=1+t_{\rm loc},
\end{equation}
using robust least squares, retaining the local slopes from converged fits. As for the effective EPL slope, we express the local slope as $1+t_{\rm loc}$, where $t_{\rm loc}$ is the negative logarithmic slope of the projected convergence. Shape profiles use the area-equivalent contour radius, while the slope profile uses a circular radius.

For each SLACS system, we first calculate the median of valid measurements within the retained primary group at each radius. The population profiles are then summarized by the median and 16th--84th percentiles across these system medians, assigning equal weight to each contributing system. In the mock comparison, the ground-truth and reconstructed profiles are summarized using the same jointly recovered systems with successful fits for both maps at each radius. The percentile intervals describe the empirical spread of the contributing measurements.

\clearpage
\section{Mock recovery diagnostics}\label{app:mock_diagnostics}

\subsection{Recovery categories and repeated runs}\label{app:mock_repeatability}
\begin{figure*}
\centering
\includegraphics[width=0.94\textwidth]{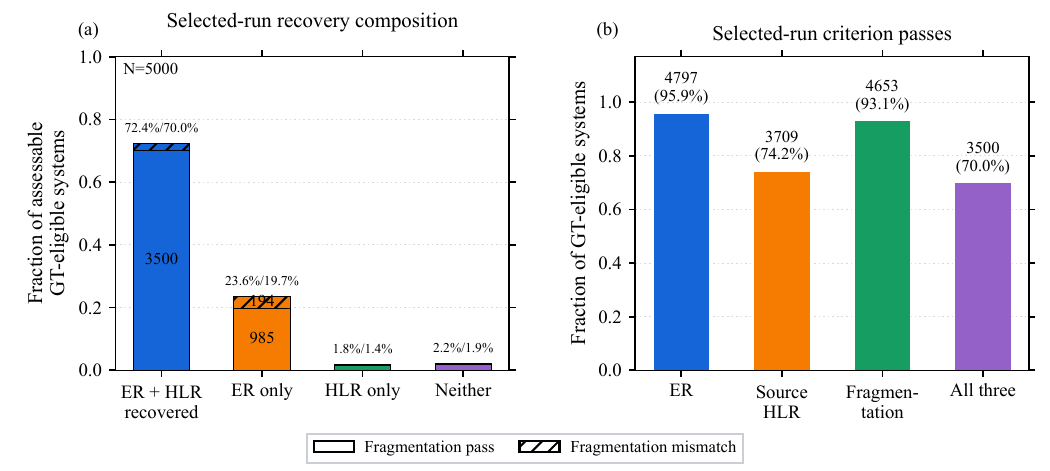}
\caption{Recovery categories of the selected mock reconstructions. In panel (a), the total height of each bar gives the fraction passing the indicated Einstein-radius and source-size combination. Solid and hatched regions separate reconstructions passing and failing the excess-fragmentation condition. Paired percentages above the bars give the total and fragmentation-passing fractions, respectively. Counts inside the solid regions give the number passing the fragmentation condition. Panel (b) shows the counts and fractions passing each individual criterion and all three together. All fractions are calculated over the 5000 mock systems, using the selection in Section~\ref{sec:evaluation}.}\label{fig:mock_recovery_state}
\end{figure*}

Figure~\ref{fig:mock_recovery_state} shows the breakdown of the mock recovery results presented in Section~\ref{sec:mock_results}. The largest group of systems failing joint recovery consists of 1179 systems with a recovered Einstein radius but a source-size mismatch. Conversely, 91 systems recover the source size but not the Einstein radius, and 112 recover neither scalar quantity. Both scalar criteria are satisfied by 3618 systems ($72.4\%$), of which 118 fail the excess-fragmentation condition.

For comparison, selecting the run with the smallest image-fit statistic $\chi^2/N_{\rm valid}$ for each system achieves joint recovery for 2000 systems ($40.0\%$), substantially fewer than the reconstructions selected using the physical recovery criteria. The median $\chi^2/N_{\rm valid}$ is $1.13$ for minimum-$\chi^2$ selection, compared with $1.14$ for the selected reconstructions. As discussed in Section~\ref{sec:discussion_residuals}, similar image-fit statistics can correspond to substantially different recovery of the underlying physical fields.

\begin{figure*}
\centering
\includegraphics[width=0.9\textwidth]{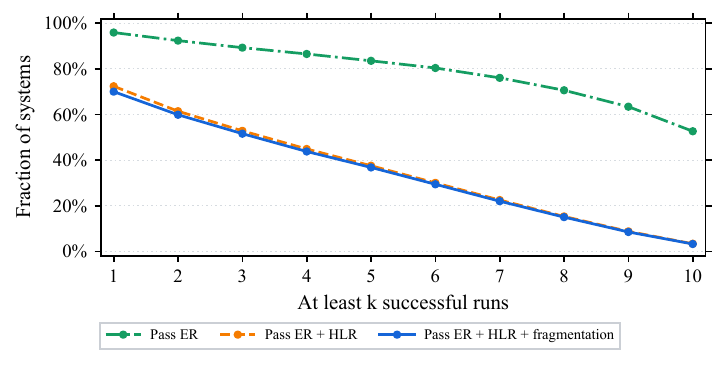}
\caption{Repeatability of mock recovery across ten independent runs for 5000 systems with ten reconstructions with measurements for all three recovery criteria. At each integer $k$, the curves show the fraction of these systems with at least $k$ runs satisfying the indicated recovery criteria.}\label{fig:mock_reliability}
\end{figure*}

Among the 5000 test systems with measurements for all three recovery criteria in all ten runs, 52.7\% recover the Einstein radius in all ten runs of that specific system, compared with 3.2\% satisfying all three recovery criteria in every run (Figure~\ref{fig:mock_reliability}). For 36.8\% of the test systems, at least 5 out of the 10 runs are successful in joint recovery. The Einstein radius is therefore recovered more consistently across independent runs than the combination of mass scale and source structure.

\subsection{Radial mass structure}\label{app:mock_radial}
\begin{figure*}
\centering
\includegraphics[width=\textwidth]{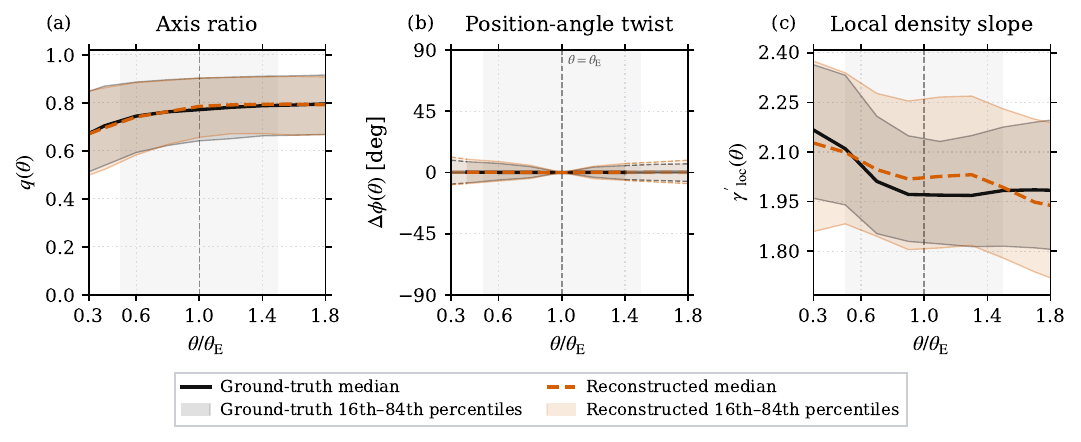}
\caption{
Radial mass structure of the ground-truth mock maps and the 3500 selected reconstructions satisfying all three joint recovery criteria. Curves and bands show population medians and 16th--84th percentiles of contour axis ratio, position-angle twist and local density slope from circularly averaged convergence. Axis ratios require successful contour fits for both the true and reconstructed maps, while position angles additionally require $q<0.85$ in both maps. Local density slopes require successful circular-profile fits in both maps. Radial distances for each map are normalized by its own circular Einstein radius. Position-angle twist is measured relative to each map's orientation at its Einstein radius. The grey region marks the $0.5$--$1.5\theta_{\rm E}$ interval used for the effective EPL fit, and the vertical dashed line marks $\theta_{\rm E}$.
}\label{fig:mock_radial_comparison}
\end{figure*}

For the 3500 test reconstructions satisfying all three joint recovery criteria, we measure their radial structure using the definitions in Appendix~\ref{app:radial_mass_structure}. The population median axis-ratio profiles of the ground-truth and reconstructed maps broadly agree, as shown in Figure~\ref{fig:mock_radial_comparison}, with little variation in position angle across radii (0 at $\theta_E$ by construction), and little variation in axis ratio beyond $\theta_E$, but slightly decreasing median axis ratio going from $\theta_E$ towards the centre, similar to Figure~\ref{fig:slacs_radial_population} for the SLACS results. The population median and ground truth median also exhibit similar radial variations in the local density slope, with steeper slopes towards the lens centre and less variation around the Einstein radius. The reconstructed population also broadly reproduces the spread of local density slopes across the measured radial range. At larger radii, the ground-truth median remains approximately constant, while the reconstructed median becomes slightly shallower. 

\subsection{Pixel-level reconstruction metrics}\label{app:mock_psnr}
The mock galleries include peak signal-to-noise ratio (PSNR) annotations for the source, convergence, lens light, predicted image and lensed-source emission. For a reference field $I_{\rm true}$ and reconstructed field $I_{\rm rec}$, we calculate
\begin{equation}
\mathrm{PSNR}=10\log_{10}\!\left(\frac{I_{\rm peak}^2}{\mathrm{MSE}}\right),\qquad
\mathrm{MSE}=\frac{1}{N}\sum_{i=1}^{N}(I_{{\rm rec},i}-I_{{\rm true},i})^2,
\end{equation}
where $I_{\rm peak}=\max_i I_{{\rm true},i}$ is the peak value of the corresponding ground-truth field. We calculate the PSNR from the maps in linear units without clipping reconstructed values to the reference range. Image-plane comparisons use the valid-pixel mask. Higher PSNR indicates lower pixelwise mean squared error relative to the ground-truth peak.

Table~\ref{tab:mock_psnr} reports absolute Einstein-radius and source-size errors alongside PSNR for the reconstructions selected for the physical-recovery analysis. The recovery categories follow the Einstein-radius, source-size and excess-fragmentation criteria in Section~\ref{sec:evaluation}. The categories satisfying only one or neither of the scalar recovery criteria include reconstructions that pass or fail the fragmentation criterion. Each field has its own ground-truth reference peak, so we compare PSNR between recovery categories for the same field. We report medians with the offsets to the 16th and 84th percentiles.

\begin{table*}
\centering
\caption{Scalar recovery errors and pixel-level PSNR for the mock reconstructions. Each system contributes one reconstruction selected from ten independent runs using the criteria in Section~\ref{sec:evaluation}. Entries are medians with lower and upper 16th--84th percentile offsets across systems, $x_{50\,-(x_{50}-x_{16})}^{\phantom{x_{50}}+(x_{84}-x_{50})}$, not uncertainties on the median. The two scalar columns give absolute fractional errors in percent. PSNR columns are in dB and compare the source, convergence, lens light and noiseless predicted images with the corresponding mock references. The ``not fully recovered'' row combines systems failing one or more physical criteria.}
\label{tab:mock_psnr}
\begingroup
\setlength{\tabcolsep}{3pt}
\renewcommand{\arraystretch}{1.55}
\scriptsize
\resizebox{\textwidth}{!}{%
\begin{tabular}{lrrrrrrr}
\hline
& & \multicolumn{2}{c}{Median absolute scalar errors (\%)} & \multicolumn{4}{c}{PSNR (dB)} \\
Recovery category & $N$ & $|\delta\theta_{\rm E}|$ & $|\delta r_{50}|$ & Source & Convergence & Lens light & Image \\
\hline
All selected & 5000 & $1.17_{-0.97}^{+4.31}$ & $6.82_{-4.65}^{+19.06}$ & $29.83_{-7.26}^{+6.18}$ & $39.49_{-7.46}^{+4.69}$ & $47.91_{-6.12}^{+5.41}$ & $56.16_{-6.99}^{+6.49}$ \\
Full recovery & 3500 & $0.83_{-0.67}^{+2.58}$ & $5.09_{-3.51}^{+3.28}$ & $31.29_{-4.95}^{+5.75}$ & $40.98_{-6.12}^{+3.91}$ & $48.35_{-5.01}^{+5.27}$ & $56.31_{-6.67}^{+6.45}$ \\
Not fully recovered & 1500 & $3.12_{-2.65}^{+6.36}$ & $27.87_{-16.37}^{+42.95}$ & $24.86_{-9.50}^{+6.94}$ & $34.71_{-5.46}^{+6.30}$ & $46.04_{-7.37}^{+6.42}$ & $55.67_{-7.86}^{+6.75}$ \\
Both scalars; fragmentation fails & 118 & $3.29_{-2.40}^{+3.64}$ & $6.15_{-3.68}^{+2.54}$ & $21.91_{-6.50}^{+5.78}$ & $33.13_{-5.99}^{+4.99}$ & $45.68_{-7.87}^{+5.61}$ & $56.86_{-7.72}^{+4.52}$ \\
Einstein radius only & 1179 & $2.22_{-1.88}^{+4.69}$ & $30.71_{-13.65}^{+43.33}$ & $26.04_{-8.78}^{+6.77}$ & $36.05_{-5.94}^{+5.56}$ & $46.79_{-7.60}^{+6.13}$ & $55.94_{-7.90}^{+6.68}$ \\
Source size only & 91 & $35.33_{-18.38}^{+42.56}$ & $5.06_{-2.82}^{+3.58}$ & $19.97_{-6.90}^{+6.59}$ & $31.66_{-4.39}^{+3.86}$ & $43.98_{-5.48}^{+5.65}$ & $54.85_{-8.84}^{+6.89}$ \\
Neither scalar & 112 & $38.64_{-19.49}^{+42.97}$ & $51.38_{-27.64}^{+87.32}$ & $15.70_{-6.31}^{+8.36}$ & $30.11_{-4.00}^{+3.64}$ & $42.45_{-6.97}^{+6.40}$ & $53.57_{-7.26}^{+6.52}$ \\
\hline
\end{tabular}%
}
\endgroup
\end{table*}

The fully recovered systems have median source and convergence PSNR values of $31.29$ and $40.98$ dB, compared with $24.86$ and $34.71$ dB for systems failing at least one physical criterion. The corresponding median predicted-image PSNR values are $56.31$ and $55.67$ dB, a difference of only $0.64$ dB. This population-level comparison shows that similar image-plane agreement can accompany substantial differences in the recovery of the underlying fields.

\subsection{Examples by recovery category}\label{app:mock_categories}
\begin{figure*}
\centering
\rotatebox{90}{%
\begin{minipage}{0.94\textheight}
\centering
\includegraphics[width=\linewidth]{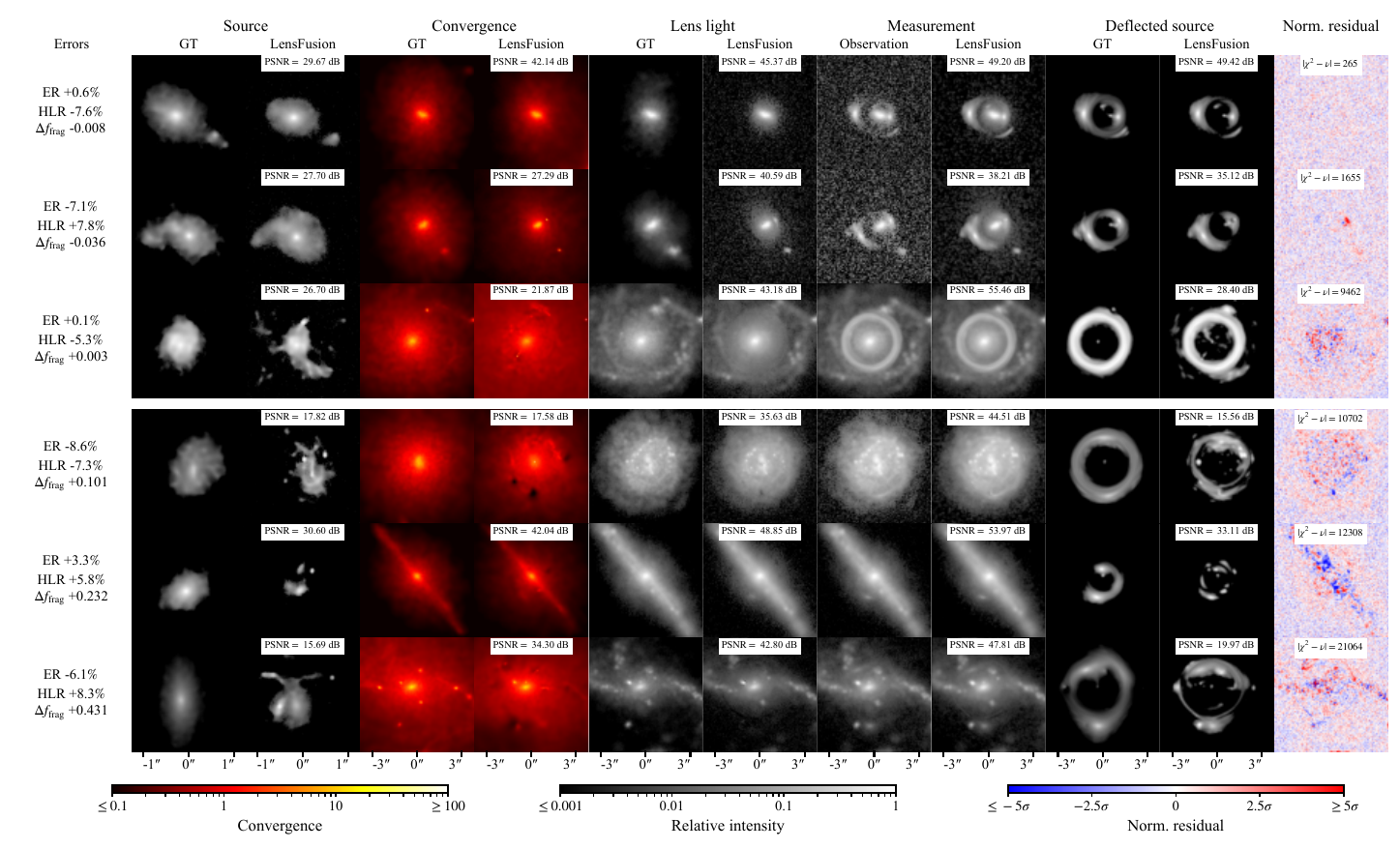}
\caption{Mock examples satisfying both the Einstein-radius and source-size recovery criteria. The upper three rows pass the excess-fragmentation condition, and the lower three fail it, with increasing $\Delta f_{\rm frag}$. These groups contain 3500 and 118 systems, respectively, in the full mock population. Row labels report signed fractional Einstein-radius and source-size errors (percent) and the fragmentation difference $\Delta f_{\rm frag}$. Columns and display conventions follow Figure~\ref{fig:mock_ranked_gallery}.}\label{fig:mock_qc_joint_scalars}
\end{minipage}%
}
\end{figure*}

\begin{figure*}
\centering
\rotatebox{90}{%
\begin{minipage}{0.94\textheight}
\centering
\includegraphics[width=\linewidth]{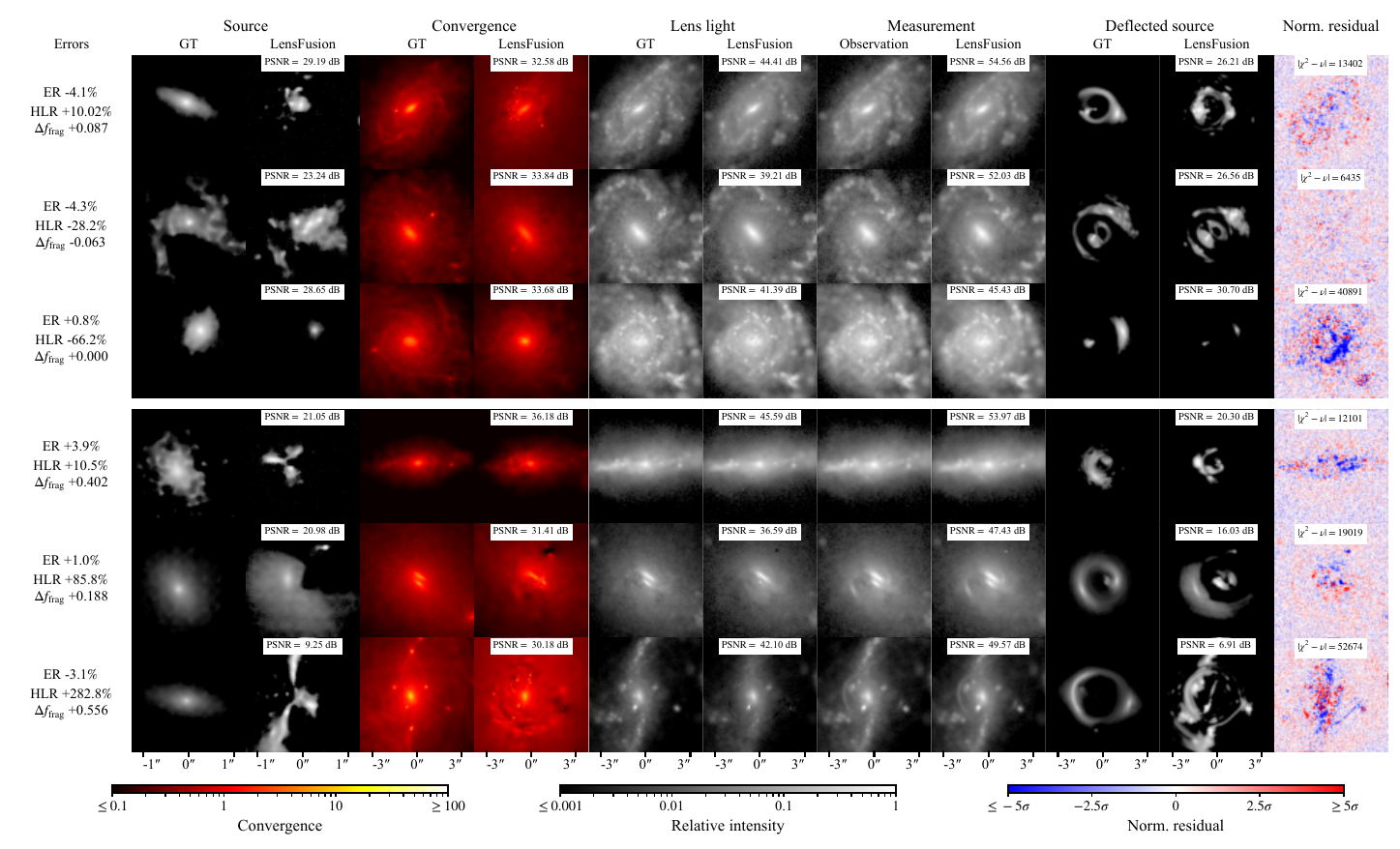}
\caption{Mock examples satisfying the Einstein-radius criterion but failing the source-size criterion. The upper three rows pass the excess-fragmentation condition, and the lower three fail it. These groups contain 985 and 194 systems, respectively. Within each group, examples are ordered by increasing absolute source-size error. Row labels and display conventions follow Figure~\ref{fig:mock_qc_joint_scalars}.}\label{fig:mock_qc_source_size}
\end{minipage}%
}
\end{figure*}

\begin{figure*}
\centering
\rotatebox{90}{%
\begin{minipage}{0.94\textheight}
\centering
\includegraphics[width=\linewidth]{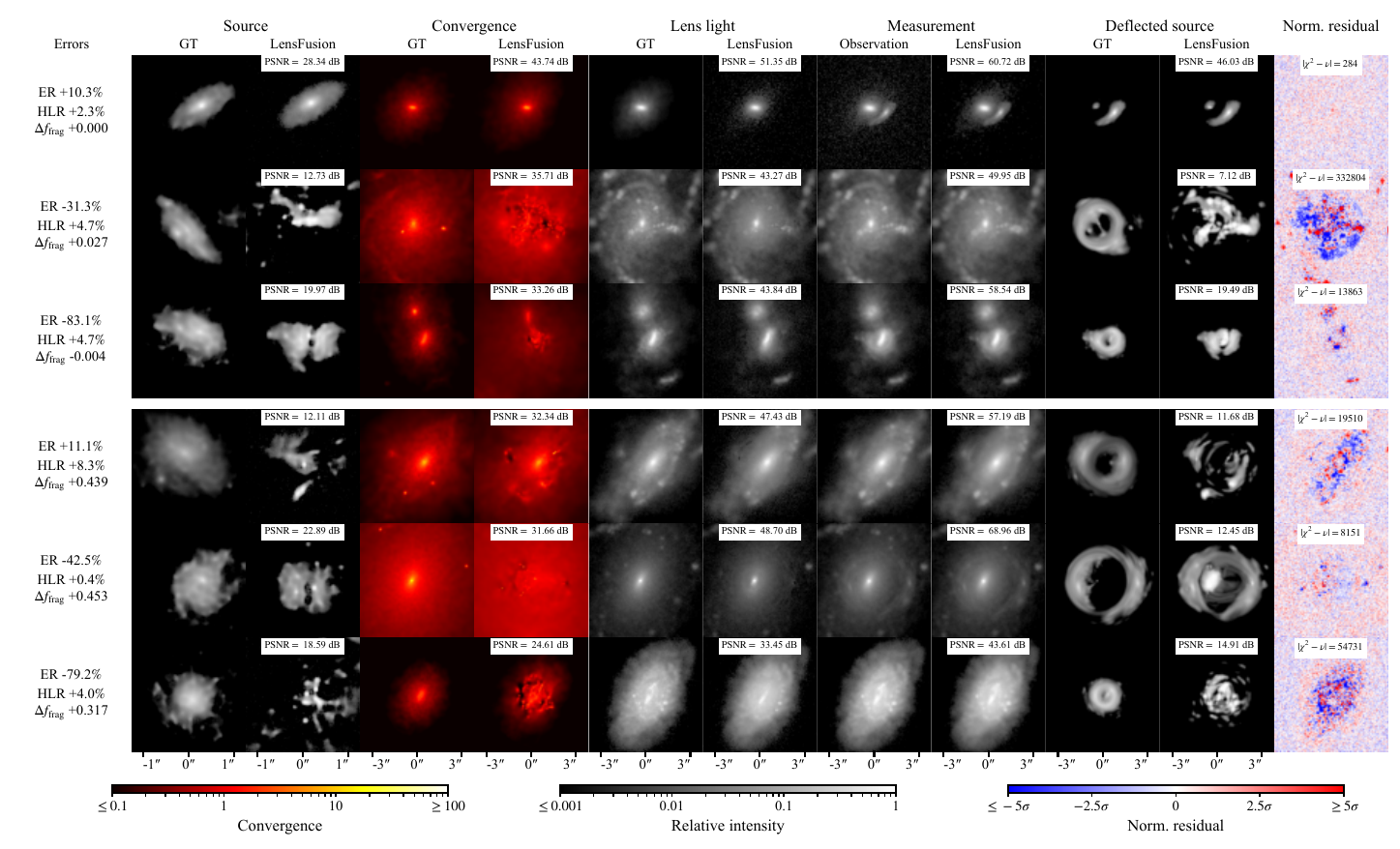}
\caption{Mock examples satisfying the source-size criterion but failing the Einstein-radius criterion. The upper three rows pass the excess-fragmentation condition, and the lower three fail it. These groups contain 71 and 20 systems, respectively. Within each group, examples are ordered by increasing absolute Einstein-radius error. Row labels and display conventions follow Figure~\ref{fig:mock_qc_joint_scalars}.}\label{fig:mock_qc_einstein_radius}
\end{minipage}%
}
\end{figure*}

\begin{figure*}
\centering
\rotatebox{90}{%
\begin{minipage}{0.94\textheight}
\centering
\includegraphics[width=\linewidth]{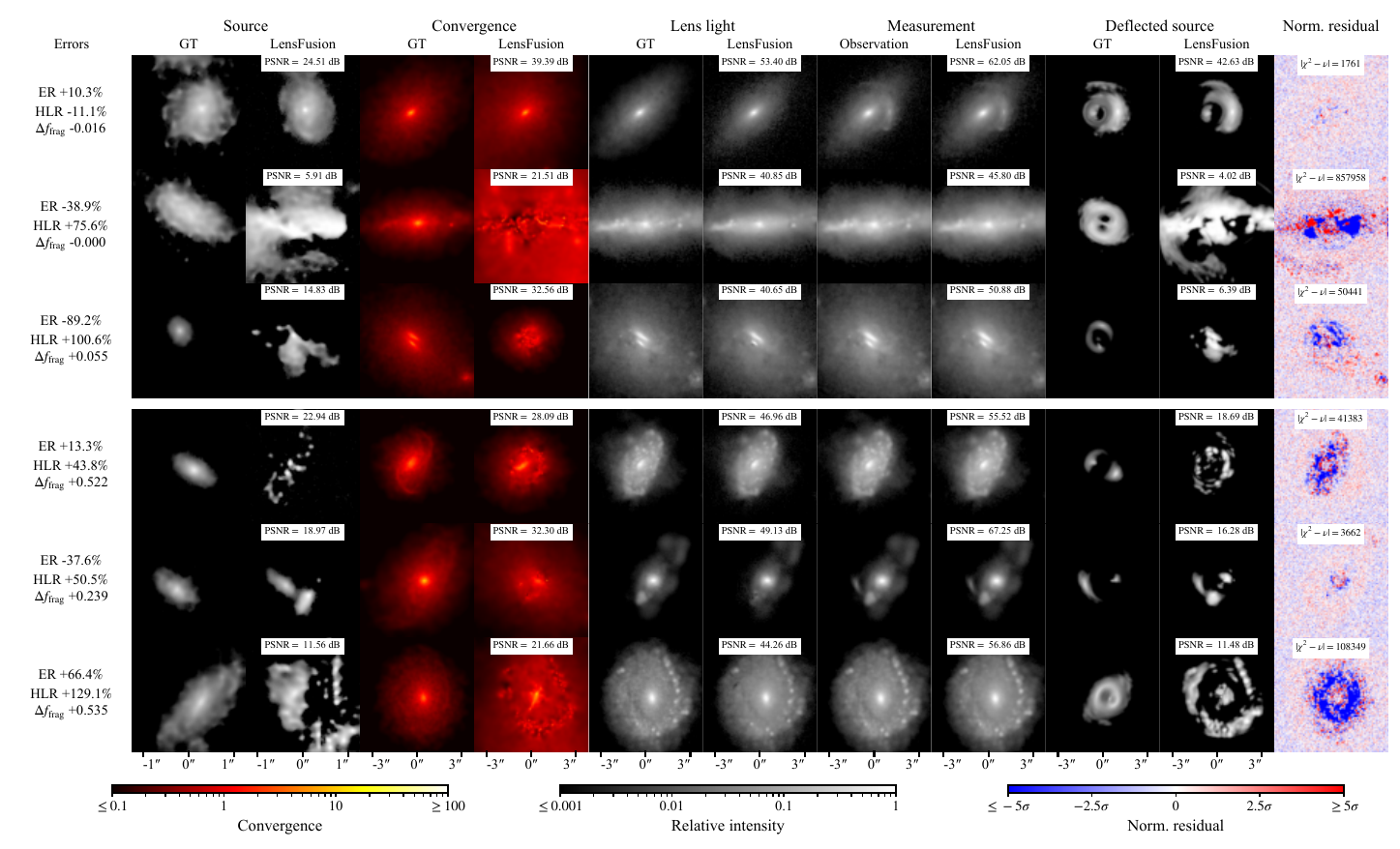}
\caption{Mock examples failing both scalar recovery criteria. The upper three rows pass the excess-fragmentation condition, and the lower three fail it. These groups contain 97 and 15 systems, respectively. Within each group, examples are ordered by increasing absolute Einstein-radius error. Row labels and display conventions follow Figure~\ref{fig:mock_qc_joint_scalars}.}\label{fig:mock_qc_joint_mismatch}
\end{minipage}%
}
\end{figure*}

We present various examples of test set (mock) reconstructions in Figures~\ref{fig:mock_qc_joint_scalars}--\ref{fig:mock_qc_joint_mismatch}, grouped by their Einstein-radius and source-size recovery states. Each figure separates reconstructions passing and failing the excess-fragmentation condition. The PSNR labels use the definition above. Each category is illustrated with equal numbers of examples passing and failing the fragmentation condition. Population frequencies are given in Figure~\ref{fig:mock_recovery_state}.

In Figure~\ref{fig:mock_qc_joint_scalars}, the upper examples retain the main source morphology, while the lower examples show additional fragmentation despite satisfying both scalar criteria. The upper three rows of Figure~\ref{fig:mock_qc_source_size} include progressively more compact reconstructed sources with approximately preserved Einstein radii. Some reconstructed convergence maps also develop local features absent from the true maps. Conversely, Figure~\ref{fig:mock_qc_einstein_radius} shows that agreement in source half-light radius can accompany differences in Einstein radius and source morphology.

The examples failing both scalar criteria in Figure~\ref{fig:mock_qc_joint_mismatch} include changes in source extent, fragmentation and local convergence structure. The lens-light and lensed-source maps also show differences in how the observed brightness is distributed between these two components compared with the true maps. The galleries include examples reproducing the main features of the observed image and others with substantial residuals.

\clearpage

\clearpage
\section{Supporting SLACS reconstructions}\label{app:slacs_diagnostics}

\subsection{Reported effective parametric results and literature comparison}\label{app:slacs_literature_deviations}
Table~\ref{tab:slacs_scalars} lists the scalar measurements for all 36 reported systems, with 7--100 reconstructions retained per system in the primary reconstruction mode selected as described in Section~\ref{sec:evaluation}. For each scalar quantity, we report the median and 16th--84th percentiles of its distribution across the individual reconstructions within this mode.

\begin{table*}
\centering
\setlength{\tabcolsep}{6pt}\small
\renewcommand{\arraystretch}{1.5}
\caption{Scalar measurements for the reported SLACS systems. Values give the median and empirical 16th--84th percentile range within the retained primary group of size $N$. Radii are in arcseconds and $\phi$ is in degrees east of north, modulo $180^\circ$. $\theta_{\rm E}$ is the circular mean-convergence radius and $r_{50}$ the source half-light radius. The parameters $\gamma'$, $q$ and $\phi$ are annular effective EPL summaries.}
\label{tab:slacs_scalars}
\begin{tabular}{lrrrrrr}
\toprule
System & $N$ & $\theta_{\rm E}$ & $r_{50}$ & $\gamma'$ & $q$ & $\phi$\\
\midrule
J0008-0004 & 9 & $1.189_{-0.013}^{+0.069}$ & $0.387_{-0.127}^{+0.088}$ & $1.60_{-0.18}^{+0.04}$ & $0.78_{-0.03}^{+0.07}$ & $39.8_{-26.4}^{+16.5}$\\
J0029-0055 & 83 & $0.934_{-0.007}^{+0.004}$ & $0.106_{-0.020}^{+0.045}$ & $1.86_{-0.11}^{+0.09}$ & $0.88_{-0.02}^{+0.02}$ & $11.6_{-4.5}^{+5.5}$\\
J0157-0056 & 34 & $0.956_{-0.059}^{+0.056}$ & $0.438_{-0.035}^{+0.050}$ & $1.27_{-0.07}^{+0.06}$ & $0.82_{-0.11}^{+0.06}$ & $4.0_{-25.6}^{+41.9}$\\
J0216-0813 & 87 & $1.158_{-0.023}^{+0.025}$ & $0.296_{-0.014}^{+0.022}$ & $1.40_{-0.06}^{+0.05}$ & $0.76_{-0.13}^{+0.04}$ & $73.8_{-6.2}^{+12.6}$\\
J0252+0039 & 84 & $1.023_{-0.002}^{+0.005}$ & $0.072_{-0.008}^{+0.011}$ & $1.98_{-0.13}^{+0.08}$ & $0.91_{-0.01}^{+0.02}$ & $106.3_{-5.3}^{+3.4}$\\
J0330-0020 & 97 & $1.086_{-0.013}^{+0.010}$ & $0.159_{-0.014}^{+0.011}$ & $1.89_{-0.12}^{+0.12}$ & $0.67_{-0.04}^{+0.04}$ & $112.9_{-2.8}^{+3.9}$\\
J0728+3835 & 98 & $1.230_{-0.077}^{+0.114}$ & $0.261_{-0.023}^{+0.033}$ & $1.87_{-0.12}^{+0.09}$ & $0.77_{-0.13}^{+0.05}$ & $68.7_{-46.4}^{+6.5}$\\
J0737+3216 & 61 & $0.973_{-0.008}^{+0.008}$ & $0.111_{-0.008}^{+0.010}$ & $1.87_{-0.07}^{+0.10}$ & $0.71_{-0.05}^{+0.02}$ & $98.3_{-8.3}^{+2.2}$\\
J0822+2652 & 48 & $1.193_{-0.093}^{+0.075}$ & $0.253_{-0.030}^{+0.033}$ & $1.77_{-0.07}^{+0.13}$ & $0.71_{-0.08}^{+0.12}$ & $94.0_{-21.7}^{+10.4}$\\
J0903+4116 & 100 & $1.275_{-0.007}^{+0.009}$ & $0.207_{-0.018}^{+0.019}$ & $1.64_{-0.07}^{+0.09}$ & $0.85_{-0.03}^{+0.02}$ & $163.4_{-4.3}^{+3.5}$\\
J0912+0029 & 80 & $1.525_{-0.032}^{+0.046}$ & $0.502_{-0.060}^{+0.062}$ & $1.32_{-0.06}^{+0.05}$ & $0.54_{-0.05}^{+0.07}$ & $11.9_{-4.4}^{+6.3}$\\
J0936+0913 & 54 & $1.066_{-0.028}^{+0.035}$ & $0.267_{-0.059}^{+0.065}$ & $1.87_{-0.15}^{+0.11}$ & $0.85_{-0.06}^{+0.06}$ & $151.2_{-15.5}^{+18.1}$\\
J0946+1006 & 100 & $1.406_{-0.005}^{+0.004}$ & $0.105_{-0.007}^{+0.006}$ & $2.06_{-0.09}^{+0.10}$ & $0.76_{-0.02}^{+0.02}$ & $161.4_{-2.3}^{+2.2}$\\
J0956+5100 & 81 & $1.323_{-0.012}^{+0.008}$ & $0.550_{-0.036}^{+0.046}$ & $1.49_{-0.04}^{+0.06}$ & $0.64_{-0.05}^{+0.05}$ & $140.7_{-3.2}^{+3.8}$\\
J0959+0410 & 87 & $0.967_{-0.013}^{+0.021}$ & $0.376_{-0.044}^{+0.037}$ & $1.53_{-0.07}^{+0.09}$ & $0.67_{-0.07}^{+0.09}$ & $62.2_{-7.3}^{+12.1}$\\
J1020+1122 & 94 & $1.135_{-0.045}^{+0.034}$ & $0.241_{-0.027}^{+0.035}$ & $1.72_{-0.07}^{+0.12}$ & $0.88_{-0.04}^{+0.06}$ & $105.5_{-16.6}^{+27.0}$\\
J1023+4230 & 41 & $1.408_{-0.009}^{+0.009}$ & $0.180_{-0.025}^{+0.017}$ & $1.66_{-0.06}^{+0.09}$ & $0.85_{-0.02}^{+0.02}$ & $165.8_{-7.0}^{+7.3}$\\
J1029+0420 & 64 & $0.928_{-0.028}^{+0.034}$ & $0.235_{-0.020}^{+0.017}$ & $1.56_{-0.04}^{+0.09}$ & $0.59_{-0.05}^{+0.04}$ & $132.1_{-2.1}^{+2.4}$\\
J1032+5322 & 95 & $0.962_{-0.015}^{+0.023}$ & $0.283_{-0.024}^{+0.032}$ & $1.45_{-0.05}^{+0.07}$ & $0.74_{-0.09}^{+0.07}$ & $130.1_{-7.0}^{+8.4}$\\
J1142+1001 & 99 & $0.928_{-0.017}^{+0.019}$ & $0.152_{-0.015}^{+0.014}$ & $1.82_{-0.08}^{+0.11}$ & $0.72_{-0.05}^{+0.05}$ & $78.9_{-3.8}^{+3.7}$\\
J1143-0144 & 93 & $1.647_{-0.015}^{+0.028}$ & $0.442_{-0.036}^{+0.044}$ & $1.61_{-0.04}^{+0.04}$ & $0.76_{-0.04}^{+0.04}$ & $115.2_{-5.0}^{+3.0}$\\
J1205+4910 & 99 & $1.190_{-0.006}^{+0.012}$ & $0.051_{-0.006}^{+0.010}$ & $1.87_{-0.07}^{+0.06}$ & $0.69_{-0.03}^{+0.03}$ & $156.9_{-1.9}^{+5.0}$\\
J1213+6708 & 99 & $1.357_{-0.151}^{+0.080}$ & $0.199_{-0.035}^{+0.022}$ & $1.65_{-0.11}^{+0.13}$ & $0.86_{-0.07}^{+0.08}$ & $34.8_{-24.9}^{+47.7}$\\
J1218+0830 & 96 & $1.393_{-0.023}^{+0.021}$ & $0.282_{-0.035}^{+0.038}$ & $1.74_{-0.08}^{+0.10}$ & $0.61_{-0.05}^{+0.05}$ & $48.9_{-2.1}^{+1.9}$\\
J1250+0523 & 98 & $1.254_{-0.027}^{+0.096}$ & $0.334_{-0.035}^{+0.032}$ & $1.52_{-0.08}^{+0.10}$ & $0.81_{-0.14}^{+0.07}$ & $82.8_{-17.6}^{+13.9}$\\
J1402+6321 & 98 & $1.273_{-0.114}^{+0.052}$ & $0.264_{-0.037}^{+0.037}$ & $1.84_{-0.12}^{+0.13}$ & $0.88_{-0.08}^{+0.06}$ & $68.2_{-37.7}^{+10.6}$\\
J1420+6019 & 94 & $1.053_{-0.005}^{+0.006}$ & $0.148_{-0.029}^{+0.020}$ & $1.99_{-0.08}^{+0.12}$ & $0.60_{-0.05}^{+0.05}$ & $112.2_{-3.3}^{+1.4}$\\
J1430+4105 & 90 & $1.461_{-0.005}^{+0.005}$ & $0.307_{-0.021}^{+0.023}$ & $1.50_{-0.05}^{+0.07}$ & $0.72_{-0.03}^{+0.03}$ & $116.9_{-2.8}^{+2.7}$\\
J1451-0239 & 7 & $1.009_{-0.007}^{+0.011}$ & $0.052_{-0.012}^{+0.069}$ & $1.72_{-0.06}^{+0.05}$ & $0.95_{-0.07}^{+0.02}$ & $116.7_{-42.9}^{+25.3}$\\
J1525+3327 & 77 & $1.336_{-0.046}^{+0.102}$ & $0.259_{-0.026}^{+0.033}$ & $1.57_{-0.07}^{+0.16}$ & $0.65_{-0.04}^{+0.06}$ & $132.4_{-10.2}^{+4.7}$\\
J1627-0053 & 100 & $1.217_{-0.004}^{+0.003}$ & $0.153_{-0.015}^{+0.018}$ & $1.90_{-0.09}^{+0.10}$ & $0.88_{-0.02}^{+0.01}$ & $5.8_{-2.6}^{+2.3}$\\
J1630+4520 & 98 & $1.779_{-0.006}^{+0.010}$ & $0.236_{-0.015}^{+0.016}$ & $1.68_{-0.10}^{+0.07}$ & $0.81_{-0.02}^{+0.02}$ & $76.3_{-2.2}^{+2.8}$\\
J2238-0754 & 94 & $1.256_{-0.003}^{+0.003}$ & $0.129_{-0.009}^{+0.017}$ & $1.97_{-0.08}^{+0.10}$ & $0.78_{-0.02}^{+0.02}$ & $134.2_{-1.3}^{+1.5}$\\
J2300+0022 & 75 & $1.231_{-0.038}^{+0.013}$ & $0.238_{-0.017}^{+0.048}$ & $1.96_{-0.11}^{+0.11}$ & $0.78_{-0.03}^{+0.05}$ & $90.0_{-4.2}^{+3.9}$\\
J2303+1422 & 100 & $1.582_{-0.008}^{+0.013}$ & $0.125_{-0.012}^{+0.009}$ & $1.72_{-0.07}^{+0.09}$ & $0.64_{-0.02}^{+0.02}$ & $35.5_{-1.2}^{+1.2}$\\
J2341+0000 & 100 & $1.363_{-0.006}^{+0.003}$ & $0.236_{-0.014}^{+0.014}$ & $1.64_{-0.06}^{+0.10}$ & $0.74_{-0.03}^{+0.01}$ & $82.1_{-2.0}^{+1.6}$\\
\bottomrule
\end{tabular}
\end{table*}

Table~\ref{tab:slacs_literature_deviations} summarizes the differences between our mass measurements and published values from \citetalias{Etherington_2022_Automatedlens}, \citet{Tan2024ProjectDinosI}, \citet{Shajib2021SLACS} and \citet{Legin25SLACSlensmodel}, which were discussed in Section~\ref{sec:results_comparison} and shown in Figure~\ref{fig:slacs_mass_comparison}. For each literature comparison, we use only the systems common to both samples.

\begin{table*}
\centering
\caption{Paired differences between effective mass parameters from \ourmodel\ and published SLACS estimates for each overlapping sample. Signed differences are \ourmodel\ minus the corresponding literature value. Entries give the median signed difference with asymmetric offsets to the empirical 16th and 84th percentiles; the last column gives the median absolute paired difference. Position-angle differences use the signed axial convention, with period $180^\circ$. Einstein-radius differences and their median absolute values are in arcseconds.}
\label{tab:slacs_literature_deviations}
\setlength{\tabcolsep}{5pt}
\renewcommand{\arraystretch}{1.4}
\begin{tabular}{llrcc}
\toprule
Reference & Parameter & $N$ & Signed difference (median, 16th--84th) & Median $|\Delta|$ \\
\midrule
Etherington et al. (2022) & $\theta_{\rm E}$ ($\mathrm{arcsec}$) & 36 & $-0.001_{-0.020}^{+0.048}$ & $0.021$ \\
 & $q$ & 36 & $+0.033_{-0.139}^{+0.136}$ & $0.102$ \\
 & $\phi$ ($^\circ$) & 36 & $+1.2_{-14.9}^{+17.8}$ & $10.8$ \\
 & $\gamma'$ & 36 & $-0.39_{-0.19}^{+0.28}$ & $0.39$ \\
\addlinespace[3pt]
Tan et al. (2024) & $\theta_{\rm E}$ ($\mathrm{arcsec}$) & 20 & $-0.011_{-0.070}^{+0.018}$ & $0.013$ \\
 & $q$ & 20 & $-0.010_{-0.105}^{+0.110}$ & $0.065$ \\
 & $\phi$ ($^\circ$) & 20 & $-0.5_{-3.2}^{+7.0}$ & $4.2$ \\
 & $\gamma'$ & 20 & $-0.25_{-0.32}^{+0.47}$ & $0.29$ \\
\addlinespace[3pt]
Shajib et al. (2021) & $\theta_{\rm E}$ ($\mathrm{arcsec}$) & 14 & $-0.009_{-0.019}^{+0.018}$ & $0.012$ \\
 & $q$ & 14 & $+0.040_{-0.057}^{+0.137}$ & $0.066$ \\
 & $\phi$ ($^\circ$) & 14 & $+1.2_{-15.8}^{+5.0}$ & $5.6$ \\
 & $\gamma'$ & 14 & $-0.36_{-0.09}^{+0.17}$ & $0.36$ \\
\addlinespace[3pt]
Legin et al. (2025) & $\theta_{\rm E}$ ($\mathrm{arcsec}$) & 20 & $-0.014_{-0.048}^{+0.038}$ & $0.029$ \\
 & $q$ & 20 & $+0.003_{-0.140}^{+0.147}$ & $0.116$ \\
 & $\phi$ ($^\circ$) & 20 & $-7.3_{-15.2}^{+19.3}$ & $13.7$ \\
 & $\gamma'$ & 20 & $-0.32_{-0.44}^{+0.19}$ & $0.35$ \\
\bottomrule
\end{tabular}
\end{table*}

\subsection{Radial mass structure}\label{app:slacs_radial}

\begin{figure*}
\centering
\includegraphics[width=0.8\textwidth]{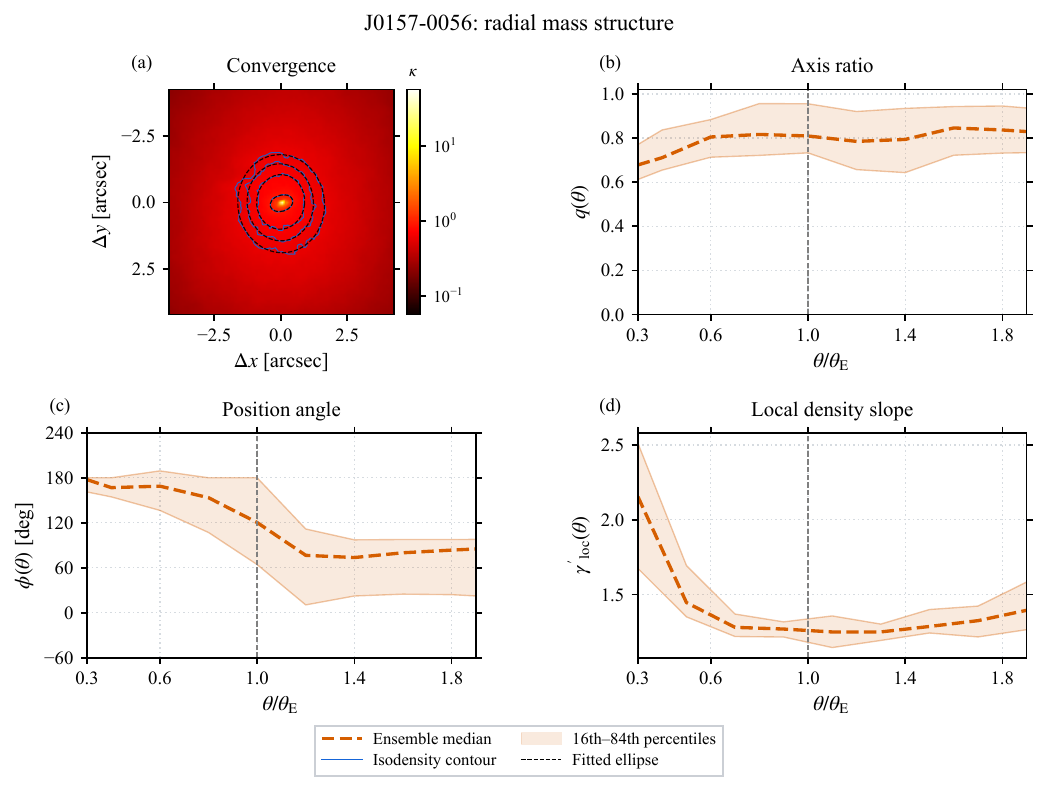}
\caption{Radial mass structure of J0157-0056. Panel (a) shows the pixelwise median convergence map, its isodensity contours and fitted ellipses, with angular offsets measured from the fitted mass centre in image coordinates. Panels (b)--(d) show the median and 16th--84th percentiles of contour axis ratio, absolute image-plane position angle and local density slope from circularly averaged convergence measured across individual retained reconstructions, rather than from the median map.}\label{fig:slacs_radial_example}
\end{figure*}

Figure~\ref{fig:slacs_radial_example} illustrates radial mass variations in an individual system, complementing the population profiles in Figure~\ref{fig:slacs_radial_population}. For J0157-0056, the fitted isodensity contours illustrate how the reconstructed mass orientation changes with radius, while the corresponding profiles show the variation in axis ratio, position angle and local density slope. The measurements follow the definitions in Appendix~\ref{app:radial_mass_structure}.

\subsection{Central lensed-source emission}\label{app:slacs_central}
Central lensed-source emission remains visible in some representative SLACS reconstructions, including J0959+0410, J2238-0754 and J2300+0022 (Figures~\ref{fig:slacs_representative_02} and~\ref{fig:slacs_representative_04}). To examine the relationship between central emission and the inner mass profiles discussed in Section~\ref{sec:discussion_priors}, we compare central lensed-source emission within the retained primary groups of J0029-0055, J2341+0000 and J1630+4520. A reconstruction is classified as central-bright when its peak pre-PSF lensed-source brightness within $0.2''$ of the centre of the lens light estimated from the observation, excluding identified arc pixels, is at least $10^{-3}$ of its peak brightness within the arc mask. Otherwise it is classified as central-faint. This threshold matches the relative brightness floor of the central-image regularizer in Equation~\eqref{eq:central_image_loss}. The classification is applied after selection of the primary group.

\begin{figure*}
\centering
\includegraphics[width=0.92\textwidth]{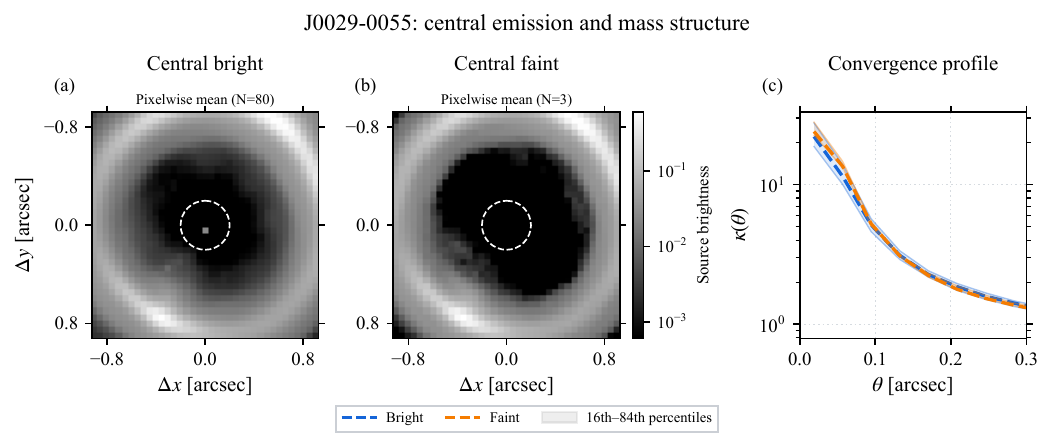}\\[3pt]
\includegraphics[width=0.92\textwidth]{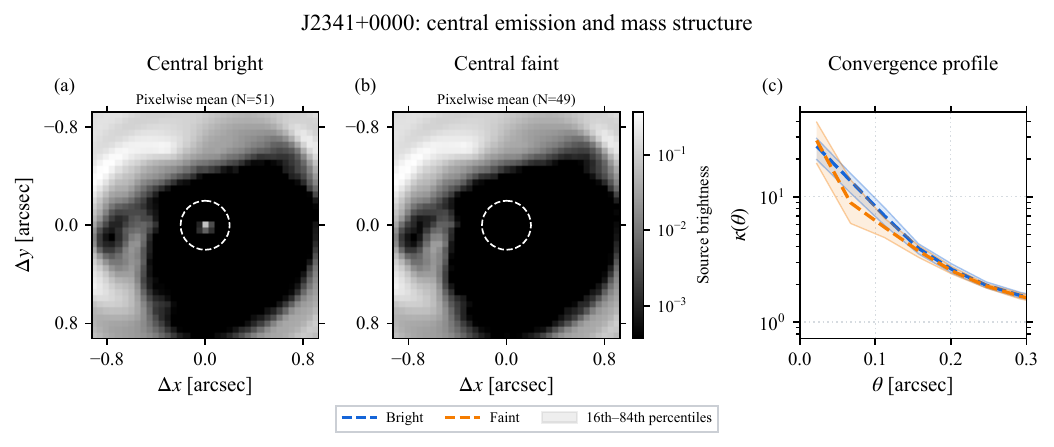}\\[3pt]
\includegraphics[width=0.92\textwidth]{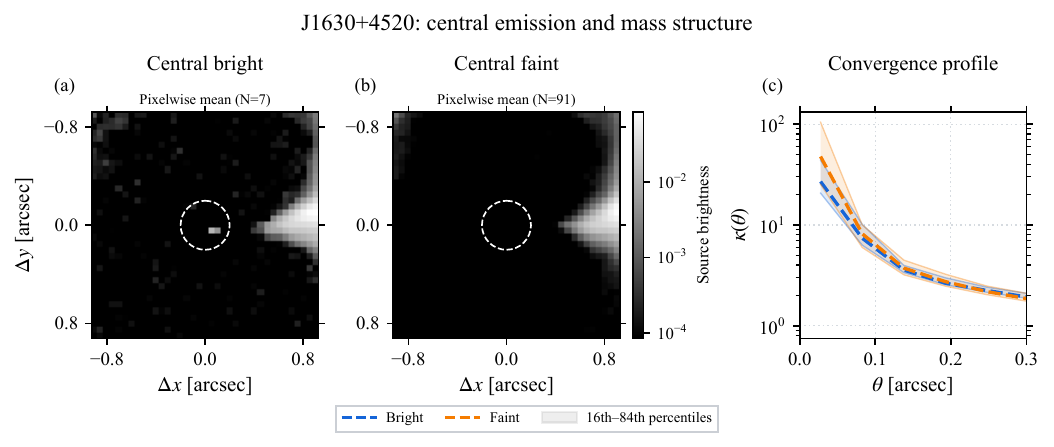}
\caption{Central lensed-source emission and inner mass profiles within the retained primary groups of J0029-0055, J2341+0000 and J1630+4520. The two image panels show pixelwise mean pre-PSF lensed-source brightness for the central-bright and central-faint subsets, with a common logarithmic scale within each row. Dashed circles mark the $0.2''$ central aperture. The right panels show the corresponding median convergence profiles and 16th--84th percentiles in area-preserving elliptical radius. Images use angular offsets from the centre of the lens light estimated from the observation, while convergence profiles are centred on the individual convergence peaks. The classification is based on the individual reconstructions before calculating the mean images and median profiles.}\label{fig:slacs_central_structure}
\end{figure*}

The numbers of central-bright and central-faint reconstructions are 80/3 for J0029-0055, 51/49 for J2341+0000 and 7/91 for J1630+4520. We compare the pixelwise mean pre-PSF lensed-source emission and median radial convergence profiles of these subsets in Figure~\ref{fig:slacs_central_structure}. The differences between the central-bright and central-faint convergence profiles vary across systems in the inner regions, while the profiles are more similar at larger radii. As discussed in Section~\ref{sec:discussion_priors}, we also observe that central emission occurs more frequently in systems where the lensed arcs extend closer to the lens centre. The corresponding central-emission diagnostics for all 36 reported SLACS systems are available in the LensFusion results repository. The numerical contribution of finite-grid discretization to central lensed-source emission is examined separately in Appendix~\ref{app:central_discretization}.

\subsection{Reconstruction galleries}\label{app:slacs_galleries}

The reconstruction galleries in Figures~\ref{fig:slacs_representative_01}--\ref{fig:slacs_representative_04} show individual representative solutions. We select a representative reconstruction from the retained primary group through visual inspection or, in the absence of a manual choice, by minimizing the finite image-space $\chi^2$ within that group. Median maps in Figures~\ref{fig:slacs_median_01}--\ref{fig:slacs_median_02} use all reconstructions in the retained primary group to create a pixelwise-median map, while the tabulated scalar distributions are calculated from individual reconstructions.

In J0956+5100, a prominent localized convergence enhancement occurs near excess reconstructed lens light. The overlap illustrates the ambiguity between local mass structure and the separation of lens light from lensed-source emission, as discussed in Section~\ref{sec:discussion_degeneracies}. A dedicated substructure analysis is needed to determine whether the observations require this mass enhancement. Given the null detections in previous substructure searches \citep[e.g.][]{nightingale2024scanning}, we consider the recovered enhancement potentially spurious.

\begin{figure*}
\centering
\includegraphics[width=\textwidth]{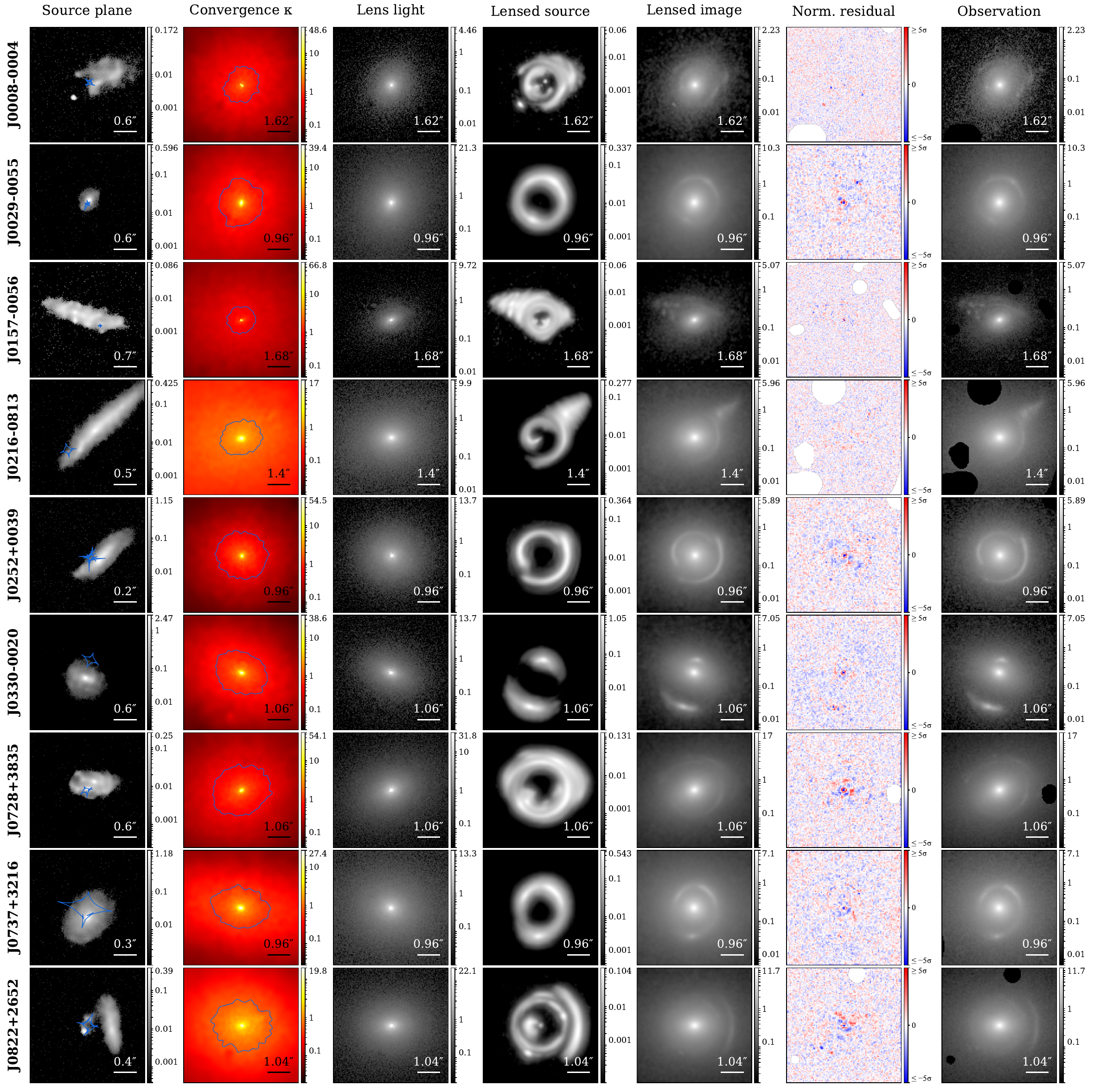}
\caption{Representative reconstructions from the retained primary groups. Columns show source brightness, convergence, lens light, PSF-convolved lensed-source emission, predicted image, normalized residual and observation. Each row shows one retained joint reconstruction of a different SLACS system. Each of the four gallery pages contains nine systems. Residuals are $(\mathcal A-y)/\sigma$, displayed over $[-5,5]$. White regions in the residuals indicate pixels excluded from the likelihood, while black regions in the observations mark masked contamination. The other maps each use a separate logarithmic colour scale. Blue curves indicate critical curves and caustics.}\label{fig:slacs_representative_01}
\end{figure*}

\begin{figure*}
\centering
\includegraphics[width=\textwidth]{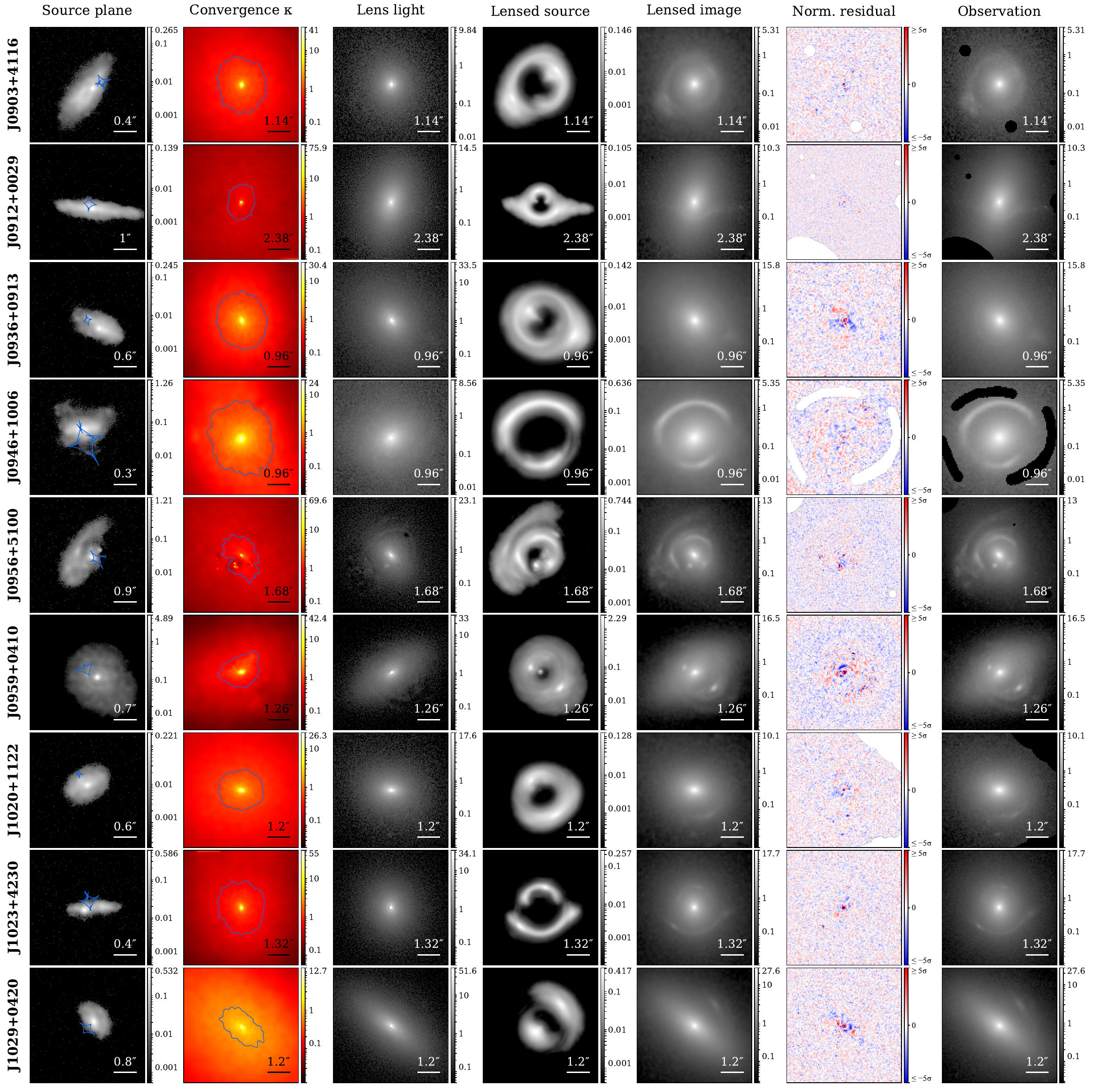}
\caption{Continuation of Figure~\ref{fig:slacs_representative_01}. Representative joint reconstructions.}\label{fig:slacs_representative_02}
\end{figure*}

\begin{figure*}
\centering
\includegraphics[width=\textwidth]{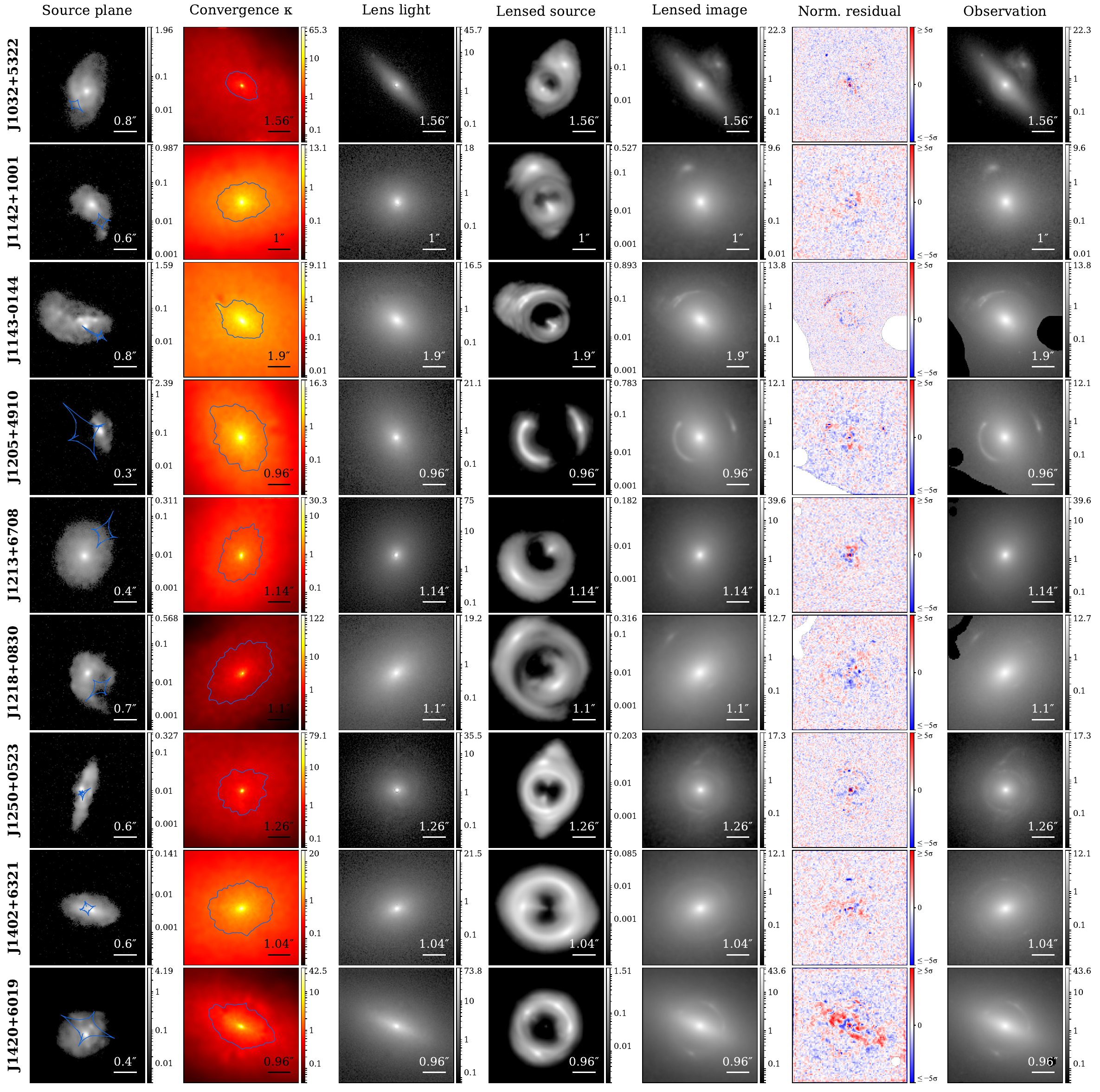}
\caption{Continuation of Figure~\ref{fig:slacs_representative_01}. Representative joint reconstructions.}\label{fig:slacs_representative_03}
\end{figure*}

\begin{figure*}
\centering
\includegraphics[width=\textwidth]{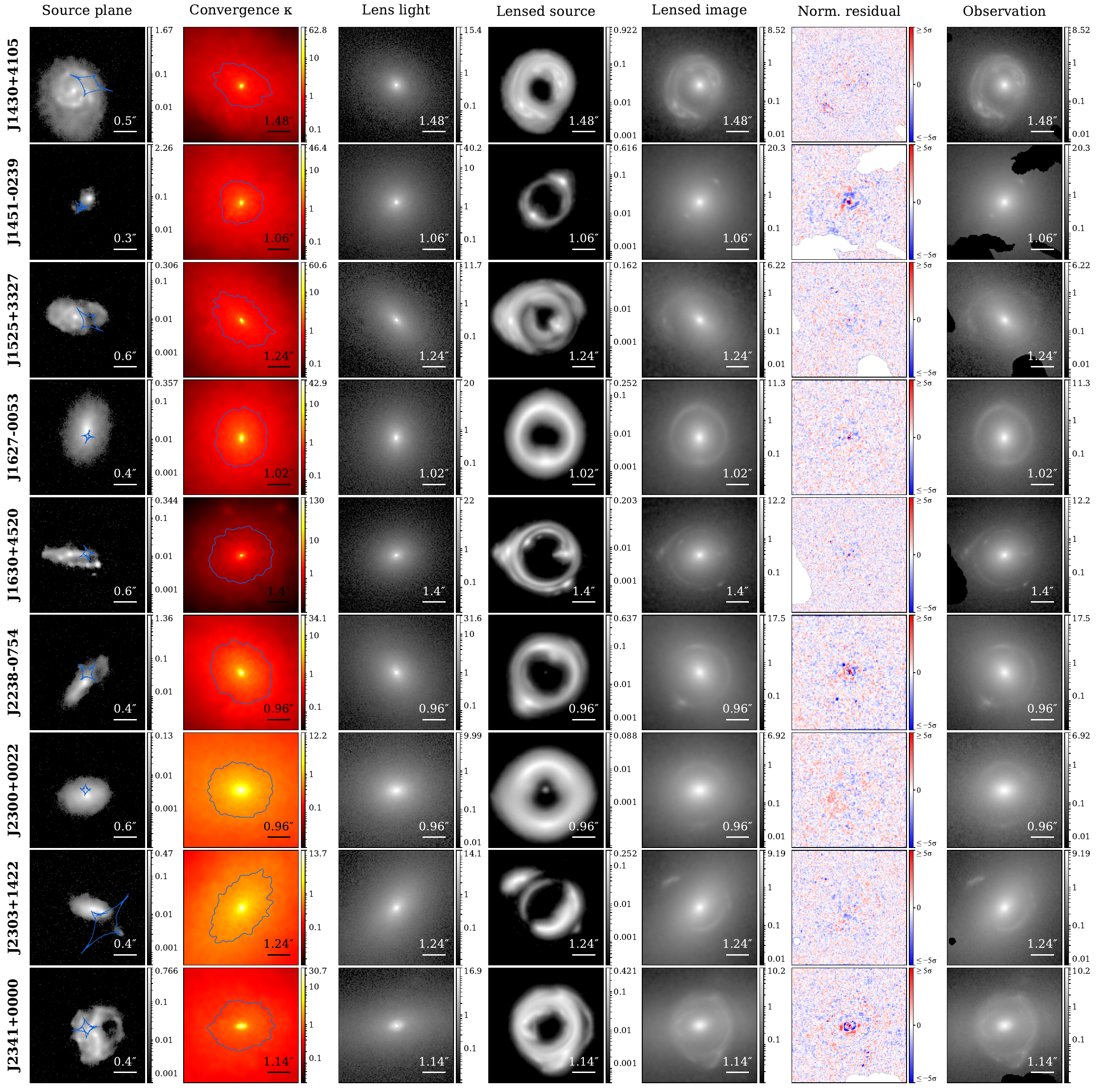}
\caption{Continuation of Figure~\ref{fig:slacs_representative_01}. Representative joint reconstructions.}\label{fig:slacs_representative_04}
\end{figure*}

\begin{figure*}
\centering
\includegraphics[width=\textwidth]{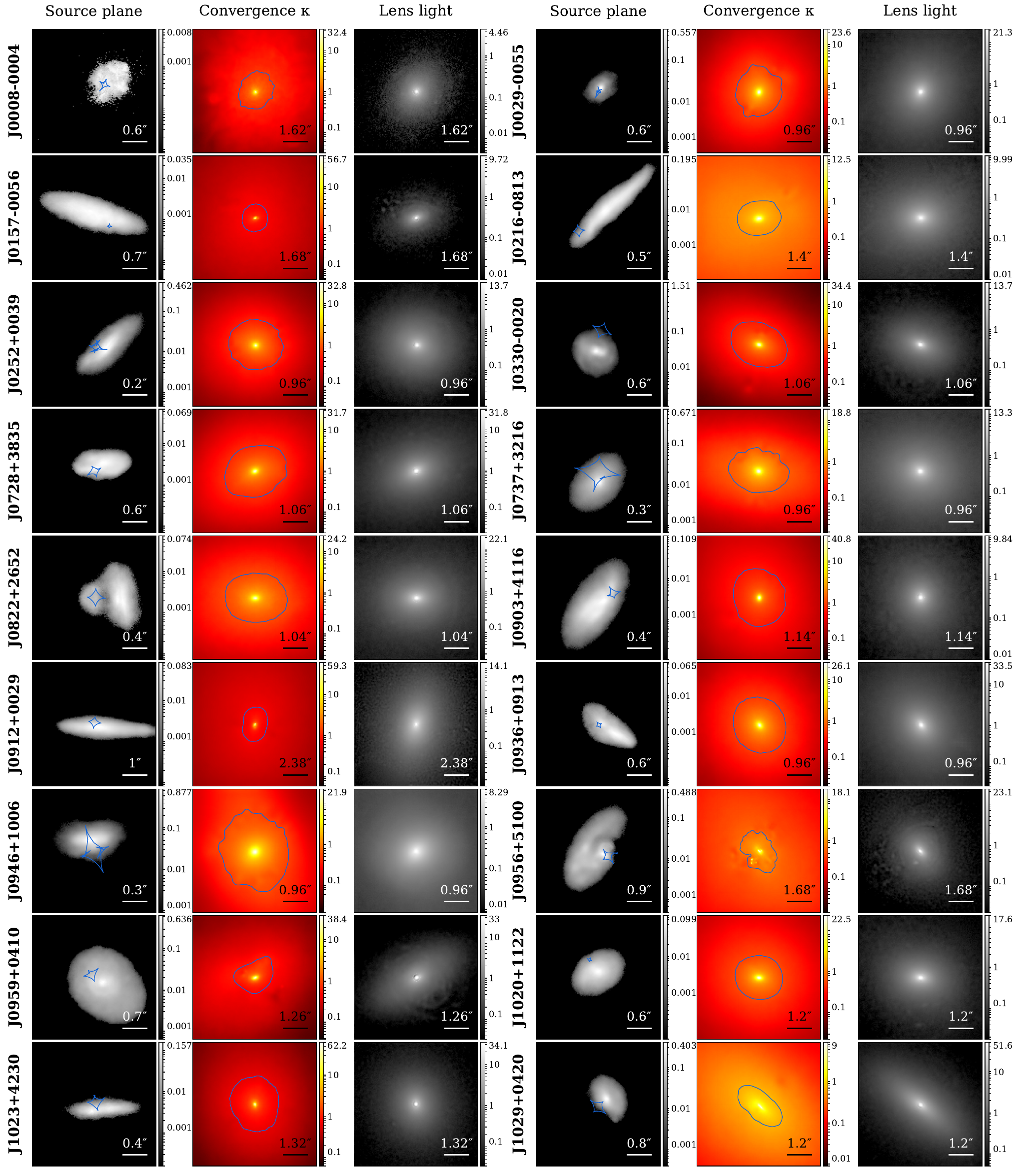}
\caption{Pixelwise median source brightness, convergence and lens light from the retained primary groups. Each map uses a separate logarithmic colour scale. Blue curves are the critical curve of the median convergence map and its source-plane caustic. We calculate the pixelwise median separately for each component across the retained reconstructions.}\label{fig:slacs_median_01}
\end{figure*}

\begin{figure*}
\centering
\includegraphics[width=\textwidth]{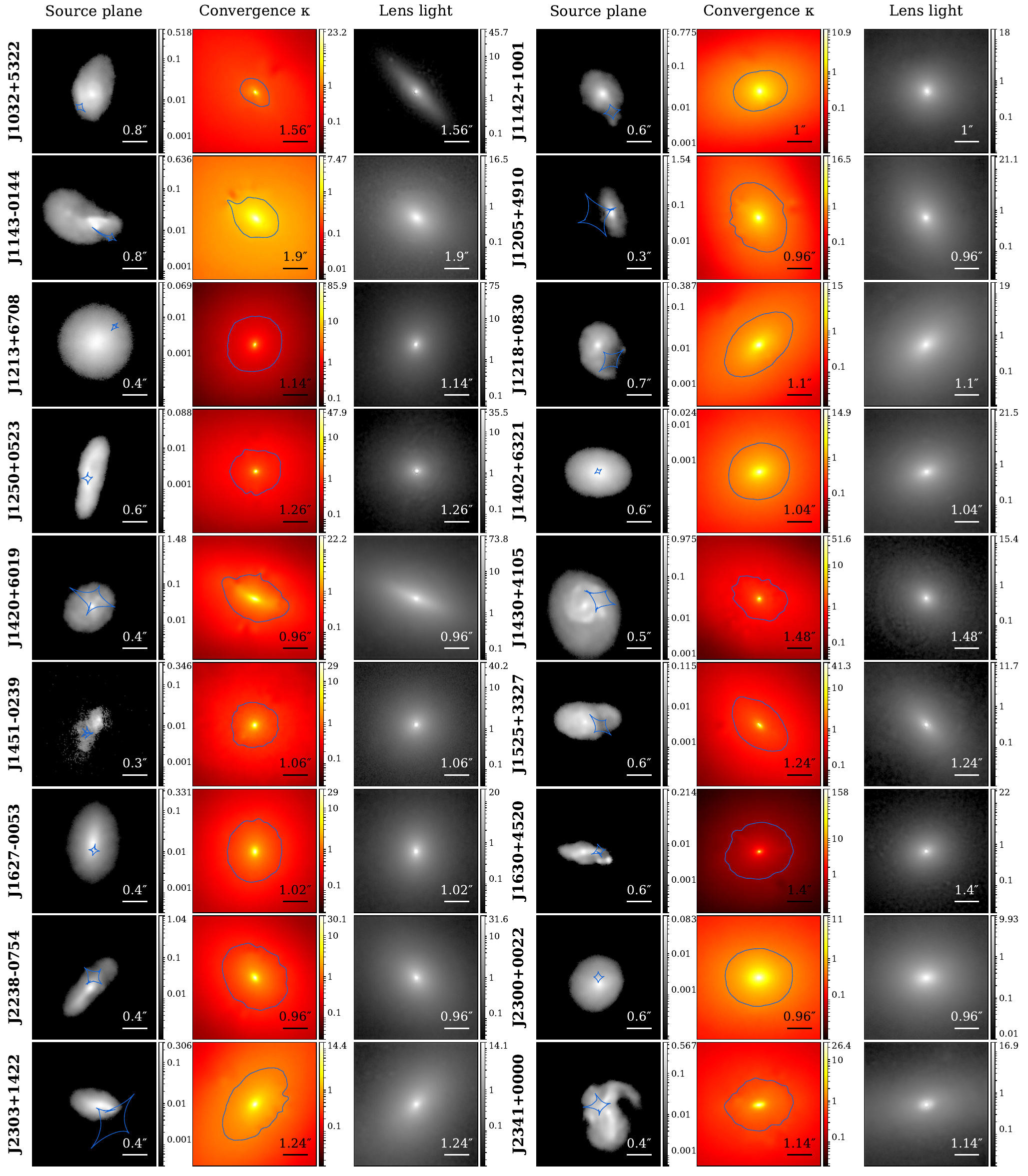}
\caption{Continuation of Figure~\ref{fig:slacs_median_01}. Pixelwise median maps.}\label{fig:slacs_median_02}
\end{figure*}

\end{document}